\pdfoutput=1
\documentclass[11pt,letterpaper]{article}

\usepackage[T1]{fontenc}
\usepackage{lmodern}
\usepackage{microtype}
\usepackage[margin=1in]{geometry}
\usepackage{amsmath,amssymb,amsthm,mathtools}
\usepackage{booktabs,enumitem,caption,tikz}
\usetikzlibrary{arrows.meta,positioning,decorations.pathreplacing}
\usepackage[numbers,sort&compress]{natbib}
\usepackage{xcolor,hyperref,bookmark}

\newcommand{\doi}[1]{\href{https://doi.org/#1}{\textsc{doi}\,\nolinkurl{#1}}}
\definecolor{ink}{HTML}{173B59}
\definecolor{water}{HTML}{00675F}
\definecolor{warm}{HTML}{A54116}

\hypersetup{
  colorlinks=true,
  linkcolor=ink,
  citecolor=water,
  urlcolor=ink,
  bookmarksnumbered=true,
  pdftitle={External-Memory BFS, Shortest Paths, and DFS in Near-Optimal I/Os},
  pdfauthor={Laxman Dhulipala, Jeff Giliberti, and Haohong Li}
}

\theoremstyle{plain}
\newtheorem{theorem}{Theorem}[section]
\newtheorem{lemma}[theorem]{Lemma}

\theoremstyle{definition}

\theoremstyle{remark}
\newtheorem{remark}[theorem]{Remark}

\newcommand{\Scan}{\operatorname{Scan}}
\newcommand{\Sort}{\operatorname{Sort}}
\newcommand{\tO}{\widetilde{O}}
\newcommand{\ball}{\mathcal{B}}
\newcommand{\dist}{\operatorname{dist}}

\newcommand{\Cover}{\text{\normalfont\scshape Cover}}
\newcommand{\defn}[1]{\textbf{\emph{#1}}}

\newcounter{alg}
\newsavebox{\algboxsave}
\newif\ifalgboxfloat
\newenvironment{algbox}[3][]{%
  \if\relax\detokenize{#1}\relax
    \algboxfloatfalse\begin{center}%
  \else
    \algboxfloattrue\begin{figure}[#1]\centering
  \fi
  \refstepcounter{alg}\label{#3}%
  \begin{lrbox}{\algboxsave}\begin{minipage}{0.94\textwidth}\vspace{2pt}%
  \noindent\textbf{Algorithm~\thealg\ (#2).}\par\vspace{2pt}%
}{%
  \vspace{2pt}\end{minipage}\end{lrbox}\fbox{\usebox{\algboxsave}}%
  \ifalgboxfloat\end{figure}\else\end{center}\fi
}

\setlist[enumerate]{leftmargin=*,topsep=4pt,itemsep=3pt,parsep=0pt}
\setlist[itemize]{leftmargin=*,topsep=4pt,itemsep=2pt,parsep=0pt}
\makeatletter
\renewcommand\paragraph{\@startsection{paragraph}{4}{\z@}%
  {1.8ex \@plus0.5ex \@minus.2ex}%
  {-1em}%
  {\normalfont\normalsize\bfseries}}
\makeatother

\title{External-Memory BFS, Shortest Paths, and DFS\\in Near-Optimal I/Os}
\author{%
  Laxman Dhulipala\\
  University of Maryland\\
  \texttt{laxman@umd.edu}
  \and
  Jeff Giliberti\\
  University of Maryland\\
  \texttt{jeffgili@umd.edu}
  \and
  Haohong Li\\
  University of Maryland\\
  \texttt{lih@umd.edu}
}
\date{}

\begin{document}
\maketitle

\begin{abstract}
In the external-memory model with block size $B$, scanning an undirected graph
with $n$ vertices and $m$ edges takes $\Theta(1+N/B)$ I/Os, where $N=n+2m$. For
over two decades, the best known bounds for breadth-first search (BFS),
single-source shortest paths (SSSP), and depth-first search (DFS) on general
undirected graphs remained polynomially far from scanning, exceeding
$\Theta(1+N/B)$ on sparse graphs by a factor of $\Omega(\sqrt{B})$ for BFS and
SSSP and $\Omega(B)$ for DFS. In this paper, we give deterministic algorithms
that solve all three problems within a polylogarithmic factor of the scan lower
bound, using $O(B)$ internal memory and $O(N)$ disk space. In particular, we show how to solve BFS and
exact SSSP with nonnegative edge lengths of polynomial aspect ratio in
$O(\log^3 N\cdot(1+N/B))$ worst-case I/Os, and construct a DFS forest in
$\tO(1+N/B)$ worst-case I/Os.
\end{abstract}

\section{Introduction}\label{sec:intro}

Breadth-first search (BFS), single-source shortest paths (SSSP), and
depth-first search (DFS) are fundamental graph traversal primitives. In
internal memory, all three problems run in linear or near-linear time and admit simple, practical algorithms by exploring
adjacency lists and maintaining vertex state. In external memory, where the
graph resides on disk and transfers to internal memory in blocks of $B$ words,
running these algorithms directly causes unstructured accesses to adjacency
lists and visited arrays. Even on a simple path whose adjacency lists are
stored in arbitrary order on disk, consecutive steps can visit different
blocks, spending $\Omega(1)$ I/Os per vertex even though each block holds many
lists.

Over the past three decades, a long line of work has studied external-memory
graph traversal~\cite{CGGTVV95,KS96,MR99,BGVW00,Mey01,MM02,AMTZ03,MZ03,MZTech03,ABT04,BFMZ04,ADM06,MZ06,AMO07},
yet on general undirected graphs the best known algorithms remained polynomially
slower than scanning the input in the block size $B$. In this paper, we prove
that BFS, exact SSSP with polynomially bounded nonnegative integer edge lengths,
and DFS all admit deterministic external-memory algorithms matching the scan
lower bound up to polylogarithmic factors, using only $O(B)$ internal memory and
linear disk space.

\paragraph{External-memory model and notation.}
We work in the two-level external-memory (I/O) model of Aggarwal and
Vitter~\cite{AV88}, which consists of an internal memory of $M$ words and an
external disk accessed in aligned blocks of $B\ge 1$ words. Each I/O transfers
one block between disk and internal memory, and complexity is measured by the
number of I/Os. For an undirected graph $G=(V,E)$ with $n$ vertices and $m$
edges, write $N=n+2m$ for the number of vertices and edge incidences and
$\Scan(x)=1+x/B$ for the I/O cost of reading $x$ contiguous records. We write
$\Sort(x)$ for the I/O cost of comparison sorting $x$ records, which is
$\Theta\bigl((x/B)\log_{M/B}(x/B)\bigr)$ when $M\ge 2B$ and $x>M$~\cite{AV88}.
Throughout, $\tO(\cdot)$ suppresses polylogarithmic factors in $N$. Reading the
input graph requires
$\Omega(\Scan(N))$ I/Os, so any $\tO(\Scan(N))$ algorithm is near-optimal,
matching the scan lower bound up to polylogarithmic factors.

\paragraph{History and previous bounds.}
Since Chiang et~al.~\cite{CGGTVV95} initiated the systematic study of
external-memory graph algorithms, many basic graph problems, including list
ranking, Euler tours, connected components, and minimum spanning trees, have
been solved in $O(\Sort(N))$ or near-sorting I/Os (see~\cite{MZTech03} for a
survey). Graph search problems like BFS, DFS, and single-source shortest paths proved much harder because the order in which vertices
are visited depends on the graph structure.

\subparagraph{BFS.} For undirected BFS, Munagala and Ranade~\cite{MR99} observed that every
neighbor of a vertex at BFS level $t-1$ lies in level $t-2$, $t-1$, or $t$. By
sorting each level's neighbor lists and filtering against the previous two
levels, they eliminated the $\Theta(m)$ unstructured duplicate lookups of
standard BFS and obtained $O(n+\Sort(N))$ I/Os. Because their algorithm issues
one random access per vertex to fetch its adjacency list, it still incurs
$\Omega(n)$ I/Os on sparse graphs. Mehlhorn and Meyer~\cite{MM02} broke this linear
barrier by preprocessing the graph into low-diameter clusters stored
contiguously on disk and loading each cluster into a working pool on its first
visit, achieving $O(\Sort(N)+\sqrt{nN/B})$ I/Os
deterministically~\cite[Theorem~3]{MM02}. Larger clusters save random fetches
while forcing pooled lists to be scanned across more levels. On sparse graphs
($m=O(n)$), this tradeoff balances at $O(\Sort(n)+n/\sqrt{B})$ I/Os, saving a
$\sqrt{B}$ factor over $O(n)$ while remaining a factor of $\Omega(\sqrt{B})$
above $\Scan(N)$ whenever $B\le n$. For more than two decades, no algorithm
improved on the $\sqrt{nN/B}$ bound for general undirected BFS.

\subparagraph{SSSP.} For undirected SSSP, Kumar and Schwabe~\cite{KS96} designed an
external-memory tournament tree supporting priority updates and used it to run
Dijkstra's algorithm in $O(n+(m/B)\log(m/B))$ I/Os (for $m\ge n>B$), again
spending one I/O per vertex on unstructured adjacency-list fetches. Meyer and Zeh~\cite{MZ03,MZ06} extended cluster-based prefetching to
weighted undirected graphs. Long edges complicate clustering because
consecutive vertices on a shortest path can be settled at widely separated
distances. Using a minimum spanning tree to organize clusters across weight
scales, Meyer and Zeh obtained
\[
 O\bigl(\operatorname{MST}(n,m)+\sqrt{(nm/B)\log n}\bigr)
 \qquad\text{and}\qquad
 O\bigl(\operatorname{MST}(n,m)+\sqrt{nm/B}\log n\bigr)
\]
I/Os on connected graphs, where $\operatorname{MST}(n,m)$ is the I/O cost of
computing a minimum spanning tree. The first bound~\cite{MZ03} assumes positive
lengths of polynomial ratio, and the second~\cite{MZ06} allows arbitrary
nonnegative lengths. On sparse graphs, both bounds encounter the same
$\tO(n/\sqrt{B})$ barrier.

\subparagraph{DFS.} Depth-first search proved even more resistant to clustering because adjacent
vertices, even neighbors of the root, can be discovered arbitrarily far apart.
Chiang et~al.~\cite{CGGTVV95} gave an $O(n+(n/M)\Scan(m)+\Sort(m))$ I/O
algorithm for directed DFS. Buchsbaum et~al.~\cite{BGVW00} introduced buffered
repository trees to obtain $O\bigl((n+m/B)\log(n/B)+\Sort(m)\bigr)$ I/Os for
directed DFS in the regime $2B\le M<n\le m$. Directing each undirected edge in
both ways yields $\tO(n+m/B)$ I/Os for undirected DFS when
$2B\le M<n\le 2m$. On general undirected graphs, no prior algorithm achieved
sublinear $o(n)$ I/Os for DFS. Near-optimal I/O bounds for traversal were
previously known only for restricted graph classes such as trees~\cite{BGVW00}
and embedded planar graphs, where Arge et~al.~\cite{AMTZ03} used cycle
separators to achieve $O(\Sort(n)\log(n/M))$ I/Os for undirected DFS when
$n\ge 2M$.

\begin{table}[t]
\centering
\small
\begin{tabular}{@{}lll@{}}
\toprule
Problem & Previous best (general undirected) & This paper \\
\midrule
BFS &
  $O\bigl(\Sort(N)+\sqrt{nN/B}\bigr)$~\cite{MM02} &
  $O(\log^3 N\cdot\Scan(N))$ \\
\addlinespace[2pt]
Exact SSSP$^*$ &
  $O\bigl(\operatorname{MST}(n,m)+\sqrt{(nm/B)\log n}\bigr)$~\cite{MZ03} &
  $O(\log^3 N\cdot\Scan(N))$ \\
\addlinespace[2pt]
DFS &
  $O\bigl((n+m/B)\log(n/B)+\Sort(m)\bigr)$~\cite{BGVW00} &
  $\tO(\Scan(N))$ \\
\bottomrule
\end{tabular}
\caption{External-memory I/O bounds for general undirected graphs, where
$N=n+2m$ and $\Scan(N)=1+N/B$. Reading the input requires $\Omega(\Scan(N))$
I/Os. All of our bounds are deterministic worst case, include preprocessing,
and use $O(B)$ internal words and $O(N)$ disk words. $^*$Our SSSP bound
holds for nonnegative edge lengths of polynomial aspect ratio
(matching~\cite{MZ03}), while \cite{MZ06} gives
$O(\operatorname{MST}(n,m)+\sqrt{nm/B}\log n)$ I/Os for arbitrary nonnegative
lengths. The bound of~\cite{BGVW00} applies when $2B\le M<n\le 2m$.}
\label{tab:bounds}
\end{table}

\paragraph{Our results.}
We bring all three of these basic graph search problems on general undirected graphs within a
polylogarithmic factor of the $\Omega(\Scan(N))$ scan lower bound
(Table~\ref{tab:bounds}). All bounds include preprocessing, workspace, and
output, and the algorithms use only $O(B)$ words of internal memory and $O(N)$
words on disk, without any tall-cache assumption. For example, on a sparse
graph with $m=\Theta(n)$ and block size $B=n^\alpha$ for fixed $0<\alpha<1$,
prior algorithms required $\Omega(n^{1-\alpha/2})$ I/Os for BFS and SSSP and
$\Omega(n)$ I/Os for DFS, whereas our algorithms solve all three in
$\tO(n^{1-\alpha})$ I/Os.

For BFS and SSSP, we cover the graph with overlapping pages of adaptive widths
whose stored neighborhoods allow a single disk visit to settle many distance
levels at once. On weighted graphs, we step distance estimates through
power-of-two timestamps so that long edges do not repeatedly reopen narrow
pages. We give a more detailed overview of the result in Section~\ref{sec:sssp-overview}.

\begin{theorem}[Breadth-first search and single-source shortest paths]\label{thm:common}
Let an undirected graph be given by a packed vertex file and an
unordered edge file with integer lengths in $[0,N^{O(1)}]$. Given a
source $s$, we can deterministically compute all distances from $s$ and
a shortest-path tree of its component in
$O(\log^3 N\cdot\Scan(N))$ worst-case I/Os using $O(B)$ internal
words and $O(N)$ words on disk. Setting all lengths to one gives BFS.
\end{theorem}

Theorem~\ref{thm:common} solves both BFS and exact SSSP deterministically within
an $O(\log^3 N)$ factor of a scan for every $B\ge 1$. When $N\le 2B$, the graph
fits in internal memory and is solved in $O(1)$ I/Os. The same bound also
extends directly to nonnegative real edge lengths whose positive weights have
polynomial aspect ratio $w_{\max}/w_{\min}=N^{O(1)}$
(Remark~\ref{rem:real-weights}).

For DFS, adjacent vertices can be discovered at arbitrary times, so
neighborhood pages do not apply. Instead, we exploit the freedom to choose the
order in which neighbors are explored. We decompose the graph into
$\tO(\Scan(N))$ vertex-disjoint paths whose removal leaves components that fit
in memory, so that every visit to a path consumes at least half of its
remaining vertices. We give a more detailed overview of our DFS algorithm in
Section~\ref{sec:dfs-overview}.

\begin{theorem}[Depth-first search]\label{thm:dfs-main}
Let an undirected graph be given by a packed vertex file and an
unordered edge file. For every $B\ge1$ we can deterministically
construct a DFS forest in $\tO(\Scan(N))$ worst-case I/Os using
$O(B)$ internal words and $O(N)$ words on disk. The algorithm chooses the
neighbor order and can honor a prescribed root in its component.
It identifies the roots and returns a parent edge for every nonroot.
Internal computation is polynomial.
\end{theorem}

\paragraph{Organization.}
Section~\ref{sec:overview} gives a technical overview of both constructions,
and Section~\ref{sec:prelims} introduces the shared disk primitives and base
cases. Sections~\ref{sec:clock}--\ref{sec:cover} prove
Theorem~\ref{thm:common}, and
Sections~\ref{sec:dfs-search}--\ref{sec:dfs-switch} prove
Theorem~\ref{thm:dfs-main}. We note that the two algorithms and analyses are completely independent and can be read in
either order.

\section{Technical Overview}\label{sec:overview}

\paragraph{The $\sqrt{B}$ barrier in prior graph search.}
To motivate both of our algorithms, it helps to go in some more detail to see why prior external-memory
traversals hit a polynomial barrier in the block size $B$. On a sparse
undirected graph ($m=O(n)$), the BFS algorithm of Munagala and
Ranade~\cite{MR99} eliminates unstructured visited checks by sorting each
level's neighbor lists and filtering out vertices from the previous two levels.
However, it still issues one random disk access per vertex to fetch its
adjacency list, incurring $\Omega(n)$ I/Os.

Mehlhorn and Meyer~\cite{MM02} broke this linear barrier by partitioning the
graph into vertex-disjoint clusters of small diameter $d$ and storing each
cluster's adjacency lists consecutively on disk. For instance, one can obtain
such clusters by cutting an Euler tour of a spanning tree into contiguous
segments of roughly $d$ vertices. Whenever BFS discovers the first vertex of a cluster, it spends one random
access to load the entire cluster into a working \emph{pool} on disk. Because
the cluster has diameter at most $d$, every remaining vertex of that cluster is
discovered within the next $d$ BFS levels, so its adjacency list can be served
by scanning the pool rather than issuing another random access. This strategy
faces a direct tradeoff in $d$. Loading $O(n/d)$ clusters incurs $O(n/d)$
random I/Os, while scanning clusters that remain in the pool across up to $d$
levels incurs $O(d\cdot n/B)$ I/Os in scan volume. Balancing $n/d$ against
$dn/B$ forces $d=\Theta(\sqrt{B})$ and yields $O(n/\sqrt{B})$ I/Os (plus
sorting). Meyer and Zeh~\cite{MZ03,MZ06} encounter the same $\sqrt{B}$ tradeoff
on weighted graphs when organizing clusters across edge-weight scales using a
minimum spanning tree.

The bottleneck is that Mehlhorn and Meyer's clusters are disjoint and \emph{serve
only one BFS level} per pass over the pool. A search reading a cluster of
diameter $d$ cannot settle vertices multiple levels ahead because shortest paths
may enter from neighboring clusters, so the same cluster must be re-read across
many levels. Both of our algorithms overcome this barrier by preprocessing the
graph into a layout tailored to the search so that each disk visit does
substantial work without repeatedly scanning the same data. Because BFS/SSSP
and DFS have different locality properties, they achieve this in different
ways. For BFS and SSSP, we replace disjoint clusters with \emph{overlapping
pages} of adaptive widths whose stored neighborhoods settle many distance
levels in a single visit. For DFS, where distance-based clustering seems less applicable, we
exploit our freedom to choose the neighbor order (the problem is to produce \emph{any} DFS forest, not a particular, e.g., lexicographically-first one). A very compressed version of the idea is to decompose the graph into
$\tO(\Scan(N))$ disjoint paths so that each visit to a path consumes at least
half of its remaining vertices.

\subsection{Breadth-first search and shortest paths}\label{sec:sssp-overview}

We first focus on unweighted BFS, where every edge has length one, and explain
how to extend the algorithm to weighted graphs at the end of this subsection.
Assign each vertex $v$ a \emph{mass} $\mu(v)=1+\deg_G(v)$. The total mass of
$G$ is at most $N$, and any vertex set $S$ with $\mu(S)\le B$ fits in internal
memory together with all of its incident edges. Our algorithm first builds a \emph{ball layout} of overlapping \emph{pages}
packed into $O(N/B)$ \emph{groups} of mass at most $B$, and then runs an event-driven search over those groups using an
external-memory priority queue. We describe the search first, since its visit
bound determines what the preprocessing must deliver.

\begin{figure}[t]
\centering
\begin{tikzpicture}[font=\small, >={Stealth[length=4.6pt]}]
  \begin{scope}[xshift=0cm]
    \fill[ink!5] (2.45,0.00) rectangle (6.60,3.02);
    \draw[dashed, ink!45, thick] (2.45,-0.10) -- (2.45,3.06);
    \draw[dashed, ink!45, thick] (6.60,-0.10) -- (6.60,3.06);
    \node[above, font=\footnotesize, ink!80] at (1.22,3.06) {settled ($<t$)};
    \node[above, font=\footnotesize, ink] at (4.52,3.06) {interval $[t,\,t+h_P)$};

    \filldraw[rounded corners=10pt, thick, draw=water, fill=water!10]
      (2.16,0.28) rectangle (6.38,2.84);
    \node[anchor=north west, font=\footnotesize, water] at (2.52,2.78)
      {page $P$ ($\mu(P)\le B$)};

    \filldraw[rounded corners=6pt, thick, dashed, draw=water!85!black, fill=water!22]
      (4.62,0.44) rectangle (6.18,1.62);
    \node[anchor=south east, font=\footnotesize, water!85!black] at (6.10,0.48)
      {core $C_P$};

    \fill[ink] (0.18,1.12) circle (2.2pt) node[below=3pt] {$s$};
    \fill[ink] (1.32,1.12) circle (2.2pt) node[below=3pt] {$u$};
    \fill[ink] (3.18,1.12) circle (2.2pt) node[below=3pt] {$v$};
    \fill[water!85!black] (4.06,1.44) circle (1.8pt);
    \fill[ink] (5.36,1.12) circle (2.2pt) node[above=3pt] {$x$};

    \draw[thick, ink, shorten >=2.5pt, shorten <=2.5pt] (0.18,1.12) -- (1.32,1.12);
    \draw[very thick, warm, ->, shorten >=2.8pt, shorten <=2.8pt]
      (1.32,1.12) -- (3.18,1.12)
      node[pos=0.25, above=3pt, font=\footnotesize, warm] {$uv$};
    \draw[very thick, water, ->, shorten >=2.5pt, shorten <=2.5pt]
      (3.18,1.12) -- (4.06,1.44);
    \draw[very thick, water, ->, shorten >=2.5pt, shorten <=2.5pt]
      (4.06,1.44) -- (5.36,1.12);

    \node[above=2pt, font=\scriptsize, water!85!black] at (4.24,1.80)
      {suffix $\le h_P-1$ (in $P$)};

    \draw[thick, ink!75, ->] (0.05,0.00) -- (6.85,0.00);
    \draw[thick, ink] (2.45,-0.08) -- (2.45,0.08);
    \draw[thick, ink] (6.60,-0.08) -- (6.60,0.08);
    \node[below=3pt, font=\scriptsize, ink!80] at (1.18,0.00) {$d(u)<t$};
    \node[below=3pt, font=\scriptsize, ink] at (2.45,0.00) {$t$};
    \node[below=3pt, font=\scriptsize, ink!80] at (4.52,0.00) {$d(v)\le d(x)$};
    \node[below=3pt, font=\scriptsize, ink] at (6.60,0.00) {$t+h_P$};
  \end{scope}
  \node[font=\footnotesize] at (3.42,-0.88)
    {(a) Settling a width-$h_P$ page across $[t,t+h_P)$};

  \begin{scope}[xshift=7.65cm]
    \filldraw[rounded corners=10pt, thick, draw=warm, fill=warm!12]
      (0.00,1.38) rectangle (2.25,3.02);
    \node[anchor=north west, font=\footnotesize, warm] at (0.12,2.94)
      {witness $K$};
    \node[anchor=south west, font=\scriptsize, warm!90!black] at (0.12,1.46)
      {$\mu(K)>B$};

    \fill[warm] (1.84,2.20) circle (2.5pt);
    \node[left=3pt, font=\footnotesize, warm!90!black] at (1.84,2.20) {anchor $z$};

    \filldraw[rounded corners=9pt, thick, dashed, draw=ink, fill=ink!4]
      (3.45,1.22) rectangle (7.30,3.16);
    \node[anchor=north east, font=\footnotesize, ink] at (7.18,3.09)
      {group $i$ ($\mu\le B$)};

    \filldraw[rounded corners=4pt, thick, draw=water, fill=water!14]
      (3.72,2.30) rectangle (6.98,2.62);
    \node[font=\scriptsize, water!90!black] at (5.35,2.46) {$P_1$ (width $h_1$)};

    \filldraw[rounded corners=4pt, thick, draw=water, fill=water!14]
      (3.72,1.84) rectangle (6.98,2.16);
    \node[font=\scriptsize, water!90!black] at (5.35,2.00) {$P_2$ (width $h_2$)};

    \filldraw[rounded corners=4pt, thick, draw=water, fill=water!14]
      (3.72,1.38) rectangle (6.98,1.70);
    \node[font=\scriptsize, water!90!black] at (5.35,1.54) {$P_3$ (width $h_3$)};

    \draw[thick, ink!65, <->, shorten >=2.5pt, shorten <=3.5pt]
      (1.84,2.20) -- (3.72,2.46);
    \draw[thick, ink!65, <->, shorten >=2.5pt, shorten <=3.5pt]
      (1.84,2.20) -- (3.72,2.00);
    \draw[thick, ink!65, <->, shorten >=2.5pt, shorten <=3.5pt]
      (1.84,2.20) -- (3.72,1.54);
    \node[font=\scriptsize, ink!80] at (2.82,2.72) {$\le\lambda_P h_P$};

    \fill[water!14] (1.42,0.06) rectangle (5.92,0.34);
    \draw[thick, ink!75, ->] (0.15,0.20) -- (7.20,0.20);
    \foreach \tx in {1.42, 2.17, 2.92, 4.42, 5.17, 5.92} {
      \draw[thick, water!85!black] (\tx,0.06) -- (\tx,0.34);
    }
    \draw[very thick, warm] (3.67,0.02) -- (3.67,0.38);
    \node[below=2pt, font=\scriptsize, warm] at (3.67,0.02) {$d(z)$};

    \draw[decorate, decoration={brace, amplitude=3pt}, water!90!black]
      (1.42,0.40) -- (5.92,0.40)
      node[midway, above=2pt, font=\scriptsize, water!90!black]
        {$d(z)\pm\lambda_P h_P$: $O(\lambda_P)$ intervals for $P$};

    \draw[decorate, decoration={brace, mirror, amplitude=2.5pt}, water!85!black]
      (4.42,-0.02) -- (5.17,-0.02)
      node[midway, below=2pt, font=\scriptsize, water!85!black] {$h_P$};
  \end{scope}
  \node[font=\footnotesize] at (11.32,-0.88)
    {(b) Witness-anchored group and active intervals};
\end{tikzpicture}
\caption{(a) A page $P$ of width $h_P$ owns a core $C_P\subseteq P$ and stores
the full radius-$(h_P-1)$ ball of every core vertex inside mass at most $B$.
Any shortest path to $x\in C_P$ with $d(x)\in[t,t+h_P)$ crosses $t$ on some
edge $uv$ and stays inside $P$ thereafter, so one visit at time $t$ settles all
core vertices of $P$ in $[t,t+h_P)$. (b) When a neighborhood becomes too dense
to widen further, the heavy cluster $K$ ($\mu(K)>B$) acts as a \emph{witness}
with anchor $z$. Pages sharing $K$ are packed greedily into groups of mass at
most $B$. Since every vertex of $P$ lies within $\lambda_P h_P$ of $z$, all
unweighted BFS estimates for $P$ fall inside $O(\lambda_P)$ intervals of width
$h_P$ around $d(z)$.}
\label{fig:sssp-overview}
\end{figure}
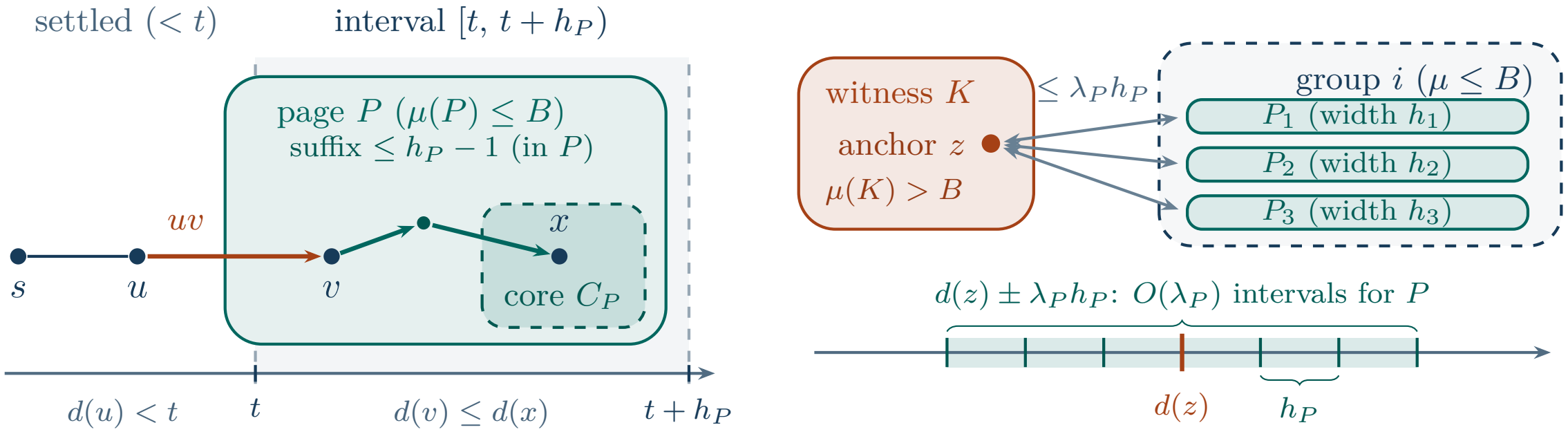

\paragraph{Ball layouts and anchored groups.}
A \emph{page} $P$ has a power-of-two \emph{width} $h_P$ and owns a nonempty
subset $C_P\subseteq P$ called its \emph{core}. The cores partition $V$, while
the pages themselves may overlap. For each non-overweight vertex
($\mu(v)\le B$), its page $P$ has mass $\mu(P)\le B$ and satisfies the padding
condition $\ball_G(x,h_P-1)\subseteq P$ for every $x\in C_P$, where
$\ball_G(x,r)=\{y\in V : \dist_G(x,y)\le r\}$. Any overweight vertex
($\mu(v)>B$) forms its own width-one singleton page whose incidence list is
streamed.

Many pages have mass much smaller than $B$. On a star whose hub $z$ has degree
above $B$, every leaf forms a width-one singleton page, so visiting pages
individually would take $\Omega(N)$ random I/Os. We therefore pack small pages
into $p=O(N/B)$ \emph{groups} of mass at most $B$ so that each group loads in
$O(1)$ I/Os. Packing unrelated pages together would still wake a group whenever
any of its pages becomes active. Instead, we pack pages into a group $i$ only
when they share a nearby \emph{anchor} vertex $z_i$ (such as the hub of the
star), meaning every vertex $v$ in a page $P$ of group $i$ satisfies
$\dist_G(v,z_i)\le\lambda_P h_P$ for a polylogarithmic \emph{anchor ratio}
$\lambda_P\ge 1$ (Figure~\ref{fig:sssp-overview}(b)). Let
$\Lambda_i=\sum_{P\text{ in group }i}\lambda_P$ be the aggregate anchor ratio
of group $i$. Each group also stores one contiguous list of outgoing
\emph{routes} recording every edge from a core vertex of the group to each
receiving page.

\paragraph{BFS on a ball layout.}
The padding condition lets a single disk load settle an entire interval of
$h_P$ distance levels (Figure~\ref{fig:sssp-overview}(a)). For each page $P$,
slice the nonnegative integers into aligned intervals $[t,t+h_P)$ of length
$h_P$, where $t$ is a multiple of $h_P$. Suppose every vertex at distance
strictly below $t$ has already settled with its exact distance. Consider any
core vertex $x\in C_P$ with true distance $d(x)\in[t,t+h_P)$, and follow a
shortest path from the source $s$ to $x$. Let $uv$ be the edge crossing $t$, so
$d(u)<t\le d(v)\le d(x)<t+h_P$. The remaining suffix from $v$ to $x$ has length
at most $h_P-1$ and therefore lies completely inside
$\ball_G(x,h_P-1)\subseteq P$. Once $u$ settles and sends the estimate
$T=d(u)+1$ across $uv$ to $P$ for time $t$, loading $P$'s group into memory at
time $t$ and running local Dijkstra inside $G[P]$ determines $d(x)$ for every
core vertex of $P$ in $[t,t+h_P)$.

Different pages can run at different widths on the same global clock. Each core
vertex $x\in C_P$ settles at time $t$, the start of the width-$h_P$ interval
containing $d(x)$. Since $t\le d(x)$, vertex $x$ always settles strictly before
any later interval $t'>d(x)$ that needs $x$ as the tail of a crossing edge. A
single external priority queue ordered by $(t,i)$ therefore synchronizes all
widths and processes all active pages of group $i$ at time $t$ in one disk
load.

To bound the I/O cost on unweighted graphs, note first that every vertex
settles at most once and emits its outgoing routes at most once. When total
page mass is $R=O(N)$, priority-queue operations take
$O(\log N\cdot\Scan(N))$ I/Os. It remains to bound how many times each group
$i$ is visited. For any page $P$ in group $i$, the anchor condition and the
triangle inequality place every $v\in P$ within distance $\lambda_P h_P$ of
$d(z_i)$. Since edges have unit length, every incoming estimate $T=d(u)+1$ to
$v$ satisfies $d(v)\le T\le d(v)+2$. All estimates sent to $P$ therefore fall
inside a single distance range of width $2\lambda_P h_P+2$ around $d(z_i)$,
which covers at most $O(\lambda_P)$ aligned intervals of spacing $h_P$
(Figure~\ref{fig:sssp-overview}(b)). Summing across all pages in group $i$
bounds its visits by $O(\Lambda_i)$. Once preprocessing produces $R=O(N)$,
$p=O(N/B)$ anchored groups, and $\max_i\Lambda_i=O(\log^3 N)$, unweighted BFS
runs in $O(\log^3 N\cdot\Scan(N))$ I/Os (Section~\ref{sec:clock}). The same
basic search also runs on uniform width-$r$ layouts with a finite distance
cutoff $D$. There are only $O(1+D/r)$ intervals in total, so no anchors are
needed and a search with cutoff $D=O(r\log N)$ takes $O(\log N\cdot\Scan(R))$
I/Os.

\paragraph{Constructing the layout by collective ball growing.}
To build the layout without knowing distances in advance, we perform
\emph{collective ball growing} directly on $G$, combining radius doubling in
the spirit of Savitch's algorithm~\cite{Sav70} with the size-capped
neighborhood growth of Spencer~\cite{Spe97,SS99} (Section~\ref{sec:grow}).
Growing a separate ball per vertex would take $\Omega(NB)$ space, so we grow
balls together inside shared pages of mass at most $B$. Over $O(\log N)$
\emph{doubling phases} $u\to 2u$, we maintain a set $A$ of \emph{active}
vertices equipped with uniform width-$u$ \emph{temporary pages} on the active
subgraph $H=G[A]$, starting from width-one singletons for all non-overweight
vertices. Vertices that can no longer double \emph{retire} from $A$ carrying a
heavy cluster of mass above $B$, called a \emph{witness}, which later supplies
their anchor (overweight vertices retire at width one as their own singleton
witnesses).

Because retired vertices are deleted from $H$, an active vertex within distance
$2u$ of an earlier retiree has a true radius-$2u$ ball in $G$ that leaves $H$.
Each doubling phase $u\to 2u$ therefore runs two steps on $H$, bootstrapped by
the width-$u$ temporary pages already in hand:
\begin{enumerate}
\item \emph{Boundary test.} Run a cutoff-$2u$ uniform-width search on $H$ from
all edges leaving $A$ to earlier retirees. Every reached active vertex retires
at width $u$ and inherits the witness of its nearest earlier retiree.
\item \emph{Doubling cover.} Every remaining active vertex $x$ now has its full
radius-$2u$ ball $\ball_G(x,2u)$ inside $H$. A deterministic ball-covering
primitive $\Cover(H,X,2u)$ resolves each such center $x$ either by packing
$\ball_H(x,2u)$ into a shared small set of mass at most $B$ (keeping total
small-set mass at most $2N$), or by assigning $x$ to a nearby heavy witness $K$
of mass above $B$ and diameter $\tO(u)$, retiring $x$ at width $u$ with $K$.
\end{enumerate}
The centers packed into small sets form the next active set $A_{\mathrm{new}}$,
and intersecting each small set with $A_{\mathrm{new}}$ yields the width-$2u$
temporary pages for the next phase. Because every vertex inside a newly created
witness retires in the same phase, all doubling witnesses are pairwise disjoint
sets of mass above $B$. There are therefore at most $N/B$ of them. Once the
width reaches $B$ (or $BW$ on weighted graphs), any vertex still active owns a
page of mass at most $B$ containing its entire connected component, which we
set aside separately to be solved in internal memory at query time.

Keeping temporary pages from all $O(\log N)$ doubling phases could blow up
space to $O(N\log N)$, since a vertex can appear in temporary pages at many
widths. Instead, we partition retired vertices by retirement width into batches
$X_r$ and rebuild \emph{final pages} for each batch $X_r$ ($r\ge 2$) on the
snapshot $H$ from phase $r/2\to r$ (width-one retirees become singleton final
pages). This keeps total final-page mass linear. To see why, consider any
vertex $y$ inside $\ball_G(x,r)$ for some $x\in X_r$. Since $x$ survived
$r/2\to r$ on $H$, vertex $y$ was still active then and cannot retire before
width $r/2$. Once $x$ retires during $r\to 2r$, any active $y$ lies within
distance $r<4r$ of the inactive vertex $x$, so the cutoff-$4r$ boundary test in
phase $2r\to 4r$ retires $y$ at width $2r$. Every vertex therefore enters the
covered balls of at most three retirement widths ($r/2$, $r$, and $2r$),
bounding total final-page mass by $O(N)$. Even though each individual ball
$\ball_H(x,r)$ has mass at most $B$, $\Cover$ can merge overlapping light balls
into a \emph{fresh} witness of mass above $B$. Stepping the cover radius down
by $\Theta(\log N)$ at most twice resolves these centers (by the third pass,
cluster diameter falls below $r$, so no witness can form) while creating at
most $O(N/B)$ fresh witnesses. Finally, packing pages that share a witness
greedily across widths into groups of mass at most $B$ and merging same-width
pages inside each group yields $O(N/B)$ anchored groups with
$\max_i\Lambda_i=O(\log^3 N)$.

\paragraph{Padded ball covers via bit splitting.}
The ball-covering primitive $\Cover(H,X,h)$ ($1\le h\le 2u$) must cover heavily
overlapping balls $\ball_H(x,h)$ in total small-set mass at most $2\mu(Y)$,
where $Y=\bigcup_{x\in X}\ball_H(x,h)$ (Section~\ref{sec:cover}). It repeatedly
applies a deterministic low-diameter partition of the remaining uncovered graph
into clusters of diameter $O(h\log^2 N)$ in which vertices carrying at least
$7/8$ of the total weight are \emph{padded} at radius $2h$, meaning their
cluster contains their entire radius-$2h$ ball. Whenever a vertex $y$ is padded
at radius $2h$, the triangle inequality gives
$\ball_H(x,h)\subseteq\ball_H(y,2h)$ for every center $x$ whose ball contains
$y$. Every such center $x$ is therefore resolved in the current iteration
(either into a small cluster of mass at most $B$ or into a large cluster that
becomes a witness), and $y$ drops out of all later iterations. Choosing vertex
weights that balance remaining graph mass against input-page memberships
shrinks both by a constant factor per iteration, keeping total emitted mass
linear in $\mu(Y)$ and total I/Os bounded by a geometric series.

To construct the padded partition deterministically in external memory, we
adapt the bit-by-bit identifier splitting of Rozho\v{n} et~al.~\cite{REGH22}
using bounded-cutoff uniform-width searches. Each vertex starts with its own
$\ell$-bit identifier as its label, and we refine vertices into cells sharing
the same processed bit prefix over $\ell$ bit steps. In each step, one
bounded-cutoff search measures distance inside each cell to the vertices whose
current bit is zero. Choosing a single global distance threshold $\theta$ from
$8\ell$ disjoint width-$4h$ strips to minimize strip weight ensures that at
most a $1/(8\ell)$ fraction of the weight lies within distance $2h$ of $\theta$.
Vertices within distance $\theta$ copy the full label of their nearest zero-bit
vertex, while farther vertices keep their own label. Across all $\ell$ bits, at
most $1/8$ of the weight ever enters a chosen strip, and every final cell shares
one label whose copies trace back to a single original owner within $\ell$
steps, giving diameter $O(h\log^2 N)$ in $O(\log^2 N\cdot\Scan(R))$ I/Os.

\paragraph{Extending to weighted shortest paths.}
After rescaling zero-length edges so that all working edge lengths are positive
integers in $[1,W]$ (with $W=N^{O(1)}$), the exact same doubling and covering
construction produces a ball layout of $O(N/B)$ anchored groups with
$\max_i\Lambda_i=O(\log^3 N)$, simply continuing until the width exceeds $BW$.
The only new hurdle arises during the search on a mixed-width layout. On a
weighted graph, a long suboptimal edge $uv$ entering a narrow page $P$ (for
example, a width-one leaf on a weighted star) can produce an estimate
$T=d(u)+w(uv)$ far larger than $d(v)$. Scheduling every such estimate directly
at $P$'s fine width-$h_P$ interval could wake $P$ repeatedly long after its
core has settled.

To prevent late long edges from waking narrow pages at fine scales, we route
each estimate $T$ through at most $O(\log N)$ progressively finer power-of-two
timestamps instead of scheduling it directly at its width-$h_P$ interval
(Section~\ref{sec:mixed}). A long edge $uv$ first arrives at $P$ at a coarse
power-of-two scale $q=\Theta(w(uv))$. Because $G$ is undirected, $d(u)$ and
$d(v)$ differ by at most $w(uv)=O(q)$, so this coarse arrival still lands
within $O(q)$ of $P$'s true distances. If $P$'s core has already settled, the
estimate is discarded immediately and never wakes $P$ at finer scales.
Otherwise, $P$ retains only the smallest early estimate per vertex and forwards
it to the next finer scale. Across all $O(\log N)$ scales, each group is still
visited only $O(\log N+\Lambda_i)=O(\log^3 N)$ times, yielding the same
$O(\log^3 N\cdot\Scan(N))$ I/O bound for weighted SSSP.

\subsection{Depth-first search}\label{sec:dfs-overview}

Depth-first search cannot rely on distance clustering because two adjacent
vertices, even neighbors of the root, can be the first and last vertices
discovered. On undirected graphs, however, DFS gives us freedom over the order
in which neighbors are explored. Suppose the graph contains a long unvisited
simple path $Q_i$. Whenever DFS first reaches $Q_i$ at any vertex $q$, we can
choose to follow the \emph{longer} of the two remaining sides of $Q_i$ from $q$
to its endpoint. Each such visit consumes at least half of $Q_i$'s remaining
vertices in one contiguous sweep and leaves a single unvisited subinterval of
at most half the length. Any simple path of length at most $n$ is therefore
entered at most $1+\lfloor\log_2 n\rfloor$ times. This halving principle
underlies the path-separator approach to parallel DFS~\cite{AA87,GGQ23}.

We call a family of vertex-disjoint simple paths a \emph{path layout} if
deleting those paths leaves connected components, called \emph{pieces}, each of
mass at most $B$. Every piece then fits in internal memory together with all of
its incident edges. Our DFS algorithm first constructs a path layout with
$k=\tO(\Scan(N))$ paths, and then builds a DFS forest from that layout in
$\tO(\Scan(N)+k)$ I/Os. Because there are only $\tO(\Scan(N))$ paths and each
is entered logarithmically many times, the search can afford a random disk
access per visit regardless of how the graph forces it to jump between paths.
We describe the search first to see why the path count $k$ is the main
bottleneck, and then explain how to build a layout with few paths.

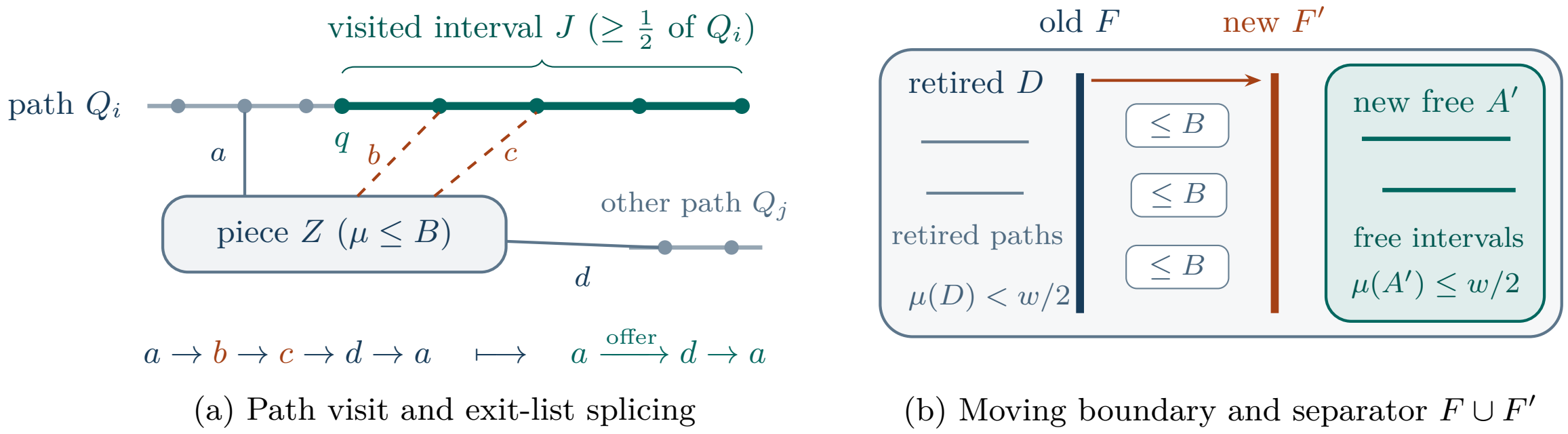
\begin{figure}[t]
\centering
\begin{tikzpicture}[font=\small, >={Stealth[length=4.6pt]}]
  \begin{scope}[xshift=0cm]
    \node[anchor=east, font=\footnotesize, ink] at (0.05,2.30) {path $Q_i$};
    \draw[very thick, ink!45] (0.15,2.30) -- (2.05,2.30);
    \draw[line width=2.2pt, water] (2.05,2.30) -- (5.95,2.30);
    \foreach \x in {0.45,1.10,1.70} {\fill[ink!55] (\x,2.30) circle (2pt);}
    \foreach \x in {2.05,3.00,3.95,4.95,5.95} {\fill[water] (\x,2.30) circle (2.2pt);}
    \node[below=3pt, font=\footnotesize, water] at (2.05,2.28) {$q$};

    \draw[decorate, decoration={brace, amplitude=3.5pt}, water!85!black]
      (2.05,2.62) -- (5.95,2.62)
      node[midway, above=3pt, font=\footnotesize] {visited interval $J$ ($\ge\frac12$ of $Q_i$)};

    \filldraw[rounded corners=7pt, thick, draw=ink!70, fill=ink!6]
      (0.30,0.68) rectangle (3.65,1.42);
    \node[font=\footnotesize, ink] at (1.98,1.05) {piece $Z$ ($\mu\le B$)};

    \draw[very thick, ink!45] (4.85,0.92) -- (6.15,0.92);
    \fill[ink!55] (5.20,0.92) circle (2pt);
    \fill[ink!55] (5.85,0.92) circle (2pt);
    \node[above=2pt, font=\scriptsize, ink!75] at (5.50,0.98) {other path $Q_j$};

    \draw[thick, ink!70] (1.10,1.42) -- (1.10,2.24)
      node[midway, left=1pt, font=\scriptsize, ink] {$a$};
    \draw[thick, warm, dashed] (2.20,1.42) -- (3.00,2.24)
      node[midway, left=1pt, font=\scriptsize, warm] {$b$};
    \draw[thick, warm, dashed] (2.95,1.42) -- (3.95,2.24)
      node[midway, right=1pt, font=\scriptsize, warm] {$c$};
    \draw[thick, ink!70] (3.65,0.98) -- (5.14,0.92)
      node[midway, below=2pt, font=\scriptsize, ink] {$d$};

    \node[font=\footnotesize, ink] at (3.15,-0.02)
      {$a\to\textcolor{warm}{b}\to\textcolor{warm}{c}\to d\to a
       \quad\longmapsto\quad
       \textcolor{water}{a\xrightarrow{\text{offer}} d\to a}$};
  \end{scope}
  \node[font=\footnotesize] at (3.05,-0.68)
    {(a) Path visit and exit-list splicing};

  \begin{scope}[xshift=7.30cm]
    \draw[rounded corners=9pt, thick, draw=ink!70, fill=ink!4]
      (0,0.05) rectangle (6.65,2.85);
    \node[anchor=north west, font=\footnotesize, ink] at (0.14,2.78)
      {retired $D$};
    \node[anchor=south west, font=\scriptsize, ink!80] at (0.14,0.16)
      {$\mu(D)<w/2$};

    \filldraw[rounded corners=7pt, thick, draw=water, fill=water!12]
      (4.35,0.20) rectangle (6.48,2.70);
    \node[anchor=north east, font=\footnotesize, water!90!black] at (6.38,2.63)
      {new free $A'$};
    \node[anchor=south east, font=\scriptsize, water!85!black] at (6.38,0.28)
      {$\mu(A')\le w/2$};

    \draw[very thick, water] (4.70,1.98) -- (6.15,1.98);
    \draw[very thick, water] (4.90,1.48) -- (6.20,1.48);
    \node[font=\scriptsize, water!85!black] at (5.45,1.02) {free intervals};

    \draw[line width=2.2pt, ink] (1.95,0.28) -- (1.95,2.62);
    \node[above=1pt, font=\footnotesize, ink] at (1.95,2.85) {old $F$};

    \draw[line width=2.2pt, warm] (3.85,0.28) -- (3.85,2.62);
    \node[above=1pt, font=\footnotesize, warm] at (3.85,2.85) {new $F'$};

    \filldraw[rounded corners=3pt, draw=ink!65, fill=white]
      (2.40,1.90) rectangle (3.40,2.32);
    \filldraw[rounded corners=3pt, draw=ink!65, fill=white]
      (2.45,1.22) rectangle (3.38,1.64);
    \filldraw[rounded corners=3pt, draw=ink!65, fill=white]
      (2.40,0.52) rectangle (3.40,0.94);
    \node[font=\scriptsize, ink!80] at (2.90,2.11) {$\le B$};
    \node[font=\scriptsize, ink!80] at (2.91,1.43) {$\le B$};
    \node[font=\scriptsize, ink!80] at (2.90,0.73) {$\le B$};

    \draw[thick, ink!65] (0.40,1.95) -- (1.45,1.95);
    \draw[thick, ink!65] (0.45,1.45) -- (1.40,1.45);
    \node[font=\scriptsize, ink!75] at (0.95,1.02) {retired paths};

    \draw[thick, warm, ->] (2.06,2.55) -- (3.72,2.55);
  \end{scope}
  \node[font=\footnotesize] at (10.62,-0.68)
    {(b) Moving boundary and separator $F\cup F'$};
\end{tikzpicture}
\caption{(a) During the search, each visit enters a layout path $Q_i$ at $q$,
consumes its longer remaining side $J$, and halves the unvisited interval. For
every untouched piece $Z$ adjacent to $J$, ordering $Z$'s exits in a circular
linked list (its exit list) by path position ensures that the exits landing in
$J$ form one contiguous segment ($b,c$). Deleting that segment and inserting a
single bridge pointer $a\to d$ updates $Z$'s offer without loading $Z$ from
disk. (b) During thinning on a connected graph $U$ of mass $w$, a moving
boundary $F$ of $\sigma=\lceil k/C\rceil$ stacks advances until the free side
drops to mass at most $w/2$. Returning the union $F\cup F'$ of the boundaries
immediately before and after that crossing round separates the old retired side
$D$ (mass $<w/2$), the new free side $A'$ (mass $\le w/2$), and fragments of
old pieces (mass $\le B$) between them.}
\label{fig:dfs-overview}
\end{figure}

\paragraph{Searching a path layout.}
Given a layout of $k$ paths, we isolate any prescribed root as a singleton path
(splitting the path containing it if needed), leaving at most $k+2$ paths with
union $Q$ (Section~\ref{sec:dfs-search}). In an undirected graph, a rooted
spanning forest is a valid DFS forest if and only if every edge connects an
ancestor and a descendant. To preserve this property as we grow the forest, it
suffices that every unattached connected component has all of its attached
neighbors along a single ancestor chain. We assign vertices \emph{attachment
ranks} as they join the forest. While $Q$ still has unattached vertices, we
pick the most recently attached vertex $v$ that can reach an unattached vertex
$q\in Q$ either by a direct edge or by a simple path whose interior lies inside
one piece. We attach that connecting interior below $v$, then perform a
\emph{visit} at $q$ by appending $q$ and the longer remaining side of $q$'s
layout path (if no attached vertex can reach $Q$, we start a new tree in $Q$,
choosing the prescribed root first if given). Because following any path from a
component's deepest attached neighbor stops at its first vertex of $Q$ inside a
single piece, this rule always enters every component from its deepest attached
neighbor and preserves the ancestor-chain invariant. Once $Q$ empties, each
remaining piece has mass at most $B$ and is finished in memory by local DFS.
Since each visit halves its path's remaining interval, the search makes only
$R=O\bigl((k+1)\log n\bigr)$ visits.

Loading the single entered piece per visit is affordable, whereas a single
consumed interval $J\subseteq Q$ can be adjacent to $\Theta(N/B)$ untouched
pieces. Opening every touched piece on disk would incur $\Omega(N)$ I/Os.
Notice that consuming $J$ plays a dual role for any untouched piece $Z$. Every
edge from $Z$ to $J$ ceases to be an \emph{exit} (an edge from $Z$ to an
unattached vertex of $Q$) and simultaneously becomes a newly attached entrance
into $Z$ whose endpoint on $J$ attached later than all previous neighbors of
$Z$. We therefore order each piece's exits by path identifier and position
along the path into a circular linked list called its \emph{exit list}, and
store an \emph{offer} (pairing $Z$'s latest attached neighbor with a live exit)
on one pointer of the list (Figure~\ref{fig:dfs-overview}(a)). Because $J$ is
contiguous along one path, all exits of $Z$ landing in $J$ form one contiguous
segment of its exit list. Deleting that segment removes all invalidated exits
and leaves at most one gap, which we splice with a single bridge pointer
carrying the latest neighbor on $J$ as $Z$'s updated offer, without reading $Z$
from disk. Only the single piece traversed to reach $q$ is loaded into memory
(at most $R$ times in total) and rebuilt locally.

To execute these pointer updates on disk without scanning all exit lists per
visit, we store all live offers and exit-list pointers in a single
tombstone-based logarithmic run index (an LSM-tree). Crucially, every path
position is range-queried at most once (when consumed by $J$), and every exit
list is queried by identifier only when discarded. Even obsolete records and
tombstones therefore match at most one range query over their lifetime, giving
$\tO(\Scan(N)+R)=\tO(\Scan(N)+k)$ I/Os in $O(N)$ disk space.

\paragraph{Constructing the path layout by recursive thinning.}
Starting from the trivial layout of $n$ singleton paths, we shrink the path
count to $\tO(\Scan(N))$ through a recursive separator construction
(Section~\ref{sec:dfs-thin}). A \emph{separator} of a connected graph $U$ of
mass $w$ is a family of vertex-disjoint simple paths whose deletion leaves
connected components of mass at most $w/2$. Our \emph{thinning} routine takes a
connected graph $U$ of mass $w>2B$ with a $k$-path layout and outputs a
separator of $O(k/\log^2 N)+\tO(w/B)$ paths together with child layouts on the
remaining components, increasing total paths by at most a $1+O(1/\log^2 N)$
factor, while running in $\tO(\Scan(N))$ I/Os batched across all disjoint
components at the same recursion depth simultaneously. Recursing on every
component of mass above $2B$ (and handling leaves of mass in $(B,2B]$ by an
in-memory DFS that extracts the unique simple path of vertices whose subtrees
have mass above $B$) runs to depth $O(\log N)$ and outputs a new layout with at
most $k/2+\tO(\Scan(N))$ paths. Repeating this thinning pass $O(\log N)$ times
reduces $n$ singletons to $\tO(\Scan(N))$ paths in $\tO(\Scan(N))$ I/Os.

To thin a connected instance $U$ of mass $w>2B$, if $k$ is already within a
polylogarithmic multiple of $w/B$ we simply output the input layout as the
separator. Otherwise, we place a small $1/C$ fraction of the input paths
($\sigma=\lceil k/C\rceil$ oriented \emph{stacks}) on a moving \emph{boundary}
$F$ (together with permanent \emph{guards}), leaving all remaining input paths
untouched as \emph{free intervals} on the \emph{free side} $A$, while
already-swept components form the \emph{retired side} $D$ with its own layout
of \emph{retired paths} (Figure~\ref{fig:dfs-overview}(b)). In each round, a
large batch of stacks advances simultaneously like DFS paths. Each
participating stack either \emph{empties} (retiring its whole stack and
vacating its slot) or acts as a \emph{sender}, departing from some vertex,
discarding the suffix strictly above it as a \emph{proper tail}, and following
a vertex-disjoint connection through one piece to a free interval or another
stack. Arrivals on a free interval pair left-to-right to join stacks (vacating
one slot per pair), an unpaired arrival halves its remaining subsegment, and
vacant slots refill from the longest remaining free intervals. To stop
discarded proper tails from linking behind the boundary into heavy retired
components, a stack $S_1$ can also \emph{transfer} into another stack $S_2$ at
a vertex $x$, appending $x$ together with whichever side of $S_2$ holds more
\emph{exposed} vertices (vertices adjacent to $A$).

Releasing tails from $F$ risks reconnecting $D$ to $A$ or merging small pieces
into heavy retired components of mass above $B$. A round is \emph{safe} if it
places at most $\eta t$ guards (for $\eta=\Theta(\log^{-4} N)$ and $t$
participating stacks), leaves no unguarded link from a released tail to a
surviving free interval or between two proper tails, and restricts transfers to
pairs with exposures within a factor of $3/2$ whose interiors touch no new free
vertices. Safety keeps $A$ shrinking and guarantees that every heavy retired
component contains a unique proper tail, so keeping those tails restores the
retired layout while adding only $O(k/\log^2 N)$ paths across the whole sweep.
A logarithmic coin credit on free intervals (matched by slot reserves)
amortizes interval arrivals, emptyings, and refills, while every transfer
concentrates exposure onto $S_1$ and drops the potential
$\sum_S\log_2(1+e(S))$ by a constant. Together these bound total stack
participations to $O(k\log^2 N)$, so polylogarithmically many rounds suffice as
long as each round advances an inverse-polylogarithmic fraction of stacks. As
soon as $\mu(A)$ drops to at most $w/2$, returning the union $F\cup F'$ of the
boundaries immediately before and after that crossing round separates $D$ (mass
$<w/2$), $A'$ (mass $\le w/2$), and fragments of old pieces (mass $\le B$)
caught between them using $O(k/\log^2 N)$ paths.

\paragraph{Finding a safe round by batched binary search.}
To construct one safe round in $\tO(\Scan(N))$ I/Os
(Section~\ref{sec:dfs-joins}), we partition the $\sigma$ stacks into
$O(\log N)$ exposure classes within a factor of $3/2$ and select a largest
class of size $p=\Omega(\sigma/\log N)$ (if its exposure is zero, emptying all
$p$ stacks immediately yields a safe round with zero guards). Processing stacks
one by one, always departing as close to a stack's top as possible and breaking
ties toward interval vertices, would leave zero forbidden links (any later link
would have offered an earlier stack a higher departure), but could reopen
pieces $\Omega(p)$ times. Instead, we simulate top-most departures across all
$p$ stacks simultaneously by \emph{batched binary search} over $O(\log N)$
iterations. In each iteration, every active stack splits its search segment
into a \emph{preferred} upper half and an \emph{ordinary} lower half. Rather
than forcing all $p$ stacks into a single congested round, a \emph{table
routing} subroutine builds a \emph{table} of $K$ candidate rounds (rows) in
which each stack sends at most once across the table and receives at most $C$
times. Each sent stack narrows its active segment to the half containing its
departure, while unsent stacks drop out as senders (remaining eligible
receivers).

After $O(\log N)$ iterations, every surviving sender narrows to a single
departure vertex, and every dropped sender proposes to empty in a row where it
does not receive, yielding $p$ proposals across the $K$ rows. Processing one
row at a time via time-forward processing, we greedily redirect any transfer
that can turn inside its piece to an unused interval vertex, then pack a
maximal vertex-disjoint collection of forbidden links. Every packed link from a
surviving sender departs strictly above its chosen departure and was therefore
a preferred \emph{upgrade} over its ordinary choice at the unique iteration
separating those two vertices. Each table compares favorably against any
row-free \emph{benchmark routing} obeying the same aggregate vertex and
receiver capacities. Whenever a benchmark serves all eligible senders, the
table leaves very few unsent (limiting dropouts after the first iteration), and
whenever a benchmark matches almost all sent choices, it can contain only few
upgrades (limiting links charged to each iteration). Summing over all
iterations bounds total packed links across all $K$ rows by $o(\eta p)$, so
selecting a highest-scoring row yields $t=\Omega(p/K)$ participating stacks and
blocks every remaining link with at most $\eta t$ guards.

\paragraph{Constructing routing tables via batched push-relabel.}
To construct each routing table in $\tO(\Scan(N))$ I/Os without chasing
augmenting paths across disk (Section~\ref{sec:dfs-switch}), we run a batched
external-memory \emph{push-relabel} algorithm. Each eligible sender starts with
one \emph{token} seeking a destination (an interval vertex of capacity $1$ per
row, or a receiving stack of capacity $C$ shared across rows), and integer
terminal heights carry a preference penalty on ordinary first edges so waiting
senders try preferred departures before ordinary ones. Inside each piece, we
store only the boundary \emph{contacts} of active routes and update them via
local \emph{switches} in the piece's split-vertex residual graph, enforcing
permanent \emph{row bans} so no stack appears twice in one row. Allowing one
unit of temporary excess at each destination decouples the pieces. We sweep
each row's pieces in fixed disk order via time-forward processing, executing
drop-one moves in memory and forwarding one combined state record per stack
between pieces. Whenever a sweep makes few moves, we permanently \emph{freeze}
the few moving endpoints before raising the height of every remaining unfrozen
waiting terminal by one. Freezing preserves the invariant that every possible
switch drops effective height by at most one, while a simple height potential
bounds total sweeps and frozen terminals polylogarithmically in $N$.

At termination, discarding one route per overfull destination yields the
feasible table $\mathcal{A}$. Overlaying any benchmark routing $\mathcal{B}$
onto $K$ reversed copies of each untrimmed row decomposes their difference into
residual-graph walks. Taking
$K=C^3$ keeps the total error from frozen terminals, row bans, and spliced
same-stack walks to $O(p)$, giving a single height-comparison inequality that
holds at every clipping scale $H\in[0,C]$. Reading this inequality at the full
height scale $H=C$ bounds missed eligible senders, while reading the same
inequality at the preference scale bounds upgrades, delivering both guarantees
needed for batched binary search.

\section{Preliminaries}\label{sec:prelims}

We work in the two-level external-memory model of Aggarwal and
Vitter~\cite{AV88}, where each I/O transfers an aligned block of $B\ge 1$
words between disk and an internal memory of $M$ words. Our algorithms use only
$M=O(B)$ internal words.
Reading or writing $x$ contiguous records takes $O(\Scan(x))$ I/Os, where
$\Scan(x)=1+x/B$.
Comparison sorting $x$ records takes
$\Sort(x)=\Theta\bigl((x/B)\log_{M/B}(x/B)\bigr)$ I/Os when $M\ge 2B$ and
$x>M$~\cite{AV88}. Under $M=O(B)$, two-way mergesort achieves
$\Sort(x)=\Theta\bigl(\Scan(x)\log(1+x/B)\bigr)$ I/Os.

We assume $N\ge 2$ and write
$\ell=\lceil\log_2 N\rceil=\Theta(\log N)$. Each word has $\Theta(\log N)$
bits, each record occupies a constant number of words, and all identifiers,
finite labels, and record counts are polynomially bounded in $N$.

\paragraph{Small instances and small blocks.}
If $N\le 2B$, the entire graph fits in internal memory and we solve the
problem directly without further I/Os, so Sections~\ref{sec:clock}--\ref{sec:cover}
assume $N>2B$. For DFS when $B\le \ell^2$, spending one I/O per vertex or edge
incidence already stays within our target bound. We sort the adjacency lists
and execute standard DFS using direct-addressed disk arrays and an external
stack, incurring $O(N)=O(\ell^2\Scan(N))=\tO(\Scan(N))$ I/Os after sorting.
Thus, Sections~\ref{sec:dfs-search}--\ref{sec:dfs-switch} assume
$\ell^2 < B < N/2$ and that $\ell$ is sufficiently large, absorbing bounded
values of $N$ into the hidden constants.

\paragraph{Edge lengths and distances.}
For BFS, every edge has unit length. For SSSP, Theorem~\ref{thm:common} allows
nonnegative integer edge lengths in $[0,N^{O(1)}]$, while our search and
shortest-path tree recovery require strictly positive lengths. If any edge has
length zero, we replace each edge length $w(e)$ by $w'(e)=n\cdot w(e)+1$.
Every simple path of original length $L$ and $k$ edges ($0\le k<n$) then has
new length $nL+k$, which preserves shortest paths (breaking ties by fewest
edges), keeps edge lengths polynomially bounded, and lets us recover every
finite original distance via integer division $\lfloor d'(v)/n\rfloor$. We
therefore assume without loss of generality that all edge lengths are positive
integers in $[1,W]$ with $W=N^{O(1)}$. In any subgraph $H$ of $G$, we
write $\ball_H(x,r)=\{y\in V(H) : \dist_H(x,y)\le r\}$ for the closed ball of
radius $r$ around $x$. Throughout Sections~\ref{sec:clock}--\ref{sec:cover},
the diameter of a vertex subset refers to its \defn{weak diameter} in the
ambient graph $H$~\cite{AP90,LS93}.

\subsection{Storing the graph}\label{sec:representation}

We assume the input is a simple undirected graph $G=(V,E)$ with vertex set
$V=\{0,\dots,n-1\}$ given in standard edge-list or adjacency-list format on
disk, with $N=n+2m$ (converting from arbitrary vertex labels or removing
self-loops and parallel edges takes $O(\Sort(N))$ I/Os).

Because representing a vertex requires space for both its own record
and its incident edges, we assign each vertex $v\in V$ and each subset
$S\subseteq V$ a \defn{mass}
\[
      \mu(v)=1+\deg_G(v),\qquad
      \mu(S)=\sum_{v\in S}\mu(v),\qquad \mu(V)\le N.
\]
The mass of a vertex is defined with respect to $G$ and remains fixed
when we pass to subgraphs. Any vertex set of mass at most $B$ therefore
fits in internal memory together with all of its incident edges in $G$,
including edges leaving the set. This leaves space to run a local graph
search alongside a constant number of file buffers.

To avoid spending one I/O per set when storing a collection of small
sets, we pack their records consecutively on disk so that neighboring
sets share boundary blocks. Likewise, when solving disjoint subproblems
together, we tag records by instance identifier and process all
instances in a single batch, so scanning $x$ records in total costs
$O(\Scan(x))$ I/Os across the entire collection.

\subsection{Operations on disk}\label{sec:operations}

Table~\ref{tab:primitives} summarizes the deterministic external-memory
primitives used in our algorithms. All of them run with $M=O(B)$ and linear
disk space ($O(\Scan(x))$ blocks).

\begin{table}[t]
\centering
\small
\begin{tabular}{@{}lll@{}}
\toprule
Primitive (input size $x=N^{O(1)}$) & I/Os ($M=O(B)$) & Implementation \\
\midrule
Sequential scan & $O(\Scan(x))=O(1+x/B)$ & contiguous disk read/write \\
Sorting and sorting joins & $O(\Sort(x))=O(\ell\Scan(x))$ & two-way mergesort~\cite{AV88} \\
External priority queue ($x$ ops) & $O(\ell\Scan(x))$ & Brodal et al.~\cite[Thm.~1]{PQ25} \\
Time-forward processing (DAG) & $O(\ell\Scan(x))$ & priority-queue sweep~\cite{CGGTVV95,MZTech03} \\
List ranking (path heads, ranks) & $O(\ell^2\Scan(x))=\tO(\Scan(x))$ & pointer doubling ($O(\ell)$ sorts) \\
Connected components & $O(\ell^3\Scan(x))=\tO(\Scan(x))$ & deterministic Bor\r{u}vka~\cite{CGGTVV95} \\
\bottomrule
\end{tabular}
\caption{Deterministic external-memory primitives used in our algorithms,
all running with $M=O(B)$ and linear disk space. The
priority-queue bound applies to $x$ insertions and minimum extractions starting
from an empty queue, and time-forward processing applies to a topologically
ordered DAG with $x$ vertices and edges.}
\label{tab:primitives}
\end{table}

\paragraph{Sorting and joining.}
We use sorting to group records by key, assign file offsets, and answer
batched lookups (also called \emph{sorting joins}). For example, to
annotate each edge with the component identifiers of its endpoints, we
sort the edges by their first endpoint, scan them alongside the vertex
file, and repeat for the second endpoint.

\paragraph{Time-forward processing.}
\emph{Time-forward processing}~\cite{CGGTVV95,MZTech03} is a standard
external-memory technique for evaluating a directed acyclic graph (DAG)
whose vertices are given in topological order, so every edge sends a
value forward to a later vertex. A sequential sweep processes the
vertices in topological order while maintaining pending edge messages in
an external priority queue keyed by destination vertex. When the sweep
reaches a vertex $v$, all messages along incoming edges to $v$ have
already been inserted and are extracted together. After evaluating $v$,
the sweep inserts its outgoing messages keyed by their destination
vertices, so each edge incurs one insertion and one extraction. In
particular, when processing a sequence of records that update shared
keys (such as counters), sorting occurrences by key links each occurrence
to the next position sharing that key, forming a DAG that time-forward
processing evaluates in one sweep. To implement time-forward processing
(as well as our shortest-path search in Section~\ref{sec:clock}), we use
the deterministic external priority queue of Brodal et
al.~\cite[Theorem~1]{PQ25}, keeping the current minimum in internal
memory so it can be inspected without extra I/Os.

\paragraph{Paths and components.}
Our DFS algorithm also manipulates vertex-disjoint paths and computes
connected components of induced subgraphs. External-memory list ranking
via pointer doubling computes each vertex's path head and rank, allowing
paths to be cut or concatenated by sorting on ranks, and deterministic
Bor\r{u}vka's algorithm~\cite{CGGTVV95} (using $O(\ell)$ contraction
rounds of sorting joins and pointer doubling) computes connected
components.

\section{I/O-Efficient Shortest Paths Given a Ball Layout}\label{sec:clock}

We prove Theorem~\ref{thm:common} by first designing a shortest-path algorithm
that operates on a carefully chosen layout of overlapping pages, and then showing how to
construct such a layout during preprocessing in Sections~\ref{sec:grow}
and~\ref{sec:cover}. Throughout this section, let $H$ be a subgraph of
$G$ with positive integer edge lengths, and consider a set of sources in which
each source $s$ carries a nonnegative integer starting label $\alpha(s)$. Given
a distance cutoff $D$, the algorithm \defn{settles} (i.e., permanently fixes the final
distance of) every reachable vertex $x\in V(H)$ with
\[
  d(x)=\min_s\bigl(\alpha(s)+\dist_H(s,x)\bigr)\le D,
\]
computing its distance $d(x)$ together with its least minimizing source
identifier $s(x)$. Labels are compared lexicographically as pairs $(m,s')$ of a
distance and a source identifier, while event times and cutoffs depend only on
the distance. Short searches with finite cutoffs and uniform page widths run
during preprocessing, whereas a single-source search starting at zero with
$D=\infty$ and mixed page widths computes exact distances on the final layout.
Table~\ref{tab:part1-notation} summarizes the notation used across
Sections~\ref{sec:clock}--\ref{sec:cover}.

\begin{table}[t]
\centering
\small
\begin{tabular}{@{}l p{0.78\textwidth}@{}}
\toprule
Symbol & Meaning in BFS and shortest-path construction \\
\midrule
$\ell$ & shorthand for one log factor $\ell=\lceil\log_2 N\rceil=\Theta(\log N)$ \\
\addlinespace[2pt]
$\mu(v)$ & vertex mass $1+\deg_G(v)$, with $\mu(S)=\sum_{v\in S}\mu(v)$ and $\mu(V)\le N$ \\
\addlinespace[2pt]
$P$, $C_P$, $h_P$ & page $P\subseteq V(H)$, owned core $C_P\subseteq P$, and power-of-two width $h_P$ satisfying~\eqref{eq:pad} \\
\addlinespace[2pt]
$R$, $p$, $\lambda_P$, $\Lambda_i$ & total page mass $\sum_P\mu(P)$, group count, anchor ratio $\dist_H(v,z_i)\le\lambda_P h_P$, and group sum $\sum_{P\text{ in group }i}\lambda_P$ \\
\addlinespace[2pt]
$g$, $F$ & width-reduction factor $g=2^{4+\lceil\log_2\ell\rceil}=\Theta(\ell)$ and cover diameter factor $F=g^2=\Theta(\ell^2)$ (Section~\ref{sec:grow}) \\
\addlinespace[2pt]
$W$, $U$ & maximum edge length $W=N^{O(1)}$ and stopping width $U=2^{\lceil\log_2(BW)\rceil}$ \mbox{(Section~\ref{sec:grow})} \\
\addlinespace[2pt]
$X_r$, $Z_r$ & vertices retiring at width $r$, and union $\bigcup_{x\in X_r}\ball_G(x,r)$ of their radius-$r$ balls (Section~\ref{sec:grow}) \\
\bottomrule
\end{tabular}
\caption{Summary of notation used across Sections~\ref{sec:clock}--\ref{sec:cover}.}
\label{tab:part1-notation}
\end{table}

Conceptually, the algorithm operates like bucketed Dijkstra,
$\Delta$-stepping~\cite{MS03}, or radius-stepping~\cite{BGST16} with a locally
chosen step size $h_P$ per page $P$ (smaller in dense regions, larger in sparse
regions). As in the parallel neighborhood-radius algorithms of
Spencer~\cite{Spe97}, Shi and Spencer~\cite{SS99}, and Blelloch
et~al.~\cite{BGST16}, each vertex's step size is governed by the radius at
which its local neighborhood reaches a target size (here, mass $B$). Rather
than storing separate per-vertex neighborhoods or advancing a single global
threshold per round, however, our pages share overlapping neighborhoods in
linear disk space and run on independent per-page clocks. Storing the
radius-$(h_P-1)$ neighborhood inside the page $P$ lets a single in-memory Dijkstra pass
settle an entire aligned interval of $h_P$ distance levels in one disk visit. Below, we define pages, groups, and routes, give a simple
shortest-path algorithm for uniform widths, extend it to weighted mixed widths
by stepping estimates through power-of-two timestamps, prove visit bounds for
both regimes, and reduce Theorem~\ref{thm:common} to constructing a ball layout
(Lemma~\ref{lem:layout}).

\subsection{Ball layout definitions}\label{sec:pages-routes}

Let $H=(V(H),E(H))$ be the subgraph of $G$ on which the algorithm runs.
A \defn{ball layout} of $H$ consists of a collection of overlapping pages packed
into groups, together with their outgoing route lists, defined as follows. A
\defn{page} $P\subseteq V(H)$ owns a nonempty subset $C_P\subseteq P$, called
its \defn{core}, and carries a power-of-two \defn{width} $h_P\ge 1$. The cores
partition $V(H)$, while pages may overlap. Each page satisfies
\begin{equation}\label{eq:pad}
  \ball_H(x,h_P-1)\subseteq P \quad (x\in C_P),
  \qquad \mu(P)\le B,
\end{equation}
where $\mu(v)=1+\deg_G(v)$ is the vertex mass in $G$. In other words, $P$
contains the entire radius-$(h_P-1)$ ball in $H$ around each of its core
vertices, and its total vertex mass is at most $B$. 

Because $H$ is a
subgraph of $G$, we have $\deg_H(v)\le\deg_G(v)$, so each page $P$ with
$\mu(P)\le B$ fits in $O(1)$ disk blocks and in internal memory together with
all of its edges in $H$ (small pages are packed into block-sized groups below
so that disk reads stay full). As an exception to $\mu(P)\le B$, any
vertex $v\in V(H)$ with $\mu(v)>B$ forms its own width-one singleton page
$P=C_P=\{v\}$ with $h_P=1$, called an \emph{overweight singleton}. Its induced subgraph $H[\{v\}]$ has no edges, and
no other page can contain $v$ because every other page has mass at most $B$.

Intuitively, the padding condition $\ball_H(x,h_P-1)\subseteq P$
in~\eqref{eq:pad} ensures that once the algorithm has settled all vertices at
distance strictly less than $t$, a single disk visit loading $P$ can settle
every core vertex $x\in C_P$ with distance in $[t,t+h_P)$
(Figure~\ref{fig:sssp-overview}(a)). Indeed, any shortest path to $x$ that
enters the interval $[t,t+h_P)$ at some vertex $v$ (with
$t\le d(v)\le d(x)<t+h_P$) has at most $h_P-1$ remaining distance from $v$ to
$x$, so the entire suffix from $v$ to $x$ stays inside
$\ball_H(x,h_P-1)\subseteq P$. Running Dijkstra locally in $H[P]$ from those
incoming distances therefore computes exact distances for all core vertices in
$[t,t+h_P)$ without accessing the rest of the graph.

\paragraph{Groups and routes.}
We pack pages into $p$ \defn{groups} numbered $1,\dots,p$ of total mass at most
$B$, with each overweight singleton forming its own group. On disk, group $i$
stores only the induced subgraphs $H[P]$ and one settled flag per core vertex
for each page $P$ in group $i$. Because every non-singleton group has total
mass at most $B$ and every overweight singleton has a zero-edge induced graph
$H[\{v\}]$, loading or updating any group takes $O(1)$ I/Os. Write
$R=\sum_P\mu(P)$ for the total page mass, counting repeated vertex memberships
with multiplicity.

When a vertex $u$ settles, standard Dijkstra relaxes each incident edge
$uv\in E(H)$ to notify $v$. Here, however, $v$ may appear in multiple
overlapping pages $P'$ (not only the page that owns $v$), and a shortest path
to a core vertex of $P'$ can enter $P'$ through $v$. When $u$ settles, we must
therefore send the distance estimate across $uv$ to \emph{every} page $P'$
containing $v$. To do this without random lookups during the search, we
precompute an expanded outgoing adjacency list for each group. Specifically, a
\defn{route} is a pair $(uv,P')$ with $uv\in E(H)$ and $v\in P'$, stored with
the edge length $w(uv)$, the group containing $P'$, and the width $h_{P'}$. For
each group $i$, all outgoing routes from vertices owned by group $i$ (that is,
$u\in C_P$ for some page $P$ in group $i$) are stored consecutively on disk as
group $i$'s \defn{route list}. Whenever a visit to group $i$ settles at least
one vertex, the algorithm scans group $i$'s route list sequentially to emit
estimates for the newly settled vertices.

Let $a_i$ be the number of routes in group $i$'s route list. Although an edge
$uv$ creates one route per page containing $v$, counting each route $(uv,P')$
by its receiving membership $v\in P'$ bounds the total length of all route
lists by the total page mass:
\begin{equation}\label{eq:routes}
  \sum_{i=1}^p a_i = \sum_{P'}\sum_{v\in P'}\deg_H(v) \le R.
\end{equation}
We construct all induced subgraphs $H[P]$ and group route lists in
$O(\ell\Scan(R))$ I/Os and $O(B+R)$ disk words using a constant number of
sorting joins. Joining the edge incidences of $H$ with the page memberships at
each vertex $v$ produces the at most $R$ route records $(uv,P')$ (when
$\mu(v)\le B$, $v$'s incidences fit in $O(B)$ memory while streaming its
memberships, whereas when $\mu(v)>B$, $v$ belongs only to its own singleton
page). Filtering for $u\in P'$ extracts the internal edges of each $H[P']$, and
sorting routes by the owning group of $u$ lays out every group's route list
contiguously. Overweight singletons thus execute identically to all other
groups, with an empty internal graph $H[\{v\}]$ and their outgoing routes
stored on their route list.

\paragraph{Anchored groups and layout requirements.}
The page and group definitions above are enough to guarantee that our
shortest-path algorithms compute exact distances, but controlling the number of
disk visits to each group requires one more packing property. Because each disk
read loads an entire group, packing small pages from far-apart parts of the
graph into the same group would wake that group up at many unrelated distances
from the source. Instead, we pack pages into the same group only when they all
lie near a common reference vertex in $H$.

Formally, we say that group $i$ has an \defn{anchor} $z_i\in V(H)$ with
\emph{anchor ratios} $\lambda_P\ge 1$ if
\begin{equation}\label{eq:anchor}
  \dist_H(v,z_i)\le\lambda_P h_P
  \qquad\text{for every page $P$ in group $i$ and every $v\in P$,}
\end{equation}
and we write $\Lambda_i=\sum_{P\text{ in group }i}\lambda_P$ for the group's
aggregate anchor ratio. Intuitively, \eqref{eq:anchor} says that every vertex
in page $P$ lies within $\lambda_P$ page-widths of the shared anchor $z_i$. By
the triangle inequality, the true distances from the source to all vertices in
$P$ fall within $\lambda_P h_P$ of $d(z_i)$, spanning only $O(\lambda_P)$
width-$h_P$ intervals around $d(z_i)$. Summing these ratios over all pages in
group $i$ gives $\Lambda_i$, which directly bounds how many times group $i$ can
be visited during the search (Sections~\ref{sec:direct} and~\ref{sec:mixed}). The algorithm
never needs to know $z_i$ or $d(z_i)$, as anchors appear only in the analysis.

In our construction, two kinds of layouts arise. During preprocessing
(Sections~\ref{sec:grow} and~\ref{sec:cover}), every page in a layout has the
same width $r$ (a \defn{uniform-width} layout) and each search stops at a short
cutoff $D=O(r)$, leaving only $O(1)$ intervals in total so no anchors are
needed. For the final layout, different pages have different widths (a
\defn{mixed-width} layout) and the search runs with $D=\infty$, so anchored
groups are essential. The following lemma states the exact layout guarantee
that Sections~\ref{sec:grow} and~\ref{sec:cover} construct for the final
search.

\begin{lemma}[Constructing a ball layout]\label{lem:layout}
Given $G$, we can deterministically construct a ball layout (with page widths
at most $N^{O(1)}$ and total page mass $R=\sum_P\mu(P)$) packed into $p$
anchored groups satisfying~\eqref{eq:anchor} such that
\[
  R=O(N),\qquad p=O(N/B),\qquad
  \max_{1\le i\le p}\Lambda_i=O(\ell^3),
\]
using $O(\ell^3\Scan(N))$ worst-case I/Os, $M=O(B)$ internal memory, and $O(N)$
words on disk. Any connected components of $G$ of mass at most $B$ are set
aside separately (each stored with its incident edges), and the ball layout
covers the remaining graph.
\end{lemma}

\subsection{The basic search algorithm and its analysis}\label{sec:direct}

Recall that a page $P$ of width $h_P$ stores the radius-$(h_P-1)$ neighborhood
around every core vertex $x\in C_P$. For each page $P$, we partition the
nonnegative integers into fixed intervals of length $h_P$, namely
$[0,h_P),\ [h_P,2h_P),\ [2h_P,3h_P),\ \dots$, and write
$b_q(T)=q\lfloor T/q\rfloor$ for the starting endpoint of the width-$q$
interval containing an integer $T\ge 0$ (for any power of two $q\ge 1$). For
any core vertex $x\in C_P$, let $[t,t+h_P)$ be the interval containing its true
distance $d(x)$, so $t=b_{h_P}(d(x))$ is its \defn{settling time}. Following an
optimal path to $x$ into $[t,t+h_P)$, either a source starts inside $[t,t+h_P)$
or some edge $uv$ crosses $t$ with $d(u)<t\le d(v)\le d(x)<t+h_P$. In the
latter case, $u$ settles strictly before time $t$ and sends the estimate
$T=d(v)$ to page $P$ for time $b_{h_P}(T)=t$, while the remaining suffix from
$v$ to $x$ has length at most $h_P-1$ and stays inside $P$ by~\eqref{eq:pad}.
The algorithm never knows $d(x)$ in advance. Instead, it processes events in
increasing order of delivery time $t$, running local Dijkstra inside $H[P]$ at
time $t$ to settle all core vertices of $P$ with distances in $[t,t+h_P)$ while
leaving vertices at distance at least $t+h_P$ for their own later intervals.

Next, we give the basic algorithm (Algorithm~\ref{alg:basic}) for computing
distances on $H$ from a set of sources $\{(s,\alpha(s))\}$ up to cutoff $D$
(for a single-source query, there is one source with $\alpha(s)=0$ and
$D=\infty$). The algorithm maintains an external priority queue $Q$ whose
entries are candidate distance estimates $(v,(T,s'),P)$, representing a walk of
cost $T$ from source $s'$ to vertex $v\in P$. Each entry is keyed
lexicographically by $(t,i)$, where $t$ is its delivery time and $i$ is the
group containing $P$, so extracting all entries sharing the least key $(t,i)$
processes all active pages of group $i$ at time $t$ in a single disk load.

\begin{algbox}{Basic Search on a Ball Layout}{alg:basic}
Input: ball layout of $H$, sources $\{(s,\alpha(s))\}$, and distance cutoff $D$.
\begin{enumerate}[label=\textbf{\arabic*.},leftmargin=2em,topsep=3pt,itemsep=2pt]
  \item Mark all core vertices unsettled and initialize an empty external priority queue $Q$ of events keyed lexicographically by $(t, i)$ (delivery time, receiving group).
  \item \textbf{For} each source $s$ with $\alpha(s)\le D$ and each page $P\ni s$ (in group $i$):\\
  \hspace*{1.2em}insert $(s,\, (\alpha(s),s),\, P)$ into $Q$ with key $\bigl(b_{h_P}(\alpha(s)),\, i\bigr)$.
  \item \textbf{While} $Q$ is nonempty:
  \begin{enumerate}[label=(\alph*),leftmargin=1.8em,topsep=2pt,itemsep=2pt]
    \item Extract all events sharing the least key $(t,i)$ and load group $i$ into memory (we call this iteration a \emph{visit} to group $i$ at time $t$).
    \item \textbf{For} each page $P$ in group $i$ that received an event: keep only the lexicographically least estimate $(T,s')$ per vertex $v\in P$, and run Dijkstra locally in $H[P]$ from those estimates.
    \item \textbf{For} each such page $P$ and each unsettled core vertex $x\in C_P$ whose local label $(m,s')$ satisfies $m<t+h_P$ and $m\le D$: mark $x$ settled with final label $(m,s')$ and write $(x,m,s')$ to the output stream.
    \item \textbf{If} at least one vertex in group $i$ settled, write back group $i$'s updated settled flags and scan its outgoing route list. \textbf{For} each route $(uv,P')$ (to group $i'$) from a newly settled vertex $u$ with label $(m,s')$, set $T=m+w(uv)$. If $T\le D$ and $b_{h_{P'}}(T)>m$, insert $(v,(T,s'),P')$ into $Q$ with key $\bigl(b_{h_{P'}}(T),\, i'\bigr)$.
  \end{enumerate}
\end{enumerate}
\end{algbox}

The priority queue $Q$ is implemented using Brodal et
al.~\cite[Theorem~1]{PQ25}. During Step~3(a)--(b), we stream the extracted
events for $(t,i)$ and retain only one minimum estimate per $(P,v)$ in memory,
which fits in $O(B)$ words because group $i$ has at most $B$ page-vertex
memberships (or one for an overweight singleton). In Step~3(d), since
$T=m+w(uv)>m$, the filter $b_{h_{P'}}(T)>m$ holds precisely when the edge $uv$
crosses the interval boundary $t'=b_{h_{P'}}(T)$ from $m<t'$ into
$[t',t'+h_{P'})$. Edges that stay within the same interval ($t'\le m<T$) do not
need to be forwarded, because any optimal path to a core vertex $x\in C_{P'}$
with $d(x)\in[t',t'+h_{P'})$ entered that interval earlier and stays inside
$H[P']$ thereafter.

\begin{lemma}[Exact settling time]\label{lem:deadline}
Under Algorithm~\ref{alg:basic}, every reachable vertex $x\in V(H)$ with $d(x)\le D$ settles
at time $b_{h_P}(d(x))$ in its owning page $P$, with its exact distance $d(x)$
and least minimizing source $s(x)$. No other vertex settles.
\end{lemma}
\begin{proof}
Every event $(v,(T,s'),P)$ in $Q$ corresponds to a walk in $H$ from source $s'$
to $v$ of total cost $T$ ($\alpha(s')$ plus edge lengths), so local Dijkstra
never assigns any vertex $x$ a label smaller than $(d(x),s(x))$ (the
\emph{walk bound}). Moreover, every event for page $P$ has delivery time
$t=b_{h_P}(T)\le T$ divisible by $h_P$. Local Dijkstra in $P$ at visit $(t,i)$
therefore starts from distances at least $t$, so every vertex settled in
Step~3(c) has distance $m\in[t,t+h_P)$ (meaning $b_{h_P}(m)=t$) and every
outgoing event emitted in Step~3(d) has delivery time
$b_{h_{P'}}(T)>m\ge t$. Since Step~3(a) extracts all events for $(t,i)$ before
Step~3(d) inserts new ones, extracted keys $(t,i)$ strictly increase, each pair
$(t,i)$ is visited at most once, and visits at the same time $t$ do not
interact (the \emph{monotone-clock invariant}).

We induct on $t\ge 0$ that before any visit at time $t$, the settled vertices
are precisely the reachable vertices $y\in V(H)$ with $d(y)\le D$ and
$b_{h_{P_y}}(d(y))<t$, each with its exact optimal pair $(d(y),s(y))$, where
$P_y$ owns $y$. The base case $t=0$ is vacuous since delivery times are
nonnegative. For the inductive step, fix a reachable core vertex $x\in C_P$
with $d(x)\le D$ and $b_{h_P}(d(x))=t$, and let $\pi$ be an optimal path from
$s=s(x)$ to $x$. By optimal substructure, every vertex $w$ on $\pi$ has optimal
pair $(d(w),s)$ (with $d(s)=\alpha(s)$). Let $v$ be the first vertex on $\pi$
with $d(v)\ge t$. Then $t\le d(v)\le d(x)<t+h_P$, so $b_{h_P}(d(v))=t$ and the
suffix of $\pi$ from $v$ to $x$ has length at most $h_P-1$, lying entirely in
$\ball_H(x,h_P-1)\subseteq P$ by~\eqref{eq:pad}. If $v=s$, Step~2 inserted
$(s,(\alpha(s),s),P)$ for time $t$. Otherwise, $v$'s predecessor $u$ on $\pi$
has $b_{h_{P_u}}(d(u))\le d(u)<t$ and $d(u)<D$, so by the induction hypothesis
$u$ settled before time $t$ with $(d(u),s)$ and Step~3(d) inserted
$(v,(d(v),s),P)$ for time $b_{h_P}(d(v))=t>d(u)$. In either case, $P$ receives
$(d(v),s)$ at time $t$, so local Dijkstra along the suffix in $H[P]$ assigns
$x$ a label at most $(d(x),s(x))$. By the walk bound it equals $(d(x),s(x))$,
and Step~3(c) settles $x$ at time $t$.

Conversely, if an unsettled vertex $y\in C_{P'}$ settles at time $t$ with label
$(m,s')$, then $m\le D$ and $b_{h_{P'}}(m)=t$ by Step~3(c) and the
monotone-clock invariant. The walk bound gives $d(y)\le m\le D$ (so $y$ is
reachable and $b_{h_{P'}}(d(y))\le t$), while the induction hypothesis gives
$b_{h_{P'}}(d(y))\ge t$ because $y$ was unsettled before time $t$. Hence
$b_{h_{P'}}(d(y))=t$, so $y$ settles with $(d(y),s(y))$ by the forward
direction, completing the induction. Since each vertex settles at most once and
Step~3(d) emits events only when a vertex settles, $Q$ eventually empties.
\end{proof}

Because Lemma~\ref{lem:deadline} ensures that every vertex settles at most once,
Algorithm~\ref{alg:basic} emits at most $R$ route estimates across the entire
search, so the priority queue takes $O(\ell\Scan(R))$ I/Os. Each visit to a
group costs at least one I/O even if it processes a single event, so the
remaining work is to bound how many distinct times each group is visited. The
next lemma analyzes the two settings in which Algorithm~\ref{alg:basic} runs
directly: short uniform-width searches (used during preprocessing on weighted or
unweighted graphs) and full unweighted BFS with mixed page widths.

\begin{lemma}[I/O bounds for Algorithm~\ref{alg:basic}]\label{lem:basic-io}
Let $p$ be the number of groups and $R=\sum_P\mu(P)$ be the total page mass.
Including setup, Algorithm~\ref{alg:basic} uses $O(B+R)$ disk words and $O(B)$
internal words and satisfies the following I/O bounds:
\begin{enumerate}[label=\textup{(\roman*)}]
\item\label{it:uniform} \emph{Uniform width.} If all pages have common width
$r$, pages are packed greedily into groups of mass at most $B$ (with each
overweight singleton in its own group), and $D$ is finite, then
Algorithm~\ref{alg:basic} takes $O\bigl((\ell+D/r)\Scan(R)\bigr)$ I/Os.
\item\label{it:unweighted} \emph{Unweighted BFS (mixed widths).} Suppose $H$ is
unweighted ($w(e)=1$ for all $e\in E(H)$), $D=\infty$, there is a single source
$s$ with $\alpha(s)=0$, and each group $i\in\{1,\dots,p\}$ is nonempty and has
an anchor $z_i\in V(H)$ with parameters $\lambda_P\ge 1$
satisfying~\eqref{eq:anchor}, where $\Lambda_i=\sum_{P\text{ in group }i}\lambda_P$
and $\Lambda=\max_{1\le i\le p}\Lambda_i$. Then
Algorithm~\ref{alg:basic} takes
\[
  O\left(\ell\Scan(R)+\Lambda\left(p+\frac{R}{B}\right)\right)
\]
I/Os. In particular, on the layout of Lemma~\ref{lem:layout} ($R=O(N)$,
$p=O(N/B)$, $\Lambda=O(\ell^3)$), Algorithm~\ref{alg:basic} takes
$O(\ell^3\Scan(N))=O(\log^3 N\cdot\Scan(N))$ I/Os.
\end{enumerate}
\end{lemma}
\begin{proof}
In both parts, setup (Section~\ref{sec:pages-routes}) takes $O(\ell\Scan(R))$
I/Os and $O(B+R)$ disk words, and writing final settled labels sequentially
takes $O(\Scan(R))$ I/Os. Step~2 inserts at most $R$ source events, and by
Lemma~\ref{lem:deadline} and~\eqref{eq:routes} at most $R$ route events are
emitted, so $Q$ handles at most $2R$ insertions and extractions in
$O(\ell\Scan(R))$ I/Os and $O(B+R)$ disk words~\cite[Theorem~1]{PQ25}. During
each visit to group $i$, loading and updating the group takes $O(1)$ I/Os, and
scanning its outgoing route list of length $a_i$ (when at least one vertex
settles) takes $O(1+a_i/B)$ I/Os.

\paragraph{Uniform width.}
Because all pages share width $r$, every event delivery time is a multiple of
$r$ in $[0,D]$, giving at most $1+\lfloor D/r\rfloor$ distinct event times.
Under greedy packing, every overweight singleton has mass strictly greater than
$B$, and every consecutive pair of remaining groups has combined mass strictly
greater than $B$, so $p=O(\Scan(R))$. At each distinct event time, each group
$i$ is visited at most once, so summing over all groups costs
$O\bigl(p+\sum_{i=1}^p a_i/B\bigr)=O(\Scan(R))$ I/Os per event time
by~\eqref{eq:routes}. Multiplying by $1+\lfloor D/r\rfloor$ and adding
$O(\ell\Scan(R))$ proves~\ref{it:uniform}.

\paragraph{Unweighted BFS (mixed widths).}
Fix a group $i$ with anchor $z_i$. To bound the I/O cost of group $i$, we bound
the number of distinct timestamps at which it can receive an event. By~\eqref{eq:anchor}, every vertex in
group $i$ has finite distance to $z_i$ and thus lies in the same connected
component of $H$ as $z_i$. If $z_i$ is unreachable from $s$, no vertex in or
adjacent to group $i$ is reachable, so group $i$ is never visited. Assume now
that $d(z_i)<\infty$.

Fix any page $P$ in group $i$ and any vertex $v\in P$. Because
$\dist_H(v,z_i)\le\lambda_P h_P$ by~\eqref{eq:anchor} and $H$ is undirected,
the triangle inequality keeps $v$'s true distance close to $d(z_i)$:
\[
  d(z_i)-\lambda_P h_P\le d(v)\le d(z_i)+\lambda_P h_P.
\]
Now consider any route event $(v,(T,s),P)$ sent to $v$ in Step~3(d) across an
edge $uv\in E(H)$. Because $H$ is unweighted and undirected, $d(u)$ and $d(v)$
differ by at most $1$ ($d(v)-1\le d(u)\le d(v)+1$). Adding $w(uv)=1$ keeps the
estimate $T$ within $2$ of $d(v)$:
\[
  d(v)\le T=d(u)+1\le d(v)+2.
\]
Combining these two bounds places every estimate $T$ sent to page $P$ inside
the range $[d(z_i)-\lambda_P h_P,\ d(z_i)+\lambda_P h_P+2]$, which has width
$2\lambda_P h_P+2$. Since each delivery time $t=b_{h_P}(T)$ is the start of the
width-$h_P$ interval containing $T$, any range of width $L$ intersects at most
$L/h_P+2$ such intervals. Because $\lambda_P\ge 1$ and $h_P\ge 1$, all route
events arriving at $P$ hit at most
$(2\lambda_P h_P+2)/h_P+2\le 2\lambda_P+4=O(\lambda_P)$ distinct timestamps.

Including the at most one visit from Step~2 at time $0$, summing over all pages
$P$ in group $i$ (recalling the aggregate anchor ratio
$\Lambda_i=\sum_{P\text{ in group }i}\lambda_P\ge 1$, since group $i$ is
nonempty) bounds the total visits to group $i$ by $O(\Lambda_i)$, costing
$O\bigl(\Lambda_i(1+a_i/B)\bigr)$ I/Os. Summing over $i=1,\dots,p$ using
$\Lambda_i\le\Lambda$ and~\eqref{eq:routes} ($\sum_{i=1}^p a_i\le R$) yields
$O\bigl(\Lambda(p+R/B)\bigr)$ I/Os for all visits. Adding the $O(\ell\Scan(R))$ setup and priority-queue cost proves~\ref{it:unweighted}.
In particular, substituting the bounds $R=O(N)$, $p=O(N/B)$, and
$\Lambda=O(\ell^3)$ from the layout of Lemma~\ref{lem:layout} gives
$O\bigl(\ell\Scan(N)+\ell^3(N/B+N/B)\bigr)=O(\ell^3\Scan(N))=O(\log^3 N\cdot\Scan(N))$
I/Os.
\end{proof}

Handling components of mass at most $B$ directly in internal memory (as in
Section~\ref{sec:layout-goal}), Algorithm~\ref{alg:basic} and
Lemma~\ref{lem:layout} therefore already prove Theorem~\ref{thm:common} for
unweighted BFS.

\subsection{Weighted mixed-width search}\label{sec:mixed}

In Section~\ref{sec:direct}, the unweighted BFS bound of
Lemma~\ref{lem:basic-io}\ref{it:unweighted} relied on unit edge weights to keep
every incoming estimate $T=d(u)+1$ inside $[d(v),d(v)+2]$ and thus within a
window of width $2\lambda_P h_P+2$ around $d(z_i)$. On weighted graphs with
mixed page widths and $D=\infty$, Algorithm~\ref{alg:basic} can spend
$\Omega(1)$ I/Os per edge because a settling vertex $u$ cannot check whether a
neighbor $v$ is already settled without a random disk read. For example,
consider a high-degree vertex $v$ at distance $d(v)=1$ in a singleton page $P$
of width $h_P=1$, joined by edges of distinct weights $w_1,\dots,w_k$ to leaves
$u_1,\dots,u_k$. Vertex $v$ settles at time $1$ and each leaf $u_j$ later
settles at distance $1+w_j$, forcing Step~3(d) to emit the back-edge estimate
$T_j=1+2w_j$ to $P$. Because $h_P=1$, Algorithm~\ref{alg:basic} schedules these
$k$ back-edges at $k$ distinct timestamps $1+2w_j$, causing $k$ separate disk
reads of $P$'s group long after $v$ has settled (in unweighted BFS, $w_j=1$
collapses all $k$ back-edges onto $t=3$).

To avoid reopening already-settled pages at fine timestamps, we step each
estimate $(v,T,P)$ through intermediate timestamps that are multiples of
shrinking powers of two, instead of scheduling it directly at $b_{h_P}(T)$ as
in Algorithm~\ref{alg:basic}. When an estimate arrives at an intermediate
(\emph{early}) stop strictly before $b_{h_P}(T)$, we skip local Dijkstra and
only check whether page $P$ still has an unsettled core vertex: if so, we step
the best estimate for $(P,v)$ forward to the next finer stop, and otherwise we
discard it. In the star example, each back-edge from $a=1+w_j$ to $T_j=1+2w_j$
first stops at a coarse multiple of a power of two $q=\Theta(w_j)$. All
back-edges in each power-of-two weight range therefore collapse onto $O(1)$
coarse stops where $P$ discards them immediately, reducing $k$ visits to
$O(\ell)$.

Formally, for integers $0\le a<T$, let $q$ be the largest power of two having a
multiple in $(a,T]$, and define
\begin{equation}\label{eq:next}
  \operatorname{next}(a,T)=b_q(T).
\end{equation}
Since $a$ and $T$ agree above their highest differing bit (where $a$ has $0$
and $T$ has $1$), $q=2^{\lfloor\log_2(a\oplus T)\rfloor}$ and
$\operatorname{next}(a,T)$ simply zeroes all bits of $T$ below that bit in
$O(1)$ operations, revealing the $1$-bits of $T$ from most to least significant
like a radix heap. Whenever $0\le a<T$ and $b_{h_P}(T)>a$, the scale $q$ and
timestamp $\operatorname{next}(a,T)=b_q(T)$ satisfy:
\begin{enumerate}[label=\textup{(\arabic*)}]
\item\label{prop:div} \emph{Step range and alignment:} $b_q(T)$ is the unique
multiple of $q$ in $(a,T]$ (any two consecutive multiples of $q$ include a
multiple of $2q$) and $q\ge h_P$ (since $b_{h_P}(T)\in(a,T]$ is a multiple of
$h_P$), so $h_P$ divides $q$ and $a<\operatorname{next}(a,T)\le b_{h_P}(T)\le T$.
\item\label{prop:gap} \emph{Coarse scale:} $T-a<2q$, since $(a,T]$ contains no
multiple of $2q$.
\item\label{prop:halve} \emph{Scale halving:} if $a=b_{q'}(T)$ for a power of
two $q'$, then $q'$ divides $a$ and $T-a<q'$, so $(a,T]$ contains no multiple
of $q'$ and hence $q\le q'/2$.
\end{enumerate}

For the weighted mixed-width regime with $D=\infty$, a single source $s$ with
$\alpha(s)=0$, and working edge lengths in $[1,W]$ ($W=N^{O(1)}$), we omit the
fixed source identifier and write events as $(v,T,P)$. The \emph{weighted
mixed-width search} uses the same initialization and keys $(t,i)$ as
Algorithm~\ref{alg:basic}, with Step~3 modified as follows:
\begin{enumerate}
\item \emph{Emission (Step~3(d)).} When $u$ settles with distance $m$, for each
outgoing route $(uv,P')$ (to group $i'$) with $T=m+w(uv)$ and
$b_{h_{P'}}(T)>m$, insert $(v,T,P')$ into $Q$ with key
$\bigl(\operatorname{next}(m,T),\,i'\bigr)$ instead of
$\bigl(b_{h_{P'}}(T),\,i'\bigr)$.
\item \emph{Visit and rescheduling (Step~3(b)--(c)).} At visit $(t,i)$, retain
the least estimate $\operatorname{best}[P,v]=T$ per $(P,v)$ that received an
event, calling it \emph{ready} if $b_{h_P}(T)=t$ and \emph{early} if
$b_{h_P}(T)>t$. Run local Dijkstra in $H[P]$ using only ready estimates,
settling every unsettled core vertex $x\in C_P$ with local distance strictly
below $t+h_P$ (updating settled flags and scanning group $i$'s route list if
any vertex settled). Then, for each page $P$ in group $i$ that still has an
unsettled core vertex and each $v\in P$ with early $\operatorname{best}[P,v]=T$,
reinsert $(v,T,P)$ into $Q$ with key $\bigl(\operatorname{next}(t,T),\,i\bigr)$.
\end{enumerate}

\begin{lemma}[Exact settling time for weighted mixed widths]\label{lem:mixed-deadline}
Under the weighted mixed-width search with $D=\infty$ and a single source $s$
starting at $\alpha(s)=0$, every reachable vertex $x\in V(H)$ settles at time
$b_{h_P}(d(x))$ in its owning page $P$ with its exact distance $d(x)$. No
unreachable vertex settles.
\end{lemma}
\begin{proof}
The walk-bound and monotone-clock invariants of Lemma~\ref{lem:deadline} still
hold. Every event $(v,T,P)$ corresponds to a walk from $s$ to $v$ of length
$T\ge d(v)$. Initialization inserts $(s,0,P)$ at time $0=b_{h_P}(0)$, and by
property~\ref{prop:div} every emitted or rescheduled event arrives at a
multiple $t$ of $h_P$ with $t\le b_{h_P}(T)\le T$, so every retained estimate
is either ready ($t\le T<t+h_P$) or early ($T\ge t+h_P$). Since local Dijkstra
uses only ready estimates, settled distances satisfy $m\in[t,t+h_P)$, emitted
events have $\operatorname{next}(m,T)>m\ge t$, and rescheduled events have
$\operatorname{next}(t,T)>t$. Extracted keys $(t,i)$ therefore strictly
increase, each $(t,i)$ is visited at most once, and visits at the same time $t$
do not interact.

We induct on $t\ge 0$ as in Lemma~\ref{lem:deadline} that before time $t$, the
settled vertices are precisely the reachable vertices $y$ with
$b_{h_{P_y}}(d(y))<t$, each with distance $d(y)$ (the base case $t=0$ is
vacuous). Fix a reachable core vertex $x\in C_P$ with $b_{h_P}(d(x))=t$, a
shortest path $\pi$ from $s$ to $x$, and the first vertex $v$ on $\pi$ with
$d(v)\ge t$. Then $b_{h_P}(d(v))=t$ and the suffix of $\pi$ from $v$ to $x$
lies in $H[P]$ by~\eqref{eq:pad}. If $v=s$ (so $t=0$), initialization delivers
$(s,0,P)$ ready at time $0$. Otherwise, $v$'s predecessor $u$ on $\pi$ settled
before time $t$ with distance $d(u)$ by the induction hypothesis and inserted
$(v,d(v),P)$ at time $\tau_0=\operatorname{next}(d(u),d(v))\in(d(u),t]$.
Whenever $(v,d(v),P)$ arrives at $P$ at an early stop $\tau_j<t$, the walk
bound ensures $\operatorname{best}[P,v]=d(v)$ (still early since
$b_{h_P}(d(v))=t>\tau_j$), and the induction hypothesis ensures $x$ remains
unsettled after local Dijkstra at time $\tau_j<t$. Page $P$ therefore
reschedules $(v,d(v),P)$ to
$\tau_{j+1}=\operatorname{next}(\tau_j,d(v))\in(\tau_j,t]$. Because these
timestamps strictly increase without exceeding $t$, $(v,d(v),P)$ arrives ready
at time $t$, and local Dijkstra in $H[P]$ settles $x$ with distance $d(x)$. The
converse follows identically to Lemma~\ref{lem:deadline}, and termination
follows since each vertex settles at most once and each emitted event is
rescheduled finitely many times by property~\ref{prop:halve}.
\end{proof}

\paragraph{Priority-queue space cap.}
At most $R$ initial events and (by Lemma~\ref{lem:mixed-deadline}
and~\eqref{eq:routes}) at most $R$ route events are ever inserted, and each
rescheduling extracts at least one event for $(P,v)$ before inserting one, so
at most $2R$ events are live in $Q$ after any visit. To keep disk space linear
in $R$, whenever at least $2R$ new insertions have accumulated since the last
rebuild (checked after each visit), we extract all live events to a sequential
disk file, discard the old queue, and reinsert them into a fresh queue.
Rebuilding preserves the live multiset and leaves the execution unchanged.

\begin{lemma}[I/O bound for weighted mixed-width search]\label{lem:mixed-io}
Let $p$ be the number of groups and $R=\sum_P\mu(P)$ be the total page mass.
Suppose $D=\infty$, there is a single source $s$ with $\alpha(s)=0$, working
edge lengths lie in $[1,W]$ with $W=N^{O(1)}$, and each group
$i\in\{1,\dots,p\}$ has an anchor $z_i\in V(H)$ with parameters $\lambda_P\ge 1$
satisfying~\eqref{eq:anchor}, where $\Lambda_i=\sum_{P\text{ in group }i}\lambda_P$
and $\Lambda=\max_{1\le i\le p}\Lambda_i$.
Including setup, the weighted mixed-width search uses $O(B+R)$ disk words,
$O(B)$ internal words, and
\[
  O\left(\ell^2\Scan(R)+\ell p+\Lambda\left(p+\frac{R}{B}\right)\right)
\]
I/Os.
\end{lemma}
\begin{proof}
Setup (Section~\ref{sec:pages-routes}) takes $O(\ell\Scan(R))$ I/Os and
$O(B+R)$ disk words, and writing final settled labels takes $O(\Scan(R))$ I/Os.

\paragraph{Priority-queue I/Os.}
By Lemma~\ref{lem:mixed-deadline}, every settled vertex has
$d(u)\le(n-1)W$, so every emitted route event has $1\le T\le nW=N^{O(1)}$, and
at most $R$ route events are emitted by~\eqref{eq:routes}. Initialized events
at time $0$ are never rescheduled, and each rescheduled event traces uniquely
back through winning $\operatorname{best}[P,v]$ entries to one emitted route
event. Its initial scale satisfies $1\le q_0\le T\le nW$, and
property~\ref{prop:halve} strictly halves the scale on each rescheduling while
keeping it at least $h_P\ge 1$. Each emitted event is thus rescheduled at most
$\lfloor\log_2(nW)\rfloor=O(\ell)$ times, giving $O(\ell R)$ new insertions.
Rebuilding every $2R$ new insertions yields $O(\ell)$ queue epochs, each
performing $O(R)$ operations (at most $2R$ reinserted live events, fewer than
$2R$ new insertions before its final visit, and at most $2R$ during its final
visit from at most $a_i\le R$ route emissions and
$\sum_{P\text{ in group }i}|P|\le R$ reschedulings). By~\cite[Theorem~1]{PQ25},
each epoch uses $O(\ell\Scan(R))$ I/Os and $O(B+R)$ disk words (discarding the
old queue before allocating the new one), for $O(\ell^2\Scan(R))$ I/Os total.

\paragraph{Group visits.}
Fix a group $i$ with anchor $z_i$. As in Lemma~\ref{lem:basic-io}, if $z_i$ is
unreachable from $s$, group $i$ is never visited. Assume now that
$d(z_i)<\infty$, so every page $P$ in group $i$ and every $v\in P$ satisfy
$|d(v)-d(z_i)|\le\lambda_P h_P$. Step~2 visits group $i$ at most once (at time
$0$). Every other visit delivers at least one event at some power-of-two scale
$q\in[1,nW]$. We bound the number of distinct scale-$q$ delivery times for each
of the $O(\ell)$ scales $q$ that have at least one page $P$ in group $i$ with
$h_P\le q$. Let
\[
  M_q=\max_{\substack{P\text{ in group }i\\h_P\le q}}(\lambda_P h_P)
\]
be the maximum anchor radius among such pages. Consider any scale-$q$ delivery
$(v,T,P)$ to group $i$ at time $\tau=\operatorname{next}(a,T)=b_q(T)$.
Properties~\ref{prop:div} and~\ref{prop:gap} give $h_P\le q$ (so
$\lambda_P h_P\le M_q$) and $T-a<2q$.
\begin{itemize}
\item \emph{Initial route delivery ($a=d(u)$):} Since $w(uv)=T-d(u)<2q$ and $H$
is undirected ($d(u)\le d(v)+w(uv)$), we have
$T=d(u)+w(uv)\le d(v)+2w(uv)<d(v)+4q\le d(z_i)+M_q+4q$.
\item \emph{Rescheduled delivery ($a=t$):} Page $P$ still had an unsettled core
vertex $x\in C_P$ after time $t$. By Lemma~\ref{lem:mixed-deadline},
$t<b_{h_P}(d(x))\le d(x)\le d(z_i)+\lambda_P h_P\le d(z_i)+M_q$, so
$T<t+2q<d(z_i)+M_q+2q$.
\end{itemize}
Together with the walk bound $T\ge d(v)\ge d(z_i)-M_q$, every scale-$q$
delivery to group $i$ satisfies $T\in[d(z_i)-M_q,\ d(z_i)+M_q+4q]$, a range of
width $2M_q+4q$. Rounding down to $\tau=b_q(T)$ therefore hits at most
$(2M_q+4q)/q+2=2M_q/q+6=O(1+M_q/q)$ distinct timestamps. Bounding each maximum
by a sum and swapping sums gives
\[
  \sum_q\frac{M_q}{q}
  \le\sum_q\frac{1}{q}\sum_{\substack{P\text{ in group }i\\h_P\le q}}\lambda_P h_P
  =\sum_{P\text{ in group }i}\lambda_P\sum_{q=2^k\ge h_P}\frac{h_P}{q}
  \le 2\Lambda_i,
\]
because the inner geometric sum is at most two. Summing $O(1+M_q/q)$ over all
$O(\ell)$ scales $q$ (plus initialization) bounds total visits to group $i$ by
$O(\ell+\Lambda_i)$, each costing $O(1)$ I/Os to load and write back group $i$.

\paragraph{Outgoing route scans.}
Group $i$ scans its outgoing route list of length $a_i$ (in $O(1+a_i/B)$ I/Os)
only during visits that settle at least one core vertex. For each page $P$ in
group $i$, every core vertex $x\in C_P$ has
$d(x)\in[d(z_i)-\lambda_P h_P,\ d(z_i)+\lambda_P h_P]$ (width $2\lambda_P h_P$),
so its settling time $b_{h_P}(d(x))$ hits at most
$(2\lambda_P h_P)/h_P+2=2\lambda_P+2=O(\lambda_P)$ distinct timestamps. Summing
over all $P$ in group $i$ bounds settling visits by $O(\Lambda_i)$, costing
$O\bigl(\Lambda_i(1+a_i/B)\bigr)$ I/Os for route scans. Summing over
$i=1,\dots,p$ using $\Lambda_i\le\Lambda$ and~\eqref{eq:routes}
($\sum_{i=1}^p a_i\le R$) gives $O\bigl(\ell p+\Lambda(p+R/B)\bigr)$ I/Os
across all visits and route scans. Adding the $O(\ell^2\Scan(R))$ setup and
priority-queue cost completes the proof.
\end{proof}

\subsection{Proof of Theorem~\ref{thm:common}}\label{sec:layout-goal}

Combining the layout construction of Lemma~\ref{lem:layout} with the weighted
mixed-width search of Section~\ref{sec:mixed} proves Theorem~\ref{thm:common}
(for unweighted BFS, Algorithm~\ref{alg:basic} and
Lemma~\ref{lem:basic-io}\ref{it:unweighted} already achieve the same bound).

\begin{proof}[Proof of Theorem~\ref{thm:common}]
We first construct the ball layout of Lemma~\ref{lem:layout} in
$O(\ell^3\Scan(N))$ I/Os, $O(N)$ disk words, and $O(B)$ internal words. If the
connected component containing the source $s$ has mass at most $B$ (and was
therefore set aside by Lemma~\ref{lem:layout}), we locate it by scanning the
set-aside components in $O(\Scan(N))$ I/Os, load it into internal memory, and
compute distances and a shortest-path tree directly. Otherwise, $s$ lies in the
covered subgraph, and we run the weighted mixed-width search of
Section~\ref{sec:mixed} from $s$ with $\alpha(s)=0$ and $D=\infty$. By
Lemma~\ref{lem:mixed-deadline}, every reachable vertex settles with its exact
working distance, and we assign distance $\infty$ to all remaining vertices.

Substituting $R=O(N)$, $p=O(N/B)$, and $\Lambda=O(\ell^3)$ from
Lemma~\ref{lem:layout} into Lemma~\ref{lem:mixed-io} bounds the search cost by
\[
  O\left(\ell^2\Scan(R)+\ell p+\Lambda\left(p+\frac{R}{B}\right)\right)
  =O\bigl(\ell^3\Scan(N)\bigr)=O\bigl(\log^3 N\cdot\Scan(N)\bigr)
\]
I/Os, using $O(N)$ disk words and $O(B)$ internal words, which matches the
preprocessing bounds of Lemma~\ref{lem:layout}.

To recover a shortest-path tree, we join the computed distances with the edge
list via sorting in $O(\ell\Scan(N))$ I/Os and select for each reachable vertex
$v\ne s$ an incident edge $uv$ satisfying $d(u)+w(uv)=d(v)$. Because all working
edge lengths are strictly positive, distances strictly decrease along every
path of parent pointers until reaching $s$, so the selected edges form a
shortest-path tree. If zero-length edges were rescaled to
$w'(e)=n\cdot w(e)+1$ as in Section~\ref{sec:prelims}, the same tree edges
remain optimal, and integer division $\lfloor d'(v)/n\rfloor$ recovers every
finite original distance.
\end{proof}

\begin{remark}[Real edge lengths with polynomial aspect ratio]\label{rem:real-weights}
The $O(\log^3 N\cdot\Scan(N))$ bound of Theorem~\ref{thm:common} extends
directly to arbitrary nonnegative real edge lengths whose positive lengths have
polynomial aspect ratio $w_{\max}/w_{\min}=N^{O(1)}$ (assuming each real weight
and distance fits in $O(1)$ words). First contract every connected component of
zero-weight edges using deterministic Bor\r{u}vka's algorithm
(Table~\ref{tab:primitives}, $O(\ell^3\Scan(N))$ I/Os), keeping a spanning
forest $F_0$ of zero-weight edges and the lightest edge between each pair of
distinct contracted components (if no positive edges remain, rooting $s$'s tree
in $F_0$ at $s$ already solves the problem). Divide all remaining positive
lengths by $w_{\min}$ so that every working edge length lies in $[1,W]$ with
$W=N^{O(1)}$. Replacing the closed ball $\ball_H(x,h_P-1)$ in~\eqref{eq:pad} by
the open ball $\{y\in V(H):\dist_H(x,y)<h_P\}$, every page built by
Sections~\ref{sec:grow} and~\ref{sec:cover} already satisfies this condition
unchanged (width-$1$ singletons equal $\{y:\dist_H(x,y)<1\}$ since all lengths
are at least $1$, and every width-$h_P\ge 2$ page from $\Cover$ encloses the
closed ball $\ball_H(x,h_P)$). Moreover, all timestamps
$b_q(T)=q\lfloor T/q\rfloor$ and
$\operatorname{next}(a,T)=\operatorname{next}(\lfloor a\rfloor,\lfloor T\rfloor)$
remain integer multiples of powers of two $q\ge 1$ (since $a<m\le T$ is
equivalent to $\lfloor a\rfloor<m\le\lfloor T\rfloor$ for every integer $m$),
so Properties~\ref{prop:div}--\ref{prop:halve},
Lemmas~\ref{lem:deadline}--\ref{lem:mixed-io}, and the strip spacing
$\delta=4h+1$ in Section~\ref{sec:cover} hold verbatim. After solving the
contracted graph, every vertex inherits its component's distance, and rooting
each component's tree in $F_0$ at $s$ (or at the endpoint of its incoming
parent edge) via an Euler tour and list ranking recovers the shortest-path tree
in $O(\ell^2\Scan(N))$ I/Os (Table~\ref{tab:primitives} and~\cite{CGGTVV95}).
\end{remark}

The next two sections prove Lemma~\ref{lem:layout}. Section~\ref{sec:grow}
constructs the ball layout by doubling page widths, finalizing retired pages,
and packing them into anchored groups, while Section~\ref{sec:cover} proves the
padded ball-covering primitive used during doubling and finalization.

\section{Constructing the Ball Layout}\label{sec:grow}

We now prove Lemma~\ref{lem:layout}, deterministically constructing a ball
layout of total mass $R = O(N)$ packed into $p = O(N/B)$ anchored groups with
$\max_{1\le i\le p}\Lambda_i = O(\ell^3)$, while setting aside all connected
components of mass at most $B$. Every non-overweight vertex in $G$ has a
largest neighborhood radius of mass at most $B$. Conceptually, our construction
performs \emph{ball growing}, combining radius doubling in the spirit of
Savitch's algorithm~\cite{Sav70} with the size-capped neighborhood growth of
Spencer~\cite{Spe97,SS99}. Rather than growing a separate ball per vertex
($\Omega(NB)$ space), we grow balls collectively inside shared pages of mass at
most $B$. Over $O(\ell)$ doubling phases $u \to 2u$, we bootstrap width-$2u$
pages from width-$u$ pages using cutoff-$2u$ uniform-width searches
(Algorithm~\ref{alg:basic}) and ball covers (Section~\ref{sec:doubling}).
Vertices whose pages are still growing remain active and own temporary pages.
When a dense region halts growth, a vertex retires carrying a nearby heavy
witness of mass above $B$, and we rebuild its final page locally so total mass
stays $O(N)$ (Section~\ref{sec:finish}), before packing final pages by witness
into anchored groups (Section~\ref{sec:pack}).

\subsection{Ball covers and witnesses}\label{sec:cover-spec}

Our basic building block is a ball-covering primitive $\Cover(H,X,h)$. Given an
induced subgraph $H$, a set of centers $X \subseteq V(H)$, and a target radius
$h$, the procedure resolves each center $x \in X$ either by packing its
radius-$h$ ball $\ball_H(x,h)$ into a page-sized cluster or by pointing $x$ to a
nearby heavy cluster that stops growth. In the first case, $\Cover$ assigns $x$
to a \emph{small set} $S$ of mass at most $B$ containing all of $\ball_H(x,h)$,
where the centers assigned to $S$ form its core (so $S$ serves directly as a
width-$h$ page). Grouping nearby centers into shared small sets keeps total
small-set mass within a factor of two of $\mu(\bigcup_{x\in X}\ball_H(x,h))$,
avoiding the $\Omega(NB)$ blowup of storing overlapping balls separately. In the
second case (a dense region such as a high-degree star or clique), $\Cover$
assigns $x$ to a nearby heavy cluster $K$ of mass strictly greater than $B$
intersecting $\ball_H(x,h)$, called a \defn{witness}. All returned witnesses are
pairwise disjoint and have small diameter, so they both halt width growth and
supply anchors. Because disjoint sets of mass above $B$ number at most $N/B$,
picking one anchor per witness keeps the packed group count $O(N/B)$.

We fix the power-of-two parameters
\begin{equation}\label{eq:params}
  g = 2^{4+\lceil\log_2\ell\rceil} = \Theta(\ell), \qquad
  F = g^2 = \Theta(\ell^2),
\end{equation}
so that $F \ge 256\ell^2$. Here $F$ bounds the diameter blowup of $\Cover$, and
we use $g$ when finalizing pages in Section~\ref{sec:finish}.

\begin{lemma}[Covering prescribed balls]\label{lem:cover}
Let $H$ be an induced subgraph of $G$ equipped with width-$u$ pages of total
mass $R = \sum_P \mu(P)$. For any center set $X \subseteq V(H)$ and integer
$1 \le h \le 2u$, let $Y = \bigcup_{x\in X}\ball_H(x,h)$. The procedure
$\Cover(H,X,h)$ assigns each $x \in X$ to one of the following subsets of $Y$:
\begin{enumerate}
\item a small set $S$ of mass $\mu(S) \le B$ containing $\ball_H(x,h)$, where
the centers assigned to $S$ form its nonempty core, or
\item a witness $K$ of mass $\mu(K) > B$ intersecting $\ball_H(x,h)$.
\end{enumerate}
Every emitted small set and witness has diameter at most $(F-1)h$ in $H$. The
witnesses are pairwise disjoint, and every center belonging to a witness is
assigned to it. Counting copies with multiplicity, the emitted small sets
satisfy
\begin{equation}\label{eq:cover-volume}
  \sum_S \mu(S) \le 2\mu(Y).
\end{equation}
The procedure runs deterministically in $O(\ell^2\Scan(R))$ worst-case I/Os,
$O(B+R)$ disk words, and $O(B)$ internal words.
\end{lemma}

We prove Lemma~\ref{lem:cover} in Section~\ref{sec:cover}. Requiring width-$u$
pages as input (with $h \le 2u$) lets Section~\ref{sec:cover} run
bounded-cutoff searches via Algorithm~\ref{alg:basic} rather than scanning from
scratch, while the $(F-1)h$ diameter bound keeps pages close to their anchors
and witness ownership keeps witnesses disjoint across doubling phases. Since
$\mu(Y) \le N$, the volume bound~\eqref{eq:cover-volume} automatically keeps
every generation of temporary pages at total mass $R \le 2N$.

\subsection{Width doubling and termination}\label{sec:doubling}

Set $U = 2^{\lceil\log_2(BW)\rceil}$, so that $BW \le U < 2BW$. Because
$W = N^{O(1)}$ and $B < N/2$, Algorithm~\ref{alg:doubling} runs
$\log_2 U = O(\ell)$ doubling phases $u \to 2u$ directly on $G$, for
power-of-two widths $u = 1, 2, \dots, U/2$ (skipping the loop if $U = 1$).
Vertices whose pages are still growing are called \defn{active}, and at the
start of phase $u \to 2u$ they own uniform width-$u$ \defn{temporary pages} on
the active subgraph $H = G[A]$. Once a vertex stops growing, it \defn{retires}
from $A$ carrying a witness, and edges from $A$ to earlier retirees
($V(G)\setminus A$) are called \defn{boundary edges}.

Because Algorithm~\ref{alg:doubling} removes retired vertices from the active
subgraph $H = G[A]$, an active vertex $x$ within distance $2u$ of an earlier
retiree has a true ball $\ball_G(x,2u)$ that leaves $H$. Each doubling phase
$u \to 2u$ therefore begins with a \emph{boundary test} that finds all active
vertices within distance $2u$ of any boundary edge, retires them at width $u$,
and lets each inherit the witness of its nearest earlier retiree. Every
remaining active vertex $x$ then satisfies $\ball_G(x,2u) = \ball_H(x,2u)$, so
calling $\Cover(H,X,2u)$ directly on $H$ covers its exact radius-$2u$ ball in
$G$ (either packing it into a width-$2u$ temporary page or retiring $x$ with a
new witness).

\begin{algbox}{Width Doubling}{alg:doubling}
Input: graph $G$ with edge lengths in $[1,W]$, block size $B$, and stopping width $U = 2^{\lceil\log_2(BW)\rceil}$.
\begin{enumerate}[label=\textbf{\arabic*.},leftmargin=2em,topsep=3pt,itemsep=2pt]
  \item \emph{Initialize.} Retire every vertex $v \in V(G)$ with $\mu(v) > B$ at width $1$ as its own singleton witness. Place all remaining vertices in the active set $A$, each with a width-$1$ singleton temporary page.
  \item \textbf{For} each doubling phase $u \to 2u$, for power-of-two $u = 1, 2, \dots, U/2$ (skipping if $U = 1$):
  \begin{enumerate}[label=(\alph*),leftmargin=1.8em,topsep=2pt,itemsep=2pt]
    \item \emph{Boundary test.} Form the active snapshot $H = G[A]$ and tag each boundary edge with the witness of its inactive endpoint. Using $H$'s width-$u$ temporary pages, run Algorithm~\ref{alg:basic} on $H$ with cutoff $2u$, giving each boundary-incident vertex starting label equal to its shortest boundary-edge length (breaking ties by inactive endpoint). Every reached vertex $x$ retires at width $u$ and inherits the witness of the shortest boundary edge at its minimizing source $s(x)$.
    \item \emph{Doubling cover.} Let $X \subseteq A$ be the active vertices not reached in Step~2(a), and call $\Cover(H,X,2u)$ using $H$'s width-$u$ temporary pages. Every center assigned to a witness retires at width $u$ with that witness.
    \item \emph{Advance phase.} Let $A_{\mathrm{new}}$ be the union of cores of the returned small sets. Intersect each small set $S$ with $A_{\mathrm{new}}$ to form the width-$2u$ temporary page $P = S \cap A_{\mathrm{new}}$ for the next phase, and set $A \leftarrow A_{\mathrm{new}}$.
  \end{enumerate}
  \item \emph{Extract light components.} After the last doubling phase (at width $U$), attach incident edges of $G$ to the surviving width-$U$ temporary pages and extract all connected components of mass at most $B$ (Lemma~\ref{lem:term}).
\end{enumerate}
\end{algbox}

Step~2(b) keeps vertices retired in Step~2(a) inside $H$ so that every
$x \in X$ retains its full ball $\ball_G(x,2u)$ in $H$. A returned small set
$S$ may therefore contain newly retired non-core vertices, which Step~2(c)
removes via $P = S \cap A_{\mathrm{new}}$ (preserving~\eqref{eq:pad} on
$G[A_{\mathrm{new}}]$, since deleting vertices can only increase distances).

\begin{lemma}[Doubling invariant]\label{lem:survive}
Every vertex $x$ that survives doubling phase $u \to 2u$ on snapshot $H$
satisfies $\ball_G(x,2u) = \ball_H(x,2u)$, and the small set $S$ returned for
$x$ by $\Cover(H,X,2u)$ has mass $\mu(S) \le B$ and contains $\ball_G(x,2u)$
(in particular, $\mu(\ball_G(x,2u)) \le B$). Intersecting these small sets with
$A_{\mathrm{new}}$ yields valid width-$2u$ temporary pages on the next active
snapshot. All doubling witnesses across all phases, together with initial
overweight singletons, are pairwise disjoint.
\end{lemma}
\begin{proof}
If any path in $G$ of length at most $2u$ from a survivor $x$ left $H$, its
first leaving edge would be a boundary edge retiring $x$ in Step~2(a). Thus
$\ball_G(x,2u) = \ball_H(x,2u)$, which Lemma~\ref{lem:cover} encloses in $S$
with $\mu(S) \le B$, and intersecting with $A_{\mathrm{new}}$
preserves~\eqref{eq:pad}. For disjointness, every vertex of a witness $K$ from
Step~2(b) either retired in Step~2(a) or belonged to $X$ and was assigned to
$K$ by Lemma~\ref{lem:cover}. Every member of $K$ thus becomes inactive and
never enters a later snapshot, while witnesses within one call are disjoint by
Lemma~\ref{lem:cover} and initial overweight singletons never enter any
snapshot.
\end{proof}

\begin{lemma}[Termination at width $U$]\label{lem:term}
After Algorithm~\ref{alg:doubling} reaches width $U$, a vertex $x \in V(G)$
remains active if and only if its connected component $C$ in $G$ has mass
$\mu(C) \le B$. Moreover, $x$'s surviving width-$U$ temporary page $P$ contains
all of $C$.
\end{lemma}
\begin{proof}
Suppose $\mu(C) \le B$. Every vertex of $C$ starts active ($\mu(v) \le B$).
Inductively across each doubling phase $u \to 2u$, no boundary edge meets $C$
and no witness $K$ (which lies in one component of $G$ by finite diameter, with
$\mu(K) > B$) can meet $C$, so all of $C$ stays active.

Conversely, suppose $x$ stays active at width $U$ with temporary page $P$. If
$U = 1$, then $B = W = 1$ and $\mu(x) \le 1$ force $C = \{x\} = P$. Otherwise
$x$ survived $U/2 \to U$, so Lemma~\ref{lem:survive} gives a small set $S$ with
$\mu(S) \le B$ and $\ball_G(x,U) \subseteq S$. If $C \not\subseteq S$, let $y$
be the first vertex outside $S$ on any simple path in $C$ from $x$ to
$C \setminus S$. Every vertex before $y$ lies in $S$ (at most
$|S| \le \mu(S) \le B$ edges of length at most $W$), so
$\dist_G(x,y) \le BW \le U$ and $y \in \ball_G(x,U) \subseteq S$, a
contradiction. Hence $C \subseteq S$ and $\mu(C) \le \mu(S) \le B$. By the
forward direction, all of $C$ stays active at width $U$, so $C \subseteq P$.
\end{proof}

To set aside the light components for Lemma~\ref{lem:layout}, Step~3 joins the
surviving width-$U$ pages with $G$'s edges, loads each page $P$ into memory to
extract every component $C$ of $G[P]$ containing a core vertex (a full component
of $G$ by Lemma~\ref{lem:term}), and deduplicates copies across pages by tagging
each with $\min C$ and sorting ($O(\ell\Scan(N))$ I/Os since
$\sum_P\mu(P) \le 2N$). Every remaining vertex lies in a component of mass above
$B$ and retired at some power-of-two width $1 \le r \le \max\{1, U/2\}$.

\begin{algbox}{Finalizing Retired Vertices at Width $r$}{alg:finalize}
Input: previous snapshot $H$ (before $r/2 \to r$) with its width-$r/2$ temporary pages, and $X_r$ ($r \ge 2$), each vertex carrying its doubling witness.
\begin{enumerate}[label=\textbf{\arabic*.},leftmargin=2em,topsep=3pt,itemsep=2pt]
  \item Set $X' \leftarrow X_r$ and $h \leftarrow r$.
  \item \textbf{While} $X'$ is nonempty:
  \begin{enumerate}[label=(\alph*),leftmargin=1.8em,topsep=2pt,itemsep=2pt]
    \item \textbf{If} $h = 1$, emit a width-$1$ singleton final page $\{x\}$ for each $x \in X'$ (preserving its witness) and stop.
    \item Call $\Cover(H,X',h)$ using $H$'s width-$r/2$ temporary pages, and emit each small set as a width-$h$ final page (preserving each core vertex's witness).
    \item Let $X'$ be the centers assigned to fresh witnesses, update each to its fresh witness, and set $h \leftarrow \max\{1, h/g\}$.
  \end{enumerate}
\end{enumerate}
\end{algbox}

\subsection{Constructing the final pages}\label{sec:finish}

We now build the \defn{final pages} (the pages that enter the output layout)
for all retired vertices. Keeping the temporary pages from all $O(\ell)$
doubling phases could blow up total mass to $O(\ell N)$, since one vertex can
appear in temporary pages at many widths. Instead, we partition retired
vertices by retirement width into batches $X_r$ (emitting each vertex of $X_1$,
including initial overweight singletons, as a width-$1$ singleton final page
preserving its witness). For each width $r \ge 2$, right after phase $r \to 2r$
identifies $X_r$, Algorithm~\ref{alg:finalize} rebuilds final pages for $X_r$
alone on the previous snapshot $H$ from $r/2 \to r$ (then discards $H$). Even
though every individual ball $\ball_G(x,r) = \ball_H(x,r)$ ($x \in X_r$) has
mass at most $B$ (Lemma~\ref{lem:survive}), $\Cover$ can merge overlapping
light balls into a newly created (\emph{fresh}) witness of mass above $B$, so
Algorithm~\ref{alg:finalize} re-covers any centers hitting a fresh witness
while stepping the radius down by $g = \sqrt{F}$.

\begin{lemma}[Finalizing retired vertices]\label{lem:three}
For each power-of-two width $2 \le r \le U/2$, Algorithm~\ref{alg:finalize}
terminates in at most three passes and emits valid final pages
satisfying~\eqref{eq:pad}. Letting $Z_r = \bigcup_{x\in X_r}\ball_G(x,r)$,
every vertex $y \in Z_r$ retires at width $r/2$, $r$, or $2r$. Consequently,
$\sum_{r>1}\mu(Z_r) \le 3N$, and across all widths the emitted final pages have
total mass at most $19N = O(N)$.
\end{lemma}
\begin{proof}
We first verify three-pass termination and~\eqref{eq:pad}. If
Algorithm~\ref{alg:finalize} reaches a third pass, either $h = 1$ (stopped in
Step~2(a)) or $h = r/g^2 = r/F \ge 2$. In the latter case, any witness $K$
emitted by $\Cover(H,X',h)$ meets $\ball_H(x,h)$ for some $x \in X' \subseteq X_r$
and has diameter at most $(F-1)h$ in $H$, so every $w \in K$ satisfies
$\dist_G(x,w) \le \dist_H(x,w) \le h + (F-1)h = Fh = r$. Thus
$K \subseteq \ball_G(x,r)$ and $\mu(K) \le \mu(\ball_G(x,r)) \le B$
(Lemma~\ref{lem:survive}), contradicting $\mu(K) > B$. (Stepping down twice by
$g = \sqrt{F}$ rather than once by $F$ keeps width-reduced anchor ratios at
$O(gF) = O(\ell^3)$ instead of $O(F^2) = O(\ell^4)$ in
Section~\ref{sec:pack}.) For padding, width-$1$ singletons cover
$\ball_G(x,0) = \{x\}$, and for $h \ge 2$, $\ball_G(x,r) = \ball_H(x,r)$
implies $\ball_G(x,h) = \ball_H(x,h)$ since $H$ is an induced subgraph and
$h \le r$, so every small set covers $\ball_G(x,h) \supseteq \ball_G(x,h-1)$.

Next, fix $y \in Z_r$ and $x \in X_r$ with $y \in \ball_G(x,r)$. Because $x$
survived $r/2 \to r$ on $H$, Lemma~\ref{lem:survive} gives
$y \in \ball_H(x,r) \subseteq V(H)$, so $y$ was active at the start of
$r/2 \to r$ and cannot retire below width $r/2$. If $r = U/2$, then $y$ shares
$x$'s heavy component (Lemma~\ref{lem:term}) and also retires by width $U/2$.
Otherwise $2r < U$, so phase $2r \to 4r$ runs on a snapshot $H'$ omitting $x$.
If $y$ is still active in $H'$, the first edge leaving $H'$ on a shortest
$y$--$x$ path in $G$ is a boundary edge reaching $y$ within distance
$\dist_G(y,x) \le r < 4r$, retiring $y$ at width $2r$.

Each vertex thus belongs to $Z_r$ for at most three widths $r > 1$, giving
$\sum_{r>1}\mu(Z_r) \le 3N$. Finalizing $X_1$ emits singletons of mass at most
$N$, and each of the at most three passes at width $r > 1$ covers inside $Z_r$
(since $X' \subseteq X_r$ and $h \le r$) and emits mass at most $2\mu(Z_r)$
by~\eqref{eq:cover-volume} (or $\mu(X') \le \mu(Z_r)$ in Step~2(a)). Total
final-page mass is therefore at most $N + 6\sum_{r>1}\mu(Z_r) \le 19N$.
\end{proof}

\subsection{Packing pages into groups}\label{sec:pack}

Section~\ref{sec:finish} produces final pages of total mass at most $19N$, each
carrying a witness. Packing pages separately per width could split a single
high-degree hub (serving as a witness at $\Theta(\ell)$ widths) into
$\Theta(\ell)$ partly empty groups, pushing $p$ to $\Theta(\ell N/B)$ and the
$\Lambda p$ term of Lemma~\ref{lem:mixed-io} to $O(\ell^4 N/B)$. Instead, we
pack final pages sharing a witness together across widths and merge same-width
pages within each group.

Pick one vertex $z$ of each doubling witness (including each initial overweight
singleton) and of each fresh witness as its \emph{anchor}, and assign each
final page $P$ the witness of one representative core vertex $x \in C_P$. Tag
each fresh witness with its retirement width $r$ and pass number so it serves
only the single next width $h$. Each initially overweight singleton forms its
own width-$1$ group. Every remaining final page has mass at most $B$. We sort
these pages by witness identifier and then by width, greedily pack each
witness's pages into nonempty groups of total mass at most $B$, and merge
same-width pages inside each group (taking the union of cores and deduplicating
memberships, which preserves~\eqref{eq:pad} and~\eqref{eq:anchor}).

\begin{lemma}[Packing final pages into groups]\label{lem:pack}
Let $H_{\mathrm{cov}}$ be the subgraph of $G$ formed by the connected
components of mass strictly greater than $B$. The resulting pages cover
$H_{\mathrm{cov}}$, have total mass $R = O(N)$, and form $p = O(N/B)$ nonempty
groups satisfying~\eqref{eq:anchor} in $H_{\mathrm{cov}}$ with
$\max_{1\le i\le p}\Lambda_i = O(\ell^3)$ (where
$\Lambda_i = \sum_{P\text{ in group }i}\lambda_P$).
\end{lemma}
\begin{proof}
Every retired vertex and every witness (of mass above $B$) lies in
$H_{\mathrm{cov}}$, where distances match $G$ because $H_{\mathrm{cov}}$ is a
union of connected components of $G$.

\paragraph{Mass and group count.}
Merging cannot increase mass, so $R \le 19N = O(N)$ (Lemma~\ref{lem:three}).
There are at most $N/B$ pairwise disjoint doubling witnesses (including initial
overweight singletons, Lemma~\ref{lem:survive}). In Algorithm~\ref{alg:finalize},
at most two passes per width $r > 1$ create fresh witnesses (disjoint subsets
of $Z_r$ of mass above $B$), yielding at most
$(2/B)\sum_{r>1}\mu(Z_r) \le 6N/B$ fresh witnesses (Lemma~\ref{lem:three}) and
at most $7N/B$ witnesses total. Under greedy packing, consecutive groups within
a witness have combined unmerged mass above $B$, leaving at most one unpaired
group per witness. Including at most $N/B$ initially overweight singleton
groups, $p \le N/B + 2(19N/B) + 7N/B = O(N/B)$.

\paragraph{Anchor ratios.}
Consider a final page $P$ of width $h$ with representative core vertex
$x \in C_P$ retiring at width $r$:
\begin{itemize}[leftmargin=1.8em,topsep=3pt,itemsep=2pt]
  \item \emph{First-pass page ($h = r$, doubling witness with anchor $z$).}
  Follow witness inheritance backwards from $x$. Each boundary-test hop during
  a phase $u \to 2u$ traverses length at most $2u$ to an initial overweight
  singleton (ending the chain) or a retiree from an earlier phase $u' \to 2u'$
  with $u' \le u/2$. Hop lengths thus halve from at most $2r$, summing to less
  than $4r$. At the end vertex $x'$ that created the witness, either $x' = z$
  (initial overweight singleton) or a doubling-cover witness $K$ from some
  phase $u_0 \to 2u_0$ ($u_0 \le r$) meets $\ball_{H_0}(x',2u_0)$ with diameter
  at most $(F-1)2u_0$ (Lemma~\ref{lem:cover}), giving
  $\dist_G(x',z) \le 2Fu_0 \le 2Fr$. Adding $P$'s diameter (at most $(F-1)r$,
  or $0$ if $r = 1$), every $v \in P$ satisfies
  $\dist_G(v,z) \le 4r + 2Fr + (F-1)r = (3F+3)r$, so
  $\lambda_P = O(F) = O(\ell^2)$.
  \item \emph{Width-reduced page ($h < r$, fresh witness $K$ with anchor $z$).}
  Vertex $x$ acquired $K$ on the preceding pass at radius
  $h_{\mathrm{prev}} \le gh$ (since $h = \max\{1, h_{\mathrm{prev}}/g\}$). By
  Lemma~\ref{lem:cover}, $x$ lies within $h_{\mathrm{prev}}$ of $K$, $K$ has
  diameter at most $(F-1)h_{\mathrm{prev}}$, and $P$ has diameter at most
  $(F-1)h$ ($0$ if $h = 1$), so every $v \in P$ satisfies
  $\dist_G(v,z) \le Fh_{\mathrm{prev}} + (F-1)h \le (gF+F-1)h$, giving
  $\lambda_P = O(gF) = O(\ell^3)$.
\end{itemize}
An initially overweight singleton group has $\Lambda_i = 1$. A fresh-witness
group is tagged with a single pass and merges into one page, giving
$\Lambda_i = O(gF) = O(\ell^3)$. A doubling-witness group holds at most one
merged first-pass page per power-of-two width $1 \le r \le \max\{1, U/2\}$
($O(\ell)$ widths since $U < 2BW = N^{O(1)}$), giving
$\Lambda_i = O(\ell F) = O(\ell^3)$. Thus $\max_i\Lambda_i = O(\ell^3)$.
\end{proof}

\begin{proof}[Proof of Lemma~\ref{lem:layout}]
Algorithm~\ref{alg:doubling} runs $\log_2 U = O(\ell)$ doubling phases, sets
aside all components of mass at most $B$ in $O(\ell\Scan(N))$ I/Os
(Lemma~\ref{lem:term}), and retires every remaining vertex at some width
$1 \le r \le \max\{1, U/2\}$. Algorithm~\ref{alg:finalize} emits padded final
pages of width at most $U = N^{O(1)}$ (Lemma~\ref{lem:three}), and
Lemma~\ref{lem:pack} packs them into $p = O(N/B)$ nonempty anchored groups with
$R = O(N)$ and $\max_i\Lambda_i = O(\ell^3)$.

Each generation of temporary pages has mass at most $2N$
by~\eqref{eq:cover-volume}. Per doubling phase, building the snapshot and
running the cutoff-$2u$ boundary test (Lemma~\ref{lem:basic-io}\ref{it:uniform})
take $O(\ell\Scan(N))$ I/Os, while $\Cover(H,X,2u)$ and the at most three
finalization passes on the previous snapshot each take $O(\ell^2\Scan(N))$ I/Os
(Lemma~\ref{lem:cover}), totaling $O(\ell^3\Scan(N))$ worst-case I/Os.
Extracting light components, packing and merging final pages, and building
induced subgraphs and route lists (Section~\ref{sec:pages-routes}) each take
$O(\ell\Scan(N))$ I/Os. Disk holds at most $G$, two consecutive snapshots with
up to three generations of temporary pages, the emitted final pages, and cover
or sort scratch space, using $O(N)$ disk words and $O(B)$ internal words
(Lemmas~\ref{lem:cover} and~\ref{lem:three}).
\end{proof}

It remains to prove Lemma~\ref{lem:cover}, which we establish next in
Section~\ref{sec:cover}.

\section{Padded Ball Covers}\label{sec:cover}

In this section we prove Lemma~\ref{lem:cover}, implementing $\Cover(H,X,h)$ on
an induced subgraph $H$ of $G$ with width-$u$ pages of total mass $R$
($1 \le h \le 2u$). To cover heavily overlapping balls $\ball_H(x,h)$
($x \in X$) without blowing up total mass, we repeatedly apply a deterministic
low-diameter partition. Call a vertex $y \in V(H)$ \defn{padded} at radius $2h$
under a partition of $V(H)$ if its part contains all of $\ball_H(y,2h)$.
Whenever $y$ is padded at radius $2h$, the triangle inequality gives
$\ball_H(x,h) \subseteq \ball_H(y,2h)$ for every center $x$ whose ball contains
$y$, so $\ball_H(x,h)$ lies completely inside $y$'s part and $x$ is resolved in
the current iteration (whether that part becomes a small set or a witness).
Every padded vertex $y$ can therefore be dropped from all subsequent
iterations, shrinking the remaining uncovered mass geometrically.

\begin{lemma}[Padded partition]\label{lem:split}
Given an induced subgraph $H$ of $G$ with width-$u$ pages of total mass $R$, an
integer $1 \le h \le 2u$, and polynomially bounded nonnegative integer vertex
weights, we can deterministically partition $V(H)$ into parts of diameter at
most $(F-1)h = \Theta(\ell^2 h)$ in $H$ such that the vertices not padded at
radius $2h$ (called \emph{bad} vertices) account for at most $1/8$ of the total
weight. The partition takes $O(\ell^2\Scan(R))$ I/Os, $O(B+R)$ disk words, and
$O(B)$ internal words.
\end{lemma}

We first derive Lemma~\ref{lem:cover} from Lemma~\ref{lem:split} in
Section~\ref{sec:shrink}, and then construct the padded partition by bit
splitting in Section~\ref{sec:partition}.

\subsection{Implementing \texorpdfstring{$\Cover$}{Cover} via padded partitions}\label{sec:shrink}

If $X = \emptyset$, $\Cover(H,X,h)$ returns immediately. Otherwise, let
$c(v) \ge 1$ be the number of input pages containing vertex $v \in V(H)$
(nonempty disjoint cores give $1 \le c(v) \le |V(H)| \le N$). In iteration
$t \ge 0$ (while $X_t \ne \emptyset$), we work on the remaining uncovered union
\[
  Y_t = \bigcup_{x\in X_t}\ball_H(x,h), \qquad H_t = H[Y_t],
\]
together with the input pages restricted to $Y_t$ (discarding any page whose
core becomes empty). Every shortest path in $H$ from $x \in X_t$ to a vertex of
$\ball_H(x,h)$ stays inside $\ball_H(x,h) \subseteq Y_t$, so the required
radius-$h$ balls are unchanged in $H_t$, and deleting vertices preserves
valid width-$u$ pages on $H_t$.

Define
\[
  M_t = \mu(Y_t), \qquad V_t = \sum_{v\in Y_t}\mu(v)c(v).
\]
Here $M_t$ tracks the remaining uncovered graph mass (bounding the mass of
small sets emitted in iteration $t$), while $V_t$ upper-bounds the total mass
of the restricted input pages processed in iteration $t$, with
$1 \le M_t \le V_t \le V_0 \le R \le N^2$. To keep both total output volume
$\sum_t M_t$ and total I/O work $\sum_t O(\ell^2 V_t/B)$ bounded by geometric
series, we need both $M_t$ and $V_t$ to drop by a constant factor in every
iteration. Weighting only by $\mu(v)$ would shrink $M_t$ without necessarily
shrinking $V_t$ if the remaining vertices appear in many input pages. We
therefore put both totals on equal footing by assigning each vertex $v \in Y_t$
the polynomially bounded integer weight (at most $2N^3$)
\begin{equation}\label{eq:cover-weight}
  \omega_t(v) = \mu(v)\bigl(V_t + c(v)M_t\bigr) \qquad (v \in Y_t).
\end{equation}
Summing~\eqref{eq:cover-weight} over $Y_t$ gives total weight
$M_t V_t + V_t M_t = 2M_t V_t$, so any bad subset carrying at most $1/8$ of the
total weight carries at most $1/4$ of $M_t$ and at most $1/4$ of $V_t$.
Algorithm~\ref{alg:cover} presents the full iterative covering procedure.

\begin{algbox}{Iterative Ball Cover $\Cover(H,X,h)$}{alg:cover}
Input: induced subgraph $H$ of $G$ with width-$u$ pages, center set $X \subseteq V(H)$, and radius $1 \le h \le 2u$.
\begin{enumerate}[label=\textbf{\arabic*.},leftmargin=2em,topsep=3pt,itemsep=2pt]
  \item \textbf{If} $X = \emptyset$, return immediately. Precompute $c(v)$ for all $v \in V(H)$, set $X_0 \leftarrow X$, compute $Y_0 = \bigcup_{x\in X}\ball_H(x,h)$, set $H_0 = H[Y_0]$, and filter the input pages to $Y_0$.
  \item \textbf{For} $t = 0, 1, \dots$ \textbf{while} $X_t \ne \emptyset$:
  \begin{enumerate}[label=(\alph*),leftmargin=1.8em,topsep=2pt,itemsep=2pt]
    \item Compute $M_t$, $V_t$, and weights $\omega_t(v) = \mu(v)(V_t + c(v)M_t)$, and partition $H_t$ via Lemma~\ref{lem:split}. Call a part \emph{large} if its mass strictly exceeds $B$, and \emph{small} otherwise.
    \item Make each large part a witness, and assign every center $x \in X_t$ whose radius-$h$ ball meets a large part to the large part containing its nearest large-part vertex (breaking ties by vertex identifier).
    \item Among remaining centers, assign every center whose radius-$h$ ball lies completely inside its own small part to that part, and emit each small part receiving at least one center once with its assigned centers forming its nonempty core.
    \item Let $X_{t+1}$ be the unassigned centers. If $X_{t+1} \ne \emptyset$, compute $Y_{t+1} = \bigcup_{x\in X_{t+1}}\ball_H(x,h)$ and filter the iteration-$t$ pages and $H_t$ to $Y_{t+1}$.
  \end{enumerate}
  \item \emph{Cleanup pass.} Reassign every original center in $X$ that lies in any witness to that witness, removing it from any earlier core (discarding any small set whose core becomes empty, while keeping the vertex itself in every surviving small set containing it).
\end{enumerate}
\end{algbox}

In Step~2(d), filtering the current iteration-$t$ pages to $Y_{t+1} \subseteq Y_t$
produces the same restricted pages as filtering the original input pages. A
center assigned in an earlier iteration can still remain inside $Y_{t+1}$ (as
part of $\ball_H(x',h)$ for a different unassigned center $x' \in X_{t+1}$) and
later fall inside a witness. The cleanup pass in Step~3 therefore reassigns any
such center to that witness, enforcing the witness-ownership condition of
Lemma~\ref{lem:cover}.

\begin{proof}[Proof of Lemma~\ref{lem:cover}, given Lemma~\ref{lem:split}]
Every ball $\ball_H(x,h)$ for $x \in X_{t+1}$ is disjoint from every large part
created in iteration $t$, so every witness formed in iteration $t$ is disjoint
from $Y_{t+1}$ and therefore from every witness formed in later iterations. The
final reassignment is thus unambiguous, and because Step~3 never removes
vertices from surviving small sets, it preserves ball containment for all
remaining cores. Diameters measured in $H_t$ also upper-bound diameters in $H$.

\paragraph{Geometric shrinkage.}
Consider any vertex $y \in Y_{t+1}$, and choose an unassigned center
$x \in X_{t+1}$ with $y \in \ball_H(x,h)$. If $y$ were padded at radius $2h$,
then
\[
  \ball_H(x,h) = \ball_{H_t}(x,h)
  \subseteq \ball_{H_t}(y,2h) \subseteq \operatorname{part}(y),
\]
so either Step~2(b) (if $\operatorname{part}(y)$ is large) or Step~2(c) (if
$\operatorname{part}(y)$ is small) would have assigned $x$. Every vertex in
$Y_{t+1}$ is therefore bad and belongs to a small part. By
Lemma~\ref{lem:split}, bad vertices carry at most $1/8$ of the total weight
$2M_tV_t$, so~\eqref{eq:cover-weight} gives
\[
  M_{t+1}V_t + V_{t+1}M_t = \sum_{v\in Y_{t+1}}\omega_t(v)
  \le \frac{1}{4}M_tV_t.
\]
Dividing by $M_tV_t > 0$ yields $M_{t+1}/M_t + V_{t+1}/V_t \le 1/4$, so both
$M_t$ and $V_t$ drop by a factor of at least four in every iteration (and the
loop terminates in $O(\log M_0) = O(\ell)$ iterations).

\paragraph{Output volume.}
Each iteration emits pairwise disjoint small parts of total mass at most $M_t$.
Summing over all iterations bounds the total emitted mass by
$\sum_{t\ge 0} M_t \le \frac{4}{3}M_0 \le 2\mu(Y)$,
proving~\eqref{eq:cover-volume}.

\paragraph{Implementing an iteration.}
An initial cutoff-$h$ search from $X$ finds $Y_0$. In each iteration, a
cutoff-$h$ search from all vertices in large parts assigns centers reaching
witnesses, and a cutoff-$h$ search from $X_{t+1}$ computes $Y_{t+1}$. To test
whether a center's radius-$h$ ball stays inside its small part $S$, we group
vertices and incident edges of $H_t$ by small part via sorting and stream
through the small parts sequentially (loading each $S$ and its incident edges
in $H_t$ into internal memory, which fits because $\mu(S) \le B$, without
spending an I/O per small part). Inside $H_t[S]$, we run a local shortest-path
search starting at every vertex of $S$ incident to an edge leaving $S$ in $H_t$,
with starting label equal to the length of its shortest leaving edge.
Considering the first edge leaving $S$ shows that this search computes the
exact distance in $H_t$ to the exterior of $S$, so a center's radius-$h$ ball
stays inside $S$ if and only if its distance to the exterior strictly exceeds
$h$.

\paragraph{I/O and space bounds.}
While $V_t > B$, the partition, searches, incremental filtering, and sorting
joins take $O(\ell^2 V_t/B)$ I/Os per iteration by Lemmas~\ref{lem:split}
and~\ref{lem:basic-io}\ref{it:uniform}. Once $V_t \le B$, we have
$M_t \le V_t \le B$, so $Y_t$ and all edges of $H_t$ fit directly in internal
memory, and we complete all remaining iterations in memory. By the geometric
shrinkage of $M_t$, those in-memory iterations emit $O(B)$ records. Since
$\sum_{t\ge 0} V_t \le \frac{4}{3}V_0 \le \frac{4}{3}R$, accounting for the
initial search, precomputing $c(v)$, filtering, and the final cleanup pass
gives $O(\ell^2\Scan(R))$ worst-case I/Os, $O(B+R)$ disk words, and $O(B)$
internal words.
\end{proof}

\subsection{Constructing padded partitions via bit splitting}\label{sec:partition}

\begin{figure}[t]
\centering
\begin{tikzpicture}[font=\small, >={Stealth[length=4.5pt]}]
  \fill[ink!10] (0.80,1.15) rectangle (1.45,1.75);
  \draw[ink!45] (0.80,1.15) rectangle (1.45,1.75);
  \foreach \cx in {2.40, 4.00, 7.90, 9.50, 11.80} {
    \fill[ink!10] (\cx-0.65,1.15) rectangle (\cx+0.65,1.75);
    \draw[ink!45] (\cx-0.65,1.15) rectangle (\cx+0.65,1.75);
  }
  \filldraw[thick, draw=warm, fill=warm!20]
    (5.65,1.15) rectangle (6.95,1.75);

  \draw[dashed, thick, warm] (6.30,0.24) -- (6.30,0.68);
  \draw[dashed, thick, warm] (6.30,1.15) -- (6.30,2.85);

  \draw[thick, ink] (0.80,1.45) -- (4.82,1.45);
  \node[font=\footnotesize, ink] at (5.15,1.45) {$\cdots$};
  \draw[thick, ink] (5.48,1.45) -- (10.32,1.45);
  \node[font=\footnotesize, ink] at (10.65,1.45) {$\cdots$};
  \draw[thick, ink] (10.98,1.45) -- (13.40,1.45);

  \foreach \cx/\lbl in {0.80/{$0$}, 2.40/{$\delta$}, 4.00/{$2\delta$},
                        11.80/{$(8\ell-1)\delta$}} {
    \draw[thick, ink] (\cx,1.35) -- (\cx,1.55);
    \node[below=2pt, font=\footnotesize, ink] at (\cx,1.12) {\lbl};
  }
  \draw[thick, warm] (6.30,1.33) -- (6.30,1.57);
  \node[below=2pt, font=\footnotesize, warm] at (6.30,1.12) {$\theta$};
  \fill[ink] (13.40,1.45) circle (2.3pt);
  \node[below=2pt, font=\footnotesize, ink] at (13.40,1.12) {$D$};

  \draw[decorate, decoration={brace, amplitude=3pt}, ink!75]
    (1.75,1.86) -- (3.05,1.86)
    node[midway, above=2pt, font=\scriptsize, ink!80] {strip width $4h$};

  \node[font=\scriptsize, warm, align=center] (chosen) at (4.70,2.76)
    {chosen strip\\[-1pt]weight $\le 1/(8\ell)$};
  \draw[warm, ->] (chosen.south east) -- (5.92,1.79);

  \draw[line width=2pt, water] (8.10,2.24) -- (9.40,2.24);
  \draw[thick, water] (8.10,2.13) -- (8.10,2.35);
  \draw[thick, water] (9.40,2.13) -- (9.40,2.35);
  \fill[water] (8.75,2.24) circle (2.2pt);
  \node[above=2pt, font=\scriptsize, water!90!black, align=center]
    at (8.75,2.36)
    {$\ball_H(v,2h)$ in $[d(v)-2h,\,d(v)+2h]$\\[-1pt](all $> \theta$, unsplit)};

  \node[font=\scriptsize, ink!80, align=center] (unr) at (13.15,2.68)
    {unreached\\[-1pt](outside all strips)};
  \draw[ink!65, ->] (13.28,2.30) -- (13.38,1.58);

  \draw[thick, water, <-] (0.85,0.44) -- (6.15,0.44)
    node[midway, below=1pt, font=\footnotesize, water!90!black]
      {$d(v)\le\theta$: copy nearest zero (bit $0$)};
  \draw[thick, ink, ->] (6.45,0.44) -- (13.40,0.44)
    node[midway, below=1pt, font=\footnotesize, ink]
      {$d(v)>\theta$: keep own label (bit $1$)};
\end{tikzpicture}
\caption{One bit step of Lemma~\ref{lem:split} on the truncated distance axis
$d(v) = \min\{D, \dist_{\mathrm{cell}}(v,Z)\}$. Because $\delta = 4h+1$, the
$8\ell$ width-$4h$ strips are pairwise disjoint and lie strictly below
$D = 8\ell\delta$, so unreached vertices ($d(v) = D$) avoid every strip. If $v$
avoids the chosen minimum-weight strip around $\theta$, the $1$-Lipschitz bound
$|d(w)-d(v)| \le 2h$ keeps all of $\ball_H(v,2h)$ on the same side of
$\theta$.}
\label{fig:bit-split}
\end{figure}
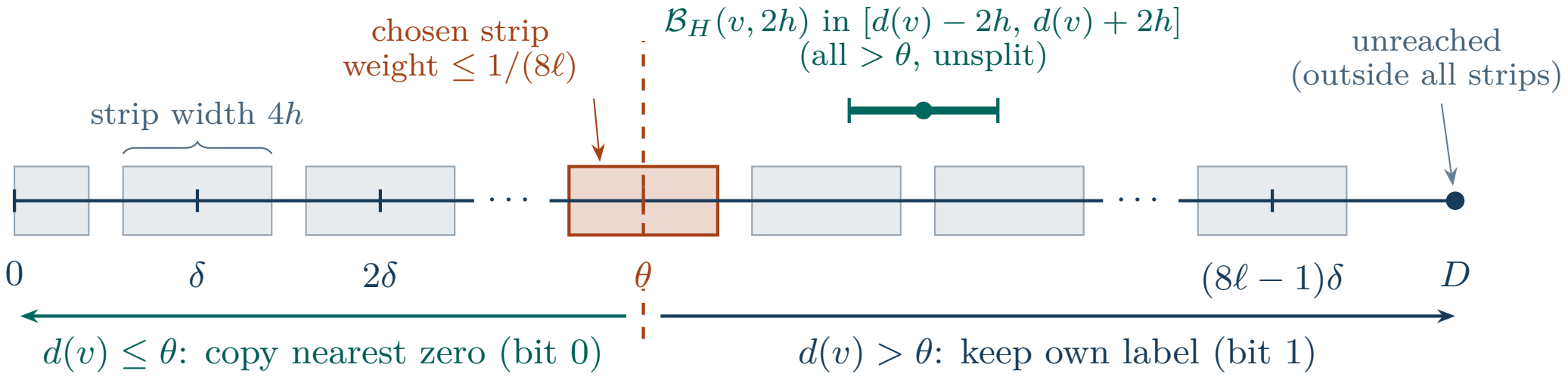

To construct the padded partition of Lemma~\ref{lem:split}, we adapt the
deterministic bit-by-bit identifier splitting of Rozho\v{n}
et~al.~\cite{REGH22} to external memory using the uniform-width search of
Lemma~\ref{lem:basic-io}\ref{it:uniform}. The idea of bit-by-bit identifier
splitting is as follows. Each vertex starts with its own $\ell$-bit identifier
as its label, and we process the $\ell$ bits from most to least significant,
grouping vertices with the same processed bit prefix into \emph{cells}. In each bit step, a bounded-cutoff search measures distance
inside each cell to the vertices whose current bit is zero, and a single global
distance threshold $\theta$ decides how labels update. Vertices within distance
$\theta$ copy the full label of their nearest zero-bit vertex (receiving bit
$0$), while farther vertices keep their own label (keeping bit $1$). Choosing
$\theta$ from $8\ell$ disjoint width-$4h$ strips to minimize strip weight
ensures that almost all vertex weight lies more than $2h$ away from $\theta$
and keeps its entire radius-$2h$ ball on the same side
(Figure~\ref{fig:bit-split}). After all $\ell$ bits, vertices in the same final
cell hold the exact same label, so every vertex in that cell lies within $\ell$
label copies of that label's original owner.

\paragraph{One bit step.}
Set the strip spacing $\delta = 4h+1$ and search cutoff $D = 8\ell\delta$.
Temporarily delete all edges between distinct cells and let $Z$ be the set of
vertices whose current bit is zero. In parallel across all cells, run the
uniform-width search of Lemma~\ref{lem:basic-io}\ref{it:uniform} with cutoff
$D$ from all vertices in $Z$. For each vertex $v \in V(H)$,
define its truncated distance to the zero set in its cell as
\[
  d(v) = \min\bigl\{D,\ \dist_{\mathrm{cell}}(v,Z)\bigr\},
\]
so every unreached vertex has $d(v) = D$, while every vertex with $d(v) < D$
receives the identifier $s(v)$ of its nearest zero-bit vertex in its cell. Among
the $8\ell$ thresholds
\[
  0, \delta, 2\delta, \dots, (8\ell-1)\delta,
\]
select a single common threshold $\theta$ minimizing the total weight of
vertices $v$ in the strip $|d(v) - \theta| \le 2h$ (Figure~\ref{fig:bit-split}).
Because $\theta \le (8\ell-1)\delta$ and $D = 8\ell\delta$, we have
$\theta + 2h < D$, so unreached vertices ($d(v) = D$) lie outside every strip
and every vertex with $d(v) \le \theta$ was reached by the search. Each vertex
with $d(v) \le \theta$ copies the full start-of-step label of its nearest
zero-bit vertex $s(v)$, while every other vertex keeps its own label. Because intercell edges
were deleted, $v$ and $s(v)$ lie in the same cell, so copying preserves all
previously processed prefix bits and sets the new bit to zero if and only if
$d(v) \le \theta$.

\begin{proof}[Proof of Lemma~\ref{lem:split}]
We first bound the weight of bad vertices. Because $\delta = 4h+1$, the $8\ell$
strips $|d(v) - \theta| \le 2h$ are
pairwise disjoint, so the chosen strip carries at most a $1/(8\ell)$ fraction
of the total weight. Suppose a vertex $v$ avoids the chosen strip in every bit
step. By induction on the processed bits, $\ball_H(v,2h)$ lies inside a single
cell at the start of the current step, so every shortest path in $H$ between
$v$ and any $w \in \ball_H(v,2h)$ stays inside that cell. Because
$\ball_H(v,2h)$ lies in one connected component of the cell and truncation at
$D$ is $1$-Lipschitz, we have $|d(w) - d(v)| \le 2h$ unconditionally for every
$w \in \ball_H(v,2h)$. Since $v$ avoids the chosen strip
($|d(v) - \theta| > 2h$), this bound forces all vertices of $\ball_H(v,2h)$
onto the same side of $\theta$, leaving $\ball_H(v,2h)$ unsplit. Summing across
all $\ell$ bits, vertices that enter a chosen strip at least once (and hence
all bad vertices) account for at most $1/8$ of the total weight.

\paragraph{Diameter and I/O cost.}
Each label copy moves across distance at most $D$ in $H$. Tracing any vertex's
final label back through at most $\ell$ copy steps shows that every vertex in a
final part lies within distance $\ell D$ of that label's original owner (even
if that owner later changed its own label). By the triangle inequality, every
final part has diameter at
most $2\ell D = 16\ell^2(4h+1) \le 80\ell^2 h \le (F-1)h$ in $H$
by~\eqref{eq:params}. Removing intercell edges produces a spanning subgraph of
$H$ and only increases distances, so the input width-$u$ pages remain valid on
the cell graph. In each bit step, deleting intercell edges, running the
cutoff-$D$ search (with $D/u = O(\ell)$ since $h \le 2u$), selecting $\theta$
by sorting vertices by strip index (choosing any absent strip index in
$\{0,\dots,8\ell-1\}$ of weight zero if one exists, and otherwise a
minimum-weight run, in one scan with $O(1)$ internal words), and fetching
start-of-step labels for $s(v)$ via a sorting join each take $O(\ell\Scan(R))$
I/Os for every $B \ge 1$. Across all $\ell$ bits, the partition takes
$O(\ell^2\Scan(R))$ I/Os, $O(B+R)$ disk words, and $O(B)$ internal words.
\end{proof}

\section{I/O-Efficient Depth-First Search Given a Path Layout}\label{sec:dfs-search}

We prove Theorem~\ref{thm:dfs-main} on the undirected graph $G$ of
Section~\ref{sec:representation} (ignoring edge lengths) by first designing a
depth-first search algorithm that operates on a decomposition of $G$ into
vertex-disjoint paths and memory-sized components, and then showing how to
construct such a decomposition during preprocessing in
Sections~\ref{sec:dfs-thin} and~\ref{sec:dfs-switch}.

Unlike shortest paths in Sections~\ref{sec:clock}--\ref{sec:cover}, depth-first
search can discover adjacent vertices at arbitrarily separated steps, so
distance-bounded neighborhood pages do not apply. Instead, we exploit our
freedom to choose the neighbor order (computing \emph{any} valid DFS forest)
together with the classical ancestor characterization of undirected
DFS~\cite{AA87,GGQ23}. A rooted spanning forest of $G$ is a DFS forest if and
only if every edge joins an ancestor to a descendant, which holds whenever the
search grows trees by always entering an unattached connected component from
its deepest already-attached neighbor. If $G$ has been decomposed into a small
family of vertex-disjoint simple paths whose removal leaves connected
components that fit in internal memory, then whenever the search reaches one of
these paths it can immediately walk along the longer remaining half of that
path in one step. Each visit thus halves the unattached vertices on that path,
bounding the total number of visits by a logarithmic factor times the number of
paths.

Below, we define path layouts, state the preprocessing guarantee
(Lemma~\ref{lem:dfs-layout}), and present the search algorithm with its
correctness and visit analysis (Section~\ref{sec:dfs-attach}). We then show how
circular exit lists update untouched components without loading them from disk
(Section~\ref{sec:dfs-circle}), batch all index updates on disk to prove a
self-contained search bound given any path layout
(Section~\ref{sec:dfs-files}), and combine the search with the layout
construction to prove Theorem~\ref{thm:dfs-main}
(Section~\ref{sec:dfs-proof}).

\subsection{Path layouts and the search algorithm}\label{sec:dfs-attach}

A \defn{path layout} (or \emph{layout}) of an induced subgraph of $G$ is a
(possibly empty) family of vertex-disjoint simple paths (possibly singletons)
whose deletion leaves connected components of mass at most $B$. Every
remaining component then fits in $O(B)$ internal memory together with all of
its incident edges. A layout of $k$ paths is represented on disk by listing
each path's vertices in order along the path. The following lemma states the
exact layout guarantee that Sections~\ref{sec:dfs-thin}
and~\ref{sec:dfs-switch} construct for $G$.

\begin{lemma}[Constructing a path layout]\label{lem:dfs-layout}
Given $G$, we can deterministically construct a path layout with
$k=\tO(1+N/B)$ paths in $\tO(\Scan(N))$ worst-case I/Os, using $O(B)$ internal
memory, $O(N)$ words on disk, and polynomial internal computation.
\end{lemma}

For the remainder of Sections~\ref{sec:dfs-attach}--\ref{sec:dfs-files}, we
assume we are given an arbitrary path layout of $G$ consisting of $k$ paths and
show how to construct a DFS forest in $\tO(\Scan(N)+k)$ I/Os
(Lemma~\ref{lem:dfs-search}). If a root is prescribed, we first isolate it as a
singleton path (by splitting the layout path containing it into up to two
subpaths plus the singleton, or adding it as a new singleton path if it lies
outside the layout). This adds at most two paths and can only shrink the
remaining components outside the paths. Let $Q$ be the union of the resulting
at most $k+2$ layout paths.

We grow a rooted forest of $G$ in compressed steps, numbering vertices by
\emph{attachment rank} in order of attachment as they join the forest (these
ranks serve only to compare depth along an ancestor chain and need not equal
final DFS discovery times). At any point during the search, call a connected component of the
unattached vertices outside $Q$ a \defn{piece}. Because every original
component of $G-Q$ has mass at most $B$, every piece throughout the search is a
subset of an original component of $G-Q$ and therefore fits in internal memory.

To preserve the DFS ancestor condition, every step must enter an unattached
connected component from its most recently attached neighbor $v$. If that
component still meets $Q$, following any path from $v$ into the component and
stopping at the first vertex $q\in Q$ keeps every interior vertex outside $Q$,
hence inside a single piece (or empty if $vq$ is a direct edge). Upon reaching
$q\in Q$, the search performs a \defn{visit} at $q$, appending $q$ together
with the longer of the two remaining unattached sides of $q$'s layout path,
ordered away from $q$. Because every visit consumes one side all the way to its
endpoint, the unattached part of each layout path stays a single (possibly
empty) contiguous interval throughout, and every visit leaves at most half of
that path's remaining vertices. Once all of $Q$ is attached, every remaining
unattached component is a piece of mass at most $B$, which can be loaded into
internal memory and finished by standard DFS. Algorithm~\ref{alg:dfs-search}
summarizes the procedure.

\begin{algbox}{DFS on a Path Layout}{alg:dfs-search}
Input: graph $G$ and a layout of at most $k+2$ paths with union $Q$ (any prescribed root isolated as a singleton path).
\begin{enumerate}[label=\textbf{\arabic*.},leftmargin=2em,topsep=3pt,itemsep=2pt]
  \item \textbf{While} $Q$ contains an unattached vertex:
  \begin{enumerate}[label=(\alph*),leftmargin=1.8em,topsep=2pt,itemsep=2pt]
    \item Pick the most recently attached vertex $v$ that reaches some unattached $q\in Q$ either by a direct edge or by a simple path whose interior lies in one piece. Attach the interior of that path below $v$ and perform a visit at $q$.
    \item If no such $v$ exists, start a new tree with a visit at any remaining vertex of $Q$ (choosing the prescribed root first if given).
  \end{enumerate}
  \item \textbf{For} each remaining piece (each has mass at most $B$): load it into internal memory, enter along any edge from its most recently attached neighbor (or start a new tree if none exists), and run standard DFS inside it.
\end{enumerate}
\end{algbox}

\begin{lemma}[Correctness and number of visits]\label{lem:dfs-chain}
Algorithm~\ref{alg:dfs-search} constructs a DFS forest honoring any prescribed
root in its component, and the number $R$ of visits is at most
$(k+2)(1+\lfloor\log_2 n\rfloor)$.
\end{lemma}
\begin{proof}
We maintain the invariant that for every connected component of unattached
vertices, all of its attached neighbors lie on a single ancestor chain in
attachment order. The invariant holds vacuously at the start. Because attachment ranks strictly increase along every root-to-leaf path, a
component's deepest attached neighbor is its most recently attached neighbor.
Consider any unattached component meeting $Q$ that has an attached neighbor.
Following any path from its deepest attached neighbor into the component and
stopping at the first vertex of $Q$ keeps all interior vertices outside $Q$,
hence inside one piece. That deepest neighbor is therefore eligible in
Step~1(a). Consequently, the globally most recently attached eligible vertex
$v$ chosen in Step~1(a) must also be the deepest attached neighbor of the
component it enters, and Step~1(b) starts a new tree only when no unattached
component meeting $Q$ has an attached neighbor. If a root is prescribed,
Step~1(b) attaches it first as a tree root, after which connectivity ensures
every remaining unattached component in its connected component has an attached
neighbor, so neither Step~1(b) nor Step~2 starts another tree there.

Appending the connecting path and visited interval extends that ancestor chain,
preserving the invariant for every component left behind (and similarly for
each local DFS in Step~2). The two endpoints of every edge in $G$ are therefore
comparable by ancestry. Ordering each vertex's adjacency list with its tree
children first guarantees that when DFS visits a vertex and explores its tree
children, every other neighbor is either an already-visited ancestor or a
descendant already visited inside a child subtree, so the forest is a valid DFS
forest.

For the visit bound, each visit consumes $q$ and the longer side of its
remaining interval, leaving at most half as many unattached vertices on that
path. Since each of the at most $k+2$ layout paths starts with at most $n$
vertices, each is visited at most $1+\lfloor\log_2 n\rfloor$ times, giving
$R\le (k+2)(1+\lfloor\log_2 n\rfloor)$.
\end{proof}

\subsection{Maintaining offers with exit lists}\label{sec:dfs-circle}

Lemma~\ref{lem:dfs-chain} bounds Step~1 of Algorithm~\ref{alg:dfs-search} to
$R=O((k+1)\log n)$ visits, so we can afford $O(1)$ random disk accesses per
visit
to load the single entered piece and stream the consumed path interval $J$. The
main I/O bottleneck is updating the \emph{untouched} pieces adjacent to $J$. A
single consumed interval $J\subseteq Q$ may have edges to $\Theta(N/B)$
untouched pieces, and loading all of them from disk would incur $\Omega(N)$
I/Os. When $J$ is consumed, every edge from an untouched piece $Z$ to $J$ stops
serving as a way out of $Z$ into unattached vertices of $Q$, and simultaneously
becomes a newly attached entrance into $Z$ whose endpoint in $J$ was attached
more recently than any previous neighbor of $Z$.

To handle these updates without loading untouched pieces, call an edge from a
piece to an unattached vertex of $Q$ an \defn{exit} of that piece. An
\defn{offer} pairs an edge from an attached source into a piece with an exit of
that piece, relying on connectivity of the piece to guarantee an internal path
between them. We maintain the \emph{offer invariant} that every piece having both
an attached neighbor and an exit holds an offer from its most recently attached
neighbor (additional valid offers from older attached neighbors may coexist),
and every direct edge from an attached vertex to an unattached vertex of $Q$
carries a direct offer. Extracting the live offer with the largest source
attachment rank then implements Step~1(a).

To update untouched pieces in bulk, order each piece's exits lexicographically
by path identifier, position along the path, and edge identifier, and chain
them into a circular linked list called an \defn{exit list} (a self-loop when
the piece has one exit). Each offer resides on a pointer of the exit list and
departs through the exit at the head of that pointer. Because every visited
interval $J$ is contiguous along a single layout path, all exits of any
untouched piece ending in $J$ form one contiguous sublist of its exit list
(Figure~\ref{fig:dfs-overview}(a)). Deleting that sublist removes every
invalidated exit and leaves at most one gap, which we splice with a single
bridge pointer carrying the piece's updated best offer from $J$.

At initialization, we compute the connected components of $G-Q$, join component
identifiers and path positions to edges, and sort by component and exit order
to construct all exit lists in $\tO(\Scan(N))$ I/Os using the primitives of
Section~\ref{sec:operations}. Direct edges with both endpoints in $Q$ are
handled uniformly by giving each such edge a two-entry circular exit list (one
entry per endpoint). No offers exist initially. Now consider one visit of
Step~1 with connecting-path interior $I$ (empty for a direct offer or Step~1(b)
restart, or a simple path inside one entered piece) and visited interval
$J\subseteq Q$ (including $q$).

\paragraph{Untouched pieces.}
Because pieces are distinct connected components of unattached vertices outside
$Q$, no vertex of $I$ can touch any other piece, so all new attached neighbors
of an untouched piece lie in $J$. On each untouched piece's exit list, delete
the contiguous sublist of exits ending in $J$ together with all incident
pointers and any offers on them. If at least one exit was deleted and at least
one survives, bridge the gap with a single new pointer. Because every vertex of
$J$ attaches later than all previously attached vertices, the last vertex of
$J$ (in visit order) touching this piece is now its latest attached neighbor.
Place on the bridge pointer an offer from that vertex leaving through the
pointer's head. For example, deleting exits $b$ and $c$ updates the exit list
as
\[
 a\longrightarrow\textcolor{warm}{b}\longrightarrow
 \textcolor{warm}{c}\longrightarrow d\longrightarrow a
 \qquad\longmapsto\qquad
 a\xrightarrow{\ \text{new offer}\ }d\longrightarrow a .
\]
Here the deleted exits $b$ and $c$ supply the candidate sources along $J$
(whose attachment ranks follow from their positions in $J$), and all untouched
pointers remain valid. Direct edges with both
endpoints in $Q$ follow the exact same rule on their two-entry exit lists,
where consuming one endpoint leaves a self-loop offering the other and
consuming both deletes the list.

\paragraph{The entered piece.}
When $I$ is nonempty, let $Z$ be the piece containing $I$. Discard $Z$'s entire
exit list and delete $I$ from $Z$. By connectivity of $Z$, every remaining
component $Z'$ of $Z\setminus I$ touches $I$, and every vertex in $I\cup J$
attached later than all previously attached vertices, so $Z'$'s latest attached
neighbor lies in $I\cup J$. Using $Z$'s discarded exit list to determine both which exits of $Z$ land in
$J$ (supplying all edges from each $Z'$ to $J$ with their path positions) and
which exits survive to unattached vertices of $Q\setminus J$, rebuild a fresh
exit list for each remaining component $Z'$ that still has at least one
surviving exit, placing an offer from its latest attached neighbor in $I\cup J$
on one pointer. Also create a one-entry self-loop exit list for each surviving
exit of $Z$ incident to $I$ (each direct edge from $I$ to an unattached vertex
of $Q\setminus J$), carrying the direct offer from its endpoint in $I$. These
updates restore the offer invariant.

\paragraph{Disk layout and per-visit work.}
Before the search begins, pack each original component of $G-Q$ contiguously on
disk with its incident edges and one attachment bit per vertex (each component
has mass at most $B$, so loading or writing it takes $O(1)$ I/Os), and store
its disk offset on every pointer of its exit lists (bridge pointers inherit
this offset from deleted pointers). Store each layout path contiguously on disk
with a metadata array holding its current unattached interval endpoints, plus a
cursor across paths for Step~1(b).

When a piece offer wins in Step~1(a), loading its original component into $O(B)$
memory and searching over unattached vertices identifies the current piece $Z$,
finds the connecting path $I$, marks $I$ attached, and rebuilds the remaining
components of $Z\setminus I$ in memory (filtering $Z$'s discarded exit list
against $J$ to find all surviving exits without extra disk lookups). A direct
offer has $I=\emptyset$ and requires no component load. Because
$J$ is a contiguous slice of one path, testing membership in $J$ and computing
attachment ranks along $J$ take $O(1)$ time from $J$'s endpoints and traversal
direction without loading $J$ into memory, while recording parent edges and
attachment ranks streams $J$ in $O(1+|J|/B)$ I/Os. Across all $R$ disjoint
intervals $J$, these piece and path accesses cost $O(\Scan(N)+R)$ I/Os and
$O(N)$ disk words. Once $Q$ empties, sorting joins annotate the packed components' incident edges
with attachment ranks, and Step~2 finishes all remaining pieces in packed order
in $\tO(\Scan(N))$ I/Os.

\subsection{Batching updates on disk}\label{sec:dfs-files}

To execute the exit-list updates of Section~\ref{sec:dfs-circle} without
scanning all exit lists on every visit, we store all live exit-list pointers in
a single ordered collection on disk. At each visit, we extract the live offer
with the largest source rank, query all live pointers with an endpoint in the
consumed interval $J$ (to identify gaps and latest sources on every hit
untouched piece), and, when $I$ is nonempty, query all live pointers belonging
to the entered piece's exit list (to delete that list and read off its live
exits).

Assign each exit list and each new pointer a fresh identifier, and represent
each live pointer by up to three record types in the ordered collection,
ordered primarily by type ($\text{offer}<\text{position}<\text{list}$) and
breaking ties by pointer identifier:
\begin{center}
\small
\begin{tabular}{@{}lll@{}}
\toprule
Record type & Order within the type & Records per pointer\\
\midrule
\emph{offer} & Decreasing source rank & One if carrying an offer\\
\emph{position} & Path identifier and position & One per distinct endpoint position\\
\emph{list} & Exit-list identifier & One\\
\bottomrule
\end{tabular}
\end{center}
Each visit executes these queries as a minimum extraction on the \emph{offer}
type (if any), a \emph{position} range query for $J$, and (when $I$ is
nonempty) a \emph{list} range query for the entered piece's exit list. Sorting
the reported records by exit-list and pointer identifier removes duplicates.
When deleting the winning pointer, we omit its \emph{offer} record because that
record was already extracted during the minimum extraction of the current
visit. Ignoring the entered piece's exit list (discarded and rebuilt in full),
each affected untouched exit list has either two reported pointers crossing
$J$'s boundary (one entering $J$ and one leaving $J$, giving the tail and head
of the bridge) or none (all exits lie in $J$, so the list is deleted). The
reported records also give the latest source on $J$ for each affected piece.

Each deleted exit accounts for at most two deleted pointers and at most one
inserted bridge pointer, each edge incidence ceases to be live at most once,
and rebuilding an entered piece modifies $O(B)$ records per visit. Including
initialization, the total number of insertions and deletions across the search
is
\begin{equation}\label{eq:dfs-volume}
 X = O(N + RB).
\end{equation}
Crucially, every path position is range-queried at most once (when consumed by
$J$), and every exit list is range-queried by identifier only when discarded.
Even deleted records and tombstones therefore match at most one range query
over their entire lifetime, which allows us to implement the ordered collection
with a simple tombstone-based logarithmic method (Bentley--Saxe / LSM-tree)
rather than a dynamic B-tree.

\begin{lemma}[Batched records]\label{lem:dfs-runs}
Maintain a dynamic ordered collection of records with unique keys partitioned
into \emph{offer} keys strictly smaller than all other keys. Starting empty,
consider any sequence of $x$ insertions, deletions of currently live
(unextracted) records, and successful minimum extractions of \emph{offer} keys,
together with $q$ range queries over non-\emph{offer} key intervals and
arbitrary emptiness tests for the \emph{offer} range. Suppose every inserted or
deleted record matches at most one range query over its lifetime. Then the
entire sequence costs $\tO(\Scan(x)+q)$ I/Os, $O(B)$ internal memory, and
$O(x+B)$ words of disk space.
\end{lemma}
\begin{proof}
Use the standard logarithmic method with signed deletions (tombstones). Buffer
updates in memory, representing each deletion by a negative copy of the
deleted record. Every $B$ changes, sort and flush the buffer as a new run on
disk. Whenever the two newest runs represent equally many flushes, merge them
into one run like carries in a binary counter (counting flushes even after
cancellations). Cancel opposite copies inside the buffer and during every
merge. Each record joins $O(\ell)$ merges, and at most $O(\ell)$ runs exist at
once. Keeping runs in creation order lets each merge replace a suffix via one
scratch file.

To test whether any \emph{offer} record remains or to extract the minimum
\emph{offer}, compare the heads of the buffer and all runs. If the smallest key
appears with both signs, cancel both copies and repeat. Unique keys and live
deletions ensure every negative copy matches an existing positive copy until
cancellation. Once the smallest remaining key appears uniquely with a positive
sign, an emptiness test checks whether it has type \emph{offer} without
consuming it, whereas a minimum extraction consumes that \emph{offer} record.
Consumed prefixes contain only \emph{offer} records and are skipped in later
merges and searches without affecting non-\emph{offer} range queries. Because
at most $O(\ell)$ runs exist and $B>\ell^2$ (Section~\ref{sec:prelims}),
caching $\lceil B/\ell\rceil$ records per run fits in $O(B)$ internal words
while loading $\Theta(B/\ell)$ records in $O(1)$ I/Os per refill ($O(\ell/B)$
I/Os per consumed record). Charging each refill to run creation or consuming
the previous cache bounds total merge and refill cost by $\tO(\Scan(x))$ I/Os.

For a range query, binary search each run, scan matching records, combine with
the buffer, sort, and cancel opposite copies. Binary searches and per-run
overhead take $\tO(1)$ I/Os per query. Because every inserted or deleted record
matches at most one range query over its lifetime, total reported volume before
cancellation is $O(x)$, giving $\tO(\Scan(x)+q)$ I/Os including sorting
(Section~\ref{sec:operations}).
\end{proof}

Combining the search algorithm, exit-list maintenance, and batched index yields
the following self-contained search bound for any given path layout.

\begin{lemma}[Searching a path layout]\label{lem:dfs-search}
Given a path layout of $G$ with $k$ paths (and an optional prescribed root), we
can deterministically construct a DFS forest of $G$ honoring the prescribed
root in its component in $\tO(\Scan(N)+k)$ worst-case I/Os, using $O(B)$
internal memory, $O(N)$ words on disk, and polynomial internal computation.
\end{lemma}
\begin{proof}
Correctness and the visit bound $R\le (k+2)(1+\lfloor\log_2 n\rfloor)$ follow
from Lemma~\ref{lem:dfs-chain}, with all tie-breaking determined by fixed
vertex and edge identifiers. Initialization and Step~2 take $\tO(\Scan(N))$
I/Os, and piece and path accesses across all visits take $O(\Scan(N)+R)$ I/Os
(Section~\ref{sec:dfs-circle}).

To keep disk space $O(N)$, partition the search into epochs of at most $N$
changes, rebuilding the ordered collection between visits whenever $N$ changes
have accumulated. A rebuild sorts all unconsumed records across the buffer and
runs via two-way mergesort in $O(B)$ internal memory, cancels opposite copies,
and inserts the surviving live records into a fresh empty structure in
$\tO(\Scan(N))$ I/Os. Because exit lists hold at most one pointer per live edge
incidence to $Q$, at most $O(N)$ records are live at any time, so each epoch
processes $x_j=O(N)$ updates and occupies $O(x_j+B)=O(N)$ disk words by
Lemma~\ref{lem:dfs-runs} (since $B<N/2$). Since there are at most
$\lfloor X/N\rfloor+1$ epochs and $O(R)$ queries in all, summing
Lemma~\ref{lem:dfs-runs} across epochs gives
$\tO(\Scan(X)+R)=\tO(\Scan(N)+R)$ I/Os by~\eqref{eq:dfs-volume}. Substituting
$R=\tO(k+1)$ yields $\tO(\Scan(N)+k)$ worst-case I/Os in total, using $O(B)$
internal memory and polynomial internal computation.
\end{proof}

\subsection{Proof of Theorem~\ref{thm:dfs-main}}\label{sec:dfs-proof}

Combining the path layout construction of Lemma~\ref{lem:dfs-layout} with the
path-layout search of Lemma~\ref{lem:dfs-search} proves
Theorem~\ref{thm:dfs-main}.

\begin{proof}[Proof of Theorem~\ref{thm:dfs-main}]
If $N\le 2B$ or $B\le\ell^2$, we apply the direct base cases of
Section~\ref{sec:prelims}. Otherwise ($\ell^2<B<N/2$), we construct a path
layout of $G$ with $k=\tO(1+N/B)$ paths using Lemma~\ref{lem:dfs-layout} in
$\tO(\Scan(N))$ worst-case I/Os, $O(B)$ internal memory, $O(N)$ disk words, and
polynomial internal computation. Running the deterministic search of
Lemma~\ref{lem:dfs-search} on this layout (honoring any prescribed root) takes
\[
  \tO(\Scan(N)+k) = \tO\bigl(\Scan(N)+1+N/B\bigr) = \tO(\Scan(N))
\]
worst-case I/Os within the same $O(B)$ internal-memory, $O(N)$ disk-space, and
polynomial internal-computation bounds. The algorithm identifies every tree
root and outputs a parent edge for every nonroot.
\end{proof}

The next two sections prove Lemma~\ref{lem:dfs-layout}.
Section~\ref{sec:dfs-thin} iteratively thins an initial layout of $n$ singleton
paths using path separators built by advancing a moving boundary in safe
rounds, while Section~\ref{sec:dfs-switch} proves the batched table-routing
primitive used to construct each safe round.

\section{Constructing the Path Layout}\label{sec:dfs-thin}

In this section we show how to deterministically construct a path layout of $G$
with $\tO(1+N/B)$ paths in $\tO(\Scan(N))$ I/Os (proving
Lemma~\ref{lem:dfs-layout}). Starting from the trivial layout of $n$ singleton
paths, we repeatedly thin the current layout until only $\tO(1+N/B)$ paths
remain. Following the parallel DFS framework of Aggarwal and
Anderson~\cite{AA87} and Ghaffari, Grunau, and Qu~\cite{GGQ23}, we thin a
layout by building small path separators via a moving boundary of
vertex-disjoint paths until every remaining component has at most half the
mass. Because any existing $k$-path layout already leaves components of mass at
most $B$ that fit in internal memory, setting aside a small fraction of its
paths on the moving boundary and advancing them in batched rounds lets us
extract each separator in $\tO(\Scan(N))$ I/Os without random vertex accesses.

A \defn{separator} of a connected graph $U$ of mass $w=\mu(U)$ is a family of
vertex-disjoint simple paths whose deletion leaves connected components of mass
at most $w/2$. A layout caps component mass at $B$ for in-memory processing,
whereas a separator halves the mass to give logarithmic recursion depth. On a
connected graph of mass $w>2B$, any layout is already a separator, and our goal
is to extract a much smaller separator while keeping valid layouts in place for
the recursive subproblems.

We first reduce constructing the final layout (Lemma~\ref{lem:dfs-layout}) to
the Thinning Lemma (Lemma~\ref{lem:dfs-thin}) below.
Sections~\ref{sec:dfs-boundary} and~\ref{sec:dfs-safe} prove
Lemma~\ref{lem:dfs-thin} by sweeping a moving boundary through safe rounds.
Section~\ref{sec:dfs-joins} constructs each safe round by batched binary
search over stack departure positions using the Table-Routing Lemma
(Lemma~\ref{lem:dfs-choices}), proved in Section~\ref{sec:dfs-switch}.

\begin{lemma}[Thinning]\label{lem:dfs-thin}
Let $U$ be a connected graph of mass $w=\mu(U)>2B$ with a layout of $k$ paths.
In $\tO(\Scan(N))$ I/Os, $O(B)$ internal memory, $O(N)$ disk space, and
polynomial internal computation, we can deterministically construct a separator
of $O(k/\ell^2)+\tO(w/B)$ paths together with layouts on the components left by
that separator, such that the separator and all resulting layouts together
contain at most $(1+O(1/\ell^2))k$ paths. The same resource bounds hold when
disjoint instances are processed together.
\end{lemma}

\begin{proof}[Proof of Lemma~\ref{lem:dfs-layout} assuming Lemma~\ref{lem:dfs-thin}]
Start from the trivial layout of $n$ singleton paths (whose deletion leaves
empty components). One pass of the following recursion replaces the current
layout with the paths it emits, processing each connected component separately.
On a component of mass $w>2B$, emit the separator from Lemma~\ref{lem:dfs-thin}
and recurse on the remaining components with their supplied layouts. On a
component of mass at most $B$, emit nothing. On a component of mass
$B<w\le 2B$, load it into $O(B)$ internal memory, run standard DFS, and mark
every vertex whose rooted subtree has mass strictly above $B$. Both the root
and every ancestor of a marked vertex are marked, and because two disjoint
subtrees cannot both have mass above $B$, the marked vertices form a single
simple path, which we emit. No edge of an undirected graph joins incomparable
DFS vertices, so every remaining component lies inside one unmarked subtree and
has mass at most $B$. By induction, the emitted paths form a valid layout.

Suppose the input layout to a pass has $k$ paths. Since component mass halves
at each level from at most $N$, the recursion has depth at most $\ell$. At
every depth, total active layout paths stay at most
$(1+O(1/\ell^2))^\ell k\le 2k$ (for sufficiently large $\ell$) and component
masses sum to at most $N$, while leaves of mass above $B$ emit at most $N/B$
paths in total. Summing Lemma~\ref{lem:dfs-thin} across all depths yields
\[
 k_{\mathrm{next}} \le O(\ell\cdot k/\ell^2) + \tO(N/B)
                   \le k/2 + \tO(N/B)
\]
for sufficiently large $\ell$. Repeating this thinning pass $\ell$ times on $G$
(feeding each output layout into the next pass) reduces $n/2^\ell\le 1$ and
leaves $\tO(1+N/B)$ paths. Batching all active components at each depth and
retaining only $G$, the current depth, and the emitted paths gives
$\tO(\Scan(N))$ I/Os, $O(B)$ internal memory, $O(N)$ disk space, and polynomial
internal computation.
\end{proof}

\subsection{The moving boundary}\label{sec:dfs-boundary}

To prove Lemma~\ref{lem:dfs-thin}, we sweep a moving boundary of growing paths
across $U$ to separate an unexplored region from an already-swept region until
the unexplored region drops to mass at most $w/2$. To keep the final separator
small ($O(k/\ell^2)$ paths) while preserving layouts for the recursive
subproblems, we place only a small $1/C$ fraction of the input layout paths on
the moving boundary as growing \emph{stacks} and leave all other input paths
untouched inside the unexplored region. In each round, stacks advance into the
unexplored region by joining those untouched paths or transferring into other
stacks, while releasing discarded suffixes behind the boundary.

Fix a connected instance $U$ of mass $w=\mu(U)>2B$ with an input layout of $k$
paths. Reserve $\sigma=\lceil k/C\rceil$ boundary slots, where $C\ge\ell^2$ is
a power of $\ell$ fixed in Section~\ref{sec:dfs-joins} (reserving a $1/C$
fraction keeps the boundary size $O(k/C)$ and lets Section~\ref{sec:dfs-switch}
store $O(C)$ state records per slot within $O(k)$ disk space). We assume $k$
exceeds a polylogarithmic multiple of $w/B$, made explicit in~\eqref{eq:dfs-cutoff}
and Section~\ref{sec:dfs-joins} (since $w>2B$, this guarantees $k>C$, so
$k>\sigma$ and $\sigma=O(k/C)$). Otherwise, since $w>2B$, deleting the input layout
already leaves components of mass at most $B<w/2$, so we simply output the
input layout as the separator and empty layouts on the remaining components.

Orient any $\sigma$ input paths from bottom to top as \defn{stacks}, and treat
each remaining input path as a \defn{free interval}. Across rounds, we maintain
the following partition of $U$:
\begin{itemize}
\item The \defn{boundary} $F$ holds the stacks together with a disjoint family
of paths set aside permanently as \defn{guards} (initially empty).
\item The \defn{free side} $A$ is the union of the connected components of
$U-F$ meeting at least one free interval (vertices of free intervals are called
\emph{interval vertices}).
\item The \defn{retired side} $D$ is the rest of $U-F$, equipped with a layout
of \emph{retired paths} (initially empty, since every component of $D$ already
has mass at most $B$).
\end{itemize}
Table~\ref{tab:dfs-notation} collects the notation used across
Sections~\ref{sec:dfs-thin} and~\ref{sec:dfs-switch}. By definition no edge
joins $A$ and $D$, and the boundary paths, free intervals, and retired paths
form the current layout of $U$, whose deletion leaves \emph{pieces} of mass at
most $B$ on either side. The sweep stops as soon as $\mu(A)\le w/2$. Refilling
after each round stops only when all $\sigma$ slots are full or no free
intervals remain (and initially $k>\sigma$). Because $A=\emptyset$ whenever no
free intervals remain, the continuation condition $\mu(A)>w/2$ implies at least
one free interval survives, so whenever a round starts, $A$ is nonempty and all
$\sigma$ slots are occupied.

\begin{table}[t]
\centering
\small
\begin{tabular}{@{}ll@{}}
\toprule
Symbol & Meaning in Sections~\ref{sec:dfs-thin} and~\ref{sec:dfs-switch} \\
\midrule
$k$, $w$ & input layout path count and mass $w=\mu(U)>2B$ of connected instance $U$ \\
$\sigma$ & boundary stack slots, $\sigma=\lceil k/C\rceil$ (Section~\ref{sec:dfs-boundary}) \\
$F$, $A$, $D$ & boundary (stacks and guards), free side, and retired side of $U$ \\
$\eta$ & guard budget factor per participating stack, $\eta=\ell^{-4}$ (Section~\ref{sec:dfs-safe}) \\
$p$ & size of the chosen exposure class for one round, $p\ge\sigma/(4\ell)$ (Section~\ref{sec:dfs-joins}) \\
$M_0$, $C$, $K$ & preference gap $M_0=\ell^7$, receiver capacity $C=M_0^2$, row count $K=C^3$ \\
$\mathcal{A}$, $\mathcal{B}$ & constructed routing table and competing benchmark routing (Section~\ref{sec:dfs-switch}) \\
$h(x)$, $\rho(e)$ & terminal height $h(x)\in\{0,\ldots,C\}$ and contact effective height (Section~\ref{sec:dfs-height}) \\
\bottomrule
\end{tabular}
\caption{Parameters and objects used in Sections~\ref{sec:dfs-thin} and~\ref{sec:dfs-switch}.}
\label{tab:dfs-notation}
\end{table}

\begin{figure}[t]
\centering
\begin{tikzpicture}[x=.81cm,y=.74cm,font=\small,>={Stealth[length=4.5pt]},
  path/.style={draw=ink,very thick},linkpath/.style={draw=water,very thick},
  discard/.style={draw=warm,thick,dashed}]
 \foreach \a in {0,8.7} {
   \draw[path] (\a,1.7)--++(3.2,0);
   \draw[path] (\a,0)--++(3.2,0);
   \foreach \i in {0,...,4} {
     \foreach \j in {0,1.7} {\fill[ink] (\a+.8*\i,\j) circle(2pt);}
   }
 }
 \node[anchor=east] at (-.1,1.7) {$S_1$};
 \node[anchor=east] at (-.1,0) {$S_2$};
 \draw[discard] (3.2,1.7)--(4.8,1.7);
 \draw[path] (3.2,0)--(4.8,0);
 \draw[linkpath,dotted] (3.2,1.7)--(3.2,0);
 \node[anchor=west,text=water] at (3.35,.8) {join};
 \node[text=warm] at (4.3,2.22) {tail};
 \node[below] at (3.2,0) {$x$};
 \node[font=\normalsize] at (6.85,.85) {$\longrightarrow$};
 \draw[linkpath] (11.9,1.7)--(11.9,0);
 \draw[path] (12.7,0)--(13.5,0);
 \foreach \i in {4,4.8} {
  \fill[warm] (\i,1.7) circle(2pt);
  \fill[ink] (\i,0) circle(2pt);
  \fill[ink] (\i+8.7,0) circle(2pt);
 }
 \node at (10.3,2.22) {one stack};
 \node[below] at (13.1,0) {remainder};
\end{tikzpicture}
\caption{A transfer from $S_1$ to $S_2$ when all stack vertices are exposed. At
$x$, four exposed vertices lie to the left and two to the right, so $S_1$
discards its last two vertices and appends $x$ and the left side of $S_2$ in
reverse. With no new exposure added on the join, the new counts are at most
$10$ and $2$, shrinking $(1+e_1)(1+e_2)$ from $8\cdot 8$ to at most
$11\cdot 3$.}
\label{fig:dfs-transfer}
\end{figure}
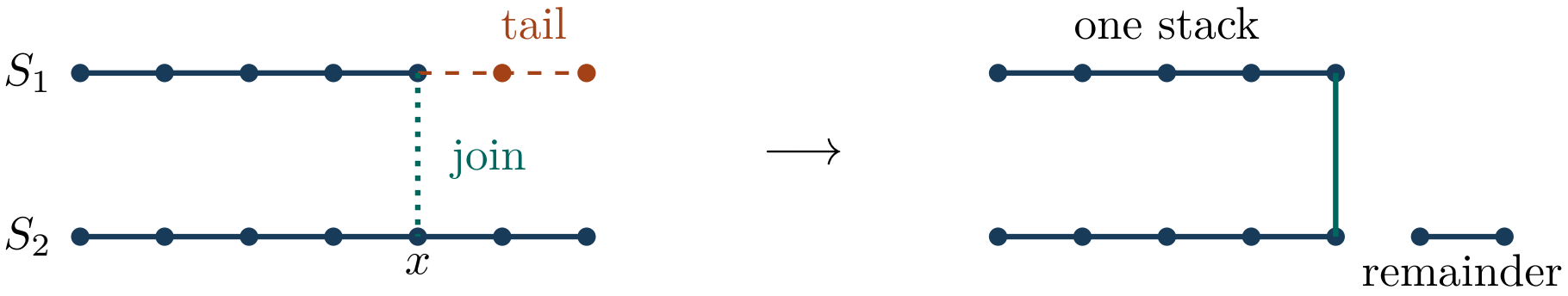

\paragraph{Round operations.}
A \emph{connection} joins a stack to an interval vertex or another stack by a
single edge or a simple path whose interior lies in one piece (on either side,
$A$ or $D$). In a round, each
stack is idle, empties (discarding the whole stack), sends a connection, or
receives one. Sending keeps the stack's prefix from its bottom through the
departure vertex, discards the suffix strictly above it, and appends the
connection. Any discarded portion of a stack is a \emph{tail}, and a sender's
discarded suffix is a \emph{proper tail}. Connections complete as follows:
\begin{enumerate}
\item \emph{Arrival on a free interval.} Order arrivals along the interval from
left to right and pair them consecutively. Join each pair of stacks along the
closed segment between their arrival vertices into one stack (vacating one
slot). If the last arrival stays unpaired, append it together with the longer
of the two subsegments on either side of it (up to the preceding pair or the
interval's end). All unused fragments remain free intervals.
\item \emph{Transfer to a stack.} If stacks only joined free intervals,
discarded proper tails could link through pieces and merge small pieces into
heavy retired components. Transfers prevent such links by routing one stack
directly into another before releasing tails. Call a stack vertex
\emph{exposed} if it has a neighbor in $A$ at the start of the round, and call
the number of such vertices its stack's \emph{exposure}. When a connection
reaches a receiving stack at vertex $x$, append $x$ together with whichever
side of $x$ holds more exposed vertices. The other side stays in its slot if
nonempty (Figure~\ref{fig:dfs-transfer}).
\end{enumerate}
Senders keep their bottoms, while joined pairs and transfer remainders may be
oriented either way. After installing the round's guards
(Section~\ref{sec:dfs-safe}), refill vacant slots one by one with a
\emph{longest} remaining free interval until all slots are full or none remain.

\subsection{Safe rounds and sweep analysis}\label{sec:dfs-safe}

Releasing tails from the boundary can reconnect the retired side to the free
side, or let multiple released tails link through small pieces behind the
boundary and merge them into a heavy retired component of mass above $B$. Our
safety conditions prevent the first event entirely and ensure every heavy
retired component contains at most one proper tail (which can then be kept as a
retired path). Because an emptied
stack vacates a slot, keeping it as a retired path adds no net paths, so
emptyings are treated separately from proper tails.

Set $\eta=\ell^{-4}$. A round may permanently designate a vertex-disjoint
family of \emph{guards}, each being a whole tail, an unused interval vertex (an
interval vertex with no arrival), or a path inside a piece avoiding all chosen
connections. A designated unused interval vertex is pulled out of its interval
as a singleton guard (possibly splitting the interval) only if it stays free
after arrivals (if arrivals already absorb it into a stack, it already lies on
the new boundary and needs no separate guard), before refilling. A \emph{link}
between two sets is a direct edge or a simple path with interior in one old
piece avoiding all guards and chosen connection interiors.

\begin{lemma}[Safe rounds]\label{lem:dfs-round}
Whenever a round is needed, we can deterministically find one in
$\tO(\Scan(N))$ I/Os, $O(B)$ internal memory, $O(N)$ disk space, and polynomial
internal computation (and within the same resource bounds across disjoint
instances), involving $t\ge\sigma/\ell^{O(1)}$ stacks and at most $\eta t$
guards, counting each emptying, sender, and transfer receiver once. Each stack
participates at most once, connections are vertex-disjoint, arrivals use
distinct interval vertices, and the following hold:
\begin{enumerate}[label=\textup{(\roman*)}]
\item\label{it:dfs-tails} No unguarded tail has a link to an unguarded unused
interval vertex remaining free, and no two unguarded proper tails have a link
to each other.
\item\label{it:dfs-transfer} In each transfer the two old exposures are
positive and within a factor of $3/2$, and no interior vertex of the transfer
has a neighbor on the new free side.
\end{enumerate}
\end{lemma}

Condition~\ref{it:dfs-tails} keeps released tails from reconnecting $D$ to $A$
or merging small pieces into multi-tail heavy components, while
Condition~\ref{it:dfs-transfer} ensures that transfers concentrate exposure
onto fewer stacks so the sweep terminates quickly. We first prove
Lemma~\ref{lem:dfs-thin} from Lemma~\ref{lem:dfs-round}, and construct a safe
round in Section~\ref{sec:dfs-joins}. Choose the small-$k$ cutoff of
Section~\ref{sec:dfs-boundary} so that
\begin{equation}\label{eq:dfs-cutoff}
 w/B \le \eta t
\end{equation}
holds in every round (possible since $\sigma\ge k/C$ and $t/\sigma$ is inverse
polylogarithmic).

\begin{proof}[Proof of Lemma~\ref{lem:dfs-thin} assuming Lemma~\ref{lem:dfs-round}]
Use primes for the state after a round.

\paragraph{Preserving the layout.}
If any released tail could reach a surviving free interval in $U-F'$, stopping
at the first old interval vertex and taking the last released tail before it
gives a subpath avoiding retained stacks, guards, and $D$ (since no edge joins
$D$ and $A$). That subpath runs through one old piece, forming a link forbidden
by~\ref{it:dfs-tails}. Every released tail therefore retires. Since any path in
$U-F'$ from $F\cup D$ to a surviving free interval (in $A$) must cross a
released tail in $F\setminus F'$, no vertex of $F\cup D$ can join $A'$, giving
$A'\subseteq A$.

Keep all old retired paths and all unguarded emptied stacks as retired paths.
After deleting them from $D'$, no component can contain two proper tails, as
two successive proper tails on a connecting path would form a link
violating~\ref{it:dfs-tails}. Since only subsets of old pieces (each of mass at
most $B$) remain besides proper tails, every remaining component of mass above
$B$ contains a unique proper tail. Retaining those proper tails reduces all
leftover components to mass at most $B$. Because disjoint components of mass
above $B$ number at most $w/B$, this adds at most $w/B\le\eta t$ paths
by~\eqref{eq:dfs-cutoff}.

Each emptying frees one slot, offsetting its retained retired path. Each pair
of arrivals frees one slot and creates at most one extra interval, an unpaired
arrival adds no interval, and refilling only changes a path's role. Each guard
adds at most two paths (the guard itself and at most one interval split). With
at most $\eta t$ heavy-component tails and $\eta t$ guards, the layout gains at
most $3\eta t$ paths per round.

\paragraph{Amortizing interval arrivals.}
Give each free interval of length $s$ a credit of
$\lambda(s)=\lceil\log_2(s+1)\rceil$ coins, and give each occupied slot a
reserve equal to the largest credit among current free intervals ($0$ if none
remain). Initially total credit is at most $k\ell$. Refilling vacant slots from
a longest remaining free interval ensures that the chosen interval's credit
covers the new slot's reserve, and existing reserves never increase:
\begin{itemize}
\item Each interval pays for its largest remaining fragment (a lone arrival
leaves length at most $s/2$, saving at least one coin).
\item Each pair of arrivals uses its vacated slot's reserve to pay for one
additional fragment (every non-largest fragment has length at most $s/2$,
saving at least one coin per pair even when fewer fragments remain).
\item Every emptying or slot-vacating transfer saves its reserve of at least
one coin (since at least one free interval exists at the start of every round),
while splitting an interval at a guarded vertex needs at most $\ell$ new coins.
\end{itemize}
For example, a pair at positions $4$ and $8$ on an interval of length $13$
leaves fragments of lengths $3$ and $5$. The interval pays for $5$ and the
vacated slot pays for $3$, while the next refill may take a different interval.
Since an interval with $j\ge 1$ pairs has at most $2j+1\le 3j$ arrivals and
each refill follows a vacancy, any prefix of rounds with $g$ guards incurs
$O(\ell(k+g))$ interval arrivals, emptyings, vacancies, and refills.

\paragraph{Amortizing transfers.}
Transfers may keep both slots full without touching free intervals, so we track
exposure concentration instead. Since $A'\subseteq A$, idle stacks never gain
exposure. For a transfer with sender exposure $e_1$ and receiver exposure
$e_2$, let $e_{\mathrm{rem}}$ be the old exposure in the remainder ($0$ if
empty). Taking the more exposed side gives $e_{\mathrm{rem}}\le e_2/2$,
and~\ref{it:dfs-transfer} gives $e_2/2\le 3e_1/4$ and zero new exposure on the
connection interior, so the two resulting stacks have new exposures
$e_1'\le e_1+e_2-e_{\mathrm{rem}}$ and $e_2'\le e_{\mathrm{rem}}$. Thus
\[
 (1+e_1)(1+e_2)-(1+e_1+e_2-e_{\mathrm{rem}})(1+e_{\mathrm{rem}})
 =(e_1-e_{\mathrm{rem}})(e_2-e_{\mathrm{rem}})
 \ge e_1 e_2/8 \ge (1+e_1)(1+e_2)/32 ,
\]
which implies $(1+e_1')(1+e_2')\le\frac{31}{32}(1+e_1)(1+e_2)$. Each transfer
therefore drops the potential $\sum_S\log_2(1+e(S))$ (where $e(S)$ is stack
$S$'s exposure) by at least $\log_2(32/31)=\Omega(1)$. The potential starts at
most $\sigma\ell$, and each interval arrival or refill raises it by $O(\ell)$.
Summing participations $T=\sum t$ over any prefix of rounds and substituting
$g\le\eta T$ with $\eta=\ell^{-4}$ gives
\[
 T = O\bigl(\ell^2(k+g)\bigr) = O\bigl(\ell^2 k + T/\ell^2\bigr).
\]
Absorbing the last term for large $\ell$ yields $T=O(k\ell^2)$. Since each
round involves $t\ge\sigma/\ell^{O(1)}$ stacks with $\sigma\ge k/C$, the sweep
terminates in $\ell^{O(1)}$ rounds and adds at most $3\eta T=O(k/\ell^2)$
paths.

\paragraph{Extracting the separator.}
If $\mu(A)\le w/2$ initially, return $F$ (every initial component of $D$ has
mass at most $B<w/2$, and $|F|=\sigma=O(k/\ell^2)$). Otherwise take the first
round with $\mu(A')\le w/2$ and return $F\cup F'$ (taking both boundaries
avoids bounding the mass switching sides in one round). Since $\mu(A)>w/2$
before this round, $\mu(D)<w/2$. In $U-(F\cup F')$, the surviving parts of $D$
and $A'$ are separated from each other and from the rest of $U$ (using
$A'\subseteq A$), and every vertex outside $F\cup F'\cup D\cup A'$ belongs to
an old piece (mass at most $B$) because every old interval vertex ceasing to be
free entered $F'$.

Represent $F\cup F'$ as vertex-disjoint paths by keeping $F$ plus the subpaths
of $F'\setminus F$ (each join, guard, or refill adds $O(1)$ subpaths), and keep
the old retired paths (which are disjoint from $F'$ and thus remain intact
inside $D\setminus F'$) and surviving free intervals as child layouts. Then
$F\cup F'$ has $O(\sigma+g)=O(k/\ell^2)$ paths, and the separator plus all
child layouts contain at most $k+O(k/\ell^2)$ paths. All bookkeeping outside
the $\ell^{O(1)}$ calls to Lemma~\ref{lem:dfs-round} reduces to connected
components, list ranking, and sorting (Section~\ref{sec:operations}), giving
$\tO(\Scan(N))$ I/Os, $O(B)$ internal memory, $O(N)$ disk space, and polynomial
internal computation (and similarly when disjoint instances are processed
together).
\end{proof}

\subsection{Finding a safe round by batched binary search}\label{sec:dfs-joins}

We now construct a safe round for Lemma~\ref{lem:dfs-round}. First partition
the $\sigma$ stacks by exposure into one zero-exposure class and geometric
classes $[(3/2)^j,(3/2)^{j+1})$ ($j\ge 0$), and pick a largest class of size
$p\ge\sigma/(4\ell)$. If this class has zero exposure, emptying all $p$ stacks
immediately gives a safe round with zero guards (no proper tails exist, and no
zero-exposure vertex has a neighbor in $A$). Otherwise, all $p$ stacks have
positive exposures within a factor of $3/2$. We restrict to these $p$ stacks
for the rest of the round.

To motivate the batched construction, consider a one-by-one greedy rule. Pick
an unused stack, route a connection through unused interior vertices departing
as close to its top as possible to an unused interval vertex or another unused
stack (breaking ties toward interval vertices, or emptying if none exists), and
mark used stacks and vertices. No two discarded tails can retain a link (the
earlier stack would have departed higher), no tail links to an unused interval
vertex, and no transfer can divert through unused vertices to an unused
interval vertex (the interval vertex would have won the tie). Processing stacks
one by one, however, could reopen pieces once per stack. Since we only need an
inverse-polylogarithmic fraction of stacks to participate, we simulate top-most
departures across all $p$ stacks simultaneously by \emph{batched binary
search} over $\ell$ halving iterations, then redirect any transfer that can
divert to an unused interval vertex and guard a maximal packing of any rare
remaining links.

\paragraph{Tables and benchmark routings.}
In each binary-search iteration, every active stack splits its current search
segment into an upper half and a lower half and prefers a route departing from
its upper half. Routing all $p$ stacks into a single round could suffer
congestion on shared pieces or receiving stacks, so instead we construct a
\emph{table} of $K$ candidate rounds (rows) in which each stack sends
at most once across the entire table and receives up to $C$ times. Spreading
senders across $K$ rows gives the batched push-relabel subroutine of
Section~\ref{sec:dfs-switch} enough headroom to route almost every eligible
sender, and after $\ell$ iterations, averaging over the $K$ rows selects one
row with many valid proposals and few forbidden links. To prove that batched
binary search loses few senders and leaves few missed higher departures, we
compare each table against any hypothetical \emph{benchmark routing} obeying
the same aggregate vertex and receiver capacities without row assignments.

Formally, a \defn{route} is a connection (a direct edge or simple path with
interior in one piece) from one of the $p$ stacks to an interval vertex or
another of the $p$ stacks. A \defn{table} has $K$ rows, each representing a
candidate round with vertex-disjoint route interiors, distinct interval
vertices, and each stack appearing at most once across sender and receiver
roles. Across all $K$ rows, each stack sends at most once and receives at most
$C$ times. Set
\[
 M_0 = \ell^7,\qquad C = M_0^2,\qquad K = C^3 .
\]
Here $M_0$ bounds per-iteration errors so that $\ell^2/M_0=o(\eta)$, while $C$
and $K$ provide the receiver capacity and row-averaging headroom used in
Section~\ref{sec:dfs-switch}. For each iteration, we specify the eligible
senders, their allowed first edges, and which allowed edges are
\emph{preferred} (the rest are \emph{ordinary}). A sender's choice in a table,
ordered best to worst, is \emph{preferred}, \emph{ordinary}, or \emph{unsent}.
A route \emph{matches} a sent choice if it uses a first edge of the same
category (even with a different interior or destination).

A \defn{benchmark routing} (or \emph{benchmark}) uses the same eligible senders
and allowed first edges without row assignments, using each interior and
interval vertex at most $K$ times and delivering up to $C+1$ routes per stack
(the extra arrival lets us test a tail against a stack already receiving $C$
routes). An \emph{upgrade} is an additional route for a stack in a strictly
better category than its choice in the table.

\begin{lemma}[Table routing]\label{lem:dfs-choices}
In $\tO(\Scan(N))$ I/Os, $O(B)$ internal memory, $O(N)$ disk space, and
polynomial internal computation (and within the same resource bounds across
disjoint instances), we can deterministically construct a table with the
following guarantees:
\begin{enumerate}[label=\textup{(\roman*)}]
\item\label{it:dfs-cover} If some benchmark routing serves every eligible
sender, then at most $O(p/M_0)$ eligible senders are unsent in the table.
\item\label{it:dfs-upgrade} If a benchmark routing matches all but $d$ of the
table's sent choices and also contains $q$ upgrades, with at most one upgrade
per stack, then $q\le d+O(p/M_0)$.
\end{enumerate}
\end{lemma}

Part~\ref{it:dfs-cover} commits senders to one half without losing many at the
next iteration, while Part~\ref{it:dfs-upgrade} charges any remaining forbidden
link to the iteration where its departure was preferred over the chosen one. We
prove Lemma~\ref{lem:dfs-choices} in Section~\ref{sec:dfs-switch} and use it in
Algorithm~\ref{alg:dfs-round} to prove Lemma~\ref{lem:dfs-round}.

\begin{algbox}[t]{Safe Round via Batched Binary Search}{alg:dfs-round}
Input: $p\ge\sigma/(4\ell)$ stacks in one positive exposure class (within factor $3/2$).
\begin{enumerate}[label=\textbf{\arabic*.},leftmargin=2em,topsep=3pt,itemsep=2pt]
  \item \emph{Batched binary search.} Initialize every stack as an eligible sender whose active segment is the entire stack. Repeat for $\ell$ iterations: split each active segment evenly into an upper half and a lower half (keeping singletons as upper halves), allow all first edges leaving active segments, mark upper-half departures as preferred (and lower-half departures as ordinary), and construct a table via Lemma~\ref{lem:dfs-choices}. Each stack sending in the table restricts its active segment to the half containing its departure, while unsent stacks drop out as senders (all $p$ stacks remain eligible receivers).
  \item \emph{Proposals.} Each surviving sender (now narrowed to one vertex) proposes its final route in its assigned row. Each dropped sender proposes to empty in any row where it does not receive (possible since $C<K$), giving $p$ proposals across the $K$ rows.
  \item \emph{Redirect and pack links.} Processing one row at a time, run two piece sweeps using time-forward processing. First, (a) sweep all pieces to redirect any transfer that can divert from an interior vertex through otherwise unused vertices of its piece (avoiding all proposed routes) to an unused interval vertex, repeating within each piece until no turn remains. Second, (b) sweep all pieces and direct edges (treated as empty-interior pieces) to greedily pack a maximal collection of vertex-disjoint links from proposed tails to unused interval vertices or other proposed tails avoiding all proposed routes (using each tail and interval vertex at most once).
  \item \emph{Select and guard.} Pick a row maximizing $u-3z/\eta$, where $u$ counts its proposals and $z$ its packed links, and rerun Step~3 on that winning row to materialize its explicit redirected routes and packed links. Guard both endpoints and any nonempty interior of each packed link in the chosen row.
\end{enumerate}
\end{algbox}

\begin{proof}[Proof of Lemma~\ref{lem:dfs-round} assuming Lemma~\ref{lem:dfs-choices}]
We analyze Algorithm~\ref{alg:dfs-round}. The first iteration may leave many
senders unsent. At every later iteration, forgetting the row assignments of the
previous iteration's table yields a benchmark serving every remaining eligible
sender, so Part~\ref{it:dfs-cover} bounds total dropouts \emph{after} the first
iteration by $O(\ell p/M_0)$.

In Step~3(a), each redirection preserves the route's first edge, frees interior
vertices only in the same piece, and leaves the old receiving stack idle.
Because later pieces only consume unused interval vertices (never freeing one),
no later piece can create a new turn in an earlier piece.

\paragraph{Counting packed links.}
Orient each packed link away from a tail (arbitrarily between two tails). Since
each stack proposed in one row (and only proposed tails participate in
Step~3(b)), each stack is an endpoint of at most one packed link across the
entire table. Together with the redirected routes, all packed links obey the
benchmark capacities (each row uses each interior and interval vertex at most
once, and each stack receives at most $C$ routes plus one extra link).

Any packed link leaving a surviving sender departs strictly above its chosen
departure vertex, so charge it to the unique iteration whose active segment
contains both vertices and splits them into opposite halves (where the link was
preferred and the chosen departure was ordinary). Charge any packed link from a
first-iteration dropout as an upgrade at the first iteration, and count links
from the $O(\ell p/M_0)$ later dropouts separately. For any fixed iteration,
form a benchmark from all final redirected routes plus \emph{only} the packed
links charged to that iteration. Every final sender matches its choice at that
iteration (later departures stayed inside its chosen half and redirection keeps
first edges), so only later dropouts miss matches. By
Part~\ref{it:dfs-upgrade}, at most $O(\ell p/M_0)$ links charge to each
iteration. Summing across all $\ell$ iterations plus later dropouts bounds
total packed links across all $K$ rows by $O(\ell^2 p/M_0)=o(\eta p)$.

\paragraph{Row selection, safety, and resource bounds.}
Across all $K$ rows, the scores $u-3z/\eta$ sum to $p-o(p)$, so the chosen row
in Step~4 satisfies
\[
 t \ge u \ge p/(2K) \ge \sigma/(8K\ell),
 \qquad 3z \le \eta t,
\]
where $t$ also counts stacks receiving transfers. This makes~\eqref{eq:dfs-cutoff}
valid whenever $k>8CK\ell\,w/(\eta B)$, fixing the cutoff in
Section~\ref{sec:dfs-boundary}.

Guarding both endpoints and any nonempty interior of each packed link in the
chosen row uses at most $3z\le\eta t$ guards (any unused interval vertex
absorbed by an arrival already lies on the new boundary). Any remaining
forbidden link would contradict maximality of the packing,
proving~\ref{it:dfs-tails}. If an interior vertex of a transfer still had a
neighbor on the new free side, following a path in $A'$ to its first surviving
interval vertex stays inside $A\setminus F'$ (since $A'\subseteq A$
by~\ref{it:dfs-tails} and Section~\ref{sec:dfs-safe}), avoiding all stacks,
discarded tails, proposed routes, guards, and earlier interval vertices, and
thus forms a turn inside the same piece that contradicts Step~3(a). Together
with exposure-class selection, this proves~\ref{it:dfs-transfer}.

Finally, $\ell$ calls to Lemma~\ref{lem:dfs-choices} and $O(K)$ piece sweeps in
Step~3 take $\tO(\Scan(N))$ I/Os. During Step~3, we process one row at a time
in $O(N)$ scratch disk space (marking interval vertices targeted by proposed
routes in that row as used before Step~3(a), and using time-forward processing
to pass one-bit usage flags for interval vertices and tails between pieces),
recording only each row's score $(u,z)$ across rows. Rerunning Step~3 once on
the winning row in Step~4 materializes its pairwise vertex-disjoint redirected
routes and packed links in $O(N)$ disk space, keeping the entire round within
$O(B)$ internal memory, $O(N)$ disk space, and polynomial internal computation
(and similarly across disjoint instances).
\end{proof}

\section{Constructing Routing Tables}\label{sec:dfs-switch}

In this section we show how to deterministically construct a routing table of
$K=C^3$ candidate rounds in $\tO(\Scan(N))$ I/Os (proving the Table-Routing
Lemma, Lemma~\ref{lem:dfs-choices}). Recall why the batched binary search of
Section~\ref{sec:dfs-joins} needs this primitive. In each binary-search
iteration, we are given $p$ stacks and a set of eligible senders whose allowed
first edges are partitioned into \emph{preferred} edges (departing from each
stack's upper half) and \emph{ordinary} edges (departing from its lower half).
We want a table of $K$ rows (each row a valid candidate round of vertex-disjoint
routes through single pieces using each stack at most once) in which each stack
sends at most once across the table and receives at most $C=M_0^2$ times. To
ensure that batched binary search loses few senders and leaves few missed
higher departures, the table must compete with any row-free \emph{benchmark
routing} $\mathcal{B}$ obeying the same aggregate vertex capacity $K$ and
receiver capacity $C+1$. Whenever $\mathcal{B}$ serves every eligible sender,
our table must leave at most $O(p/M_0)$ senders unsent, and whenever
$\mathcal{B}$ matches all but $d$ of the table's sent choices, $\mathcal{B}$
can contain at most $d+O(p/M_0)$ upgrades (with at most one upgrade per stack).

Conceptually, our algorithm is a batched external-memory \emph{push-relabel}
method. Each eligible sender starts with one \emph{token} seeking a
destination, and integer terminal heights (with an $M_0$ height penalty on
ordinary first edges) ensure that waiting senders try preferred edges before
ordinary ones. In standard push-relabel or augmenting-path routing, displacing
a route at a full destination would immediately chase a chain of displacements
across different pieces, triggering random disk accesses. Allowing one unit of
temporary excess at each destination decouples the pieces. We sweep through the
pieces of each row in a fixed disk order via time-forward processing, making
local updates inside each piece in memory and forwarding only each terminal's
small state between pieces. At termination, discarding one route at each
overfull destination produces the feasible table $\mathcal{A}$.

Sections~\ref{sec:dfs-local} and~\ref{sec:dfs-height} define row state, local
switches, and height-guided batch sweeps. Section~\ref{sec:dfs-compare} derives
both guarantees of Lemma~\ref{lem:dfs-choices} from a single height inequality
evaluated at scales $C$ and $M_0$. Section~\ref{sec:dfs-overlay} proves that
inequality via flow decomposition across the $K$ rows, and
Section~\ref{sec:dfs-disk} implements the sweeps in $\tO(\Scan(N))$ I/Os and
linear disk space.

\subsection{Row state and local switches}\label{sec:dfs-local}

Start with $K$ empty rows and place one token at each eligible sender. A route
carries its sender's token to a destination. Each interval vertex has capacity
$1$ in each row (treating its $K$ row copies as distinct destinations), and
each receiving stack is a single destination of capacity $C$ shared across all
rows. A stack's sending and receiving roles are separate terminals, and every
\defn{terminal} is either a sender or one of these destinations.

A destination is \emph{full} at capacity and \emph{overfull} with one extra
token beyond capacity. A token \emph{waits} if it sits at its sender or is the
extra token at an overfull destination. Only a waiting token may move, and only
to a terminal with no waiting token. In particular, no terminal ever holds more
than one waiting token, so every destination holds at most one token above
capacity. For example, one piece may route a second token to a full interval
vertex, and a later piece may then withdraw its own route instead. Tokens at a
destination are interchangeable, and only a waiting token can leave, so once a
destination reaches full capacity it remains at least full until termination.

\paragraph{Contacts and row bans.}
In each piece of each row, store only the first and last edges of the routes
traversing that piece, called their \defn{contacts} (treating each direct edge
as a piece with one private subdivision vertex, so every route has both a first
contact and a last contact inside some piece). We may re-pair the contacts
inside a piece arbitrarily whenever vertex-disjoint interiors exist. To keep
re-pairing safe, we enforce a permanent row-ban rule. Once a stack uses any
contact in a row, \emph{ban} that stack from adding further contacts in that
row (its existing contact may still be removed, but no new one may be added).
In particular, no stack can both send and receive in the same row, so re-pairing
inside a piece can never form a route returning to its own stack.

\paragraph{Local switches.}
In one piece of one row, a \defn{switch} toggles two contacts so that the new
contact set remains routable, respecting all row bans and using distinct stacks
whenever both contacts belong to stacks. A switch transfers one token from a
terminal $u$ to a terminal $v$ as follows:
\begin{center}
\small
\begin{tabular}{@{}lll@{}}
\toprule
 & At a sender & At a destination\\
\midrule
$u$ loses a token & Add a first edge & Remove a last edge\\
$v$ gains a token & Remove a first edge & Add a last edge\\
\bottomrule
\end{tabular}
\end{center}
For instance, adding a first edge and a last edge creates a new route from a
waiting sender to a destination, toggling two first edges lets a waiting sender
displace a routed sender, and removing a last edge and a first edge cancels a
route to return an excess token to its sender. We distinguish whether a switch
is \emph{possible} (depending only on contacts and row bans) from whether it is
\emph{executable} (also respecting tokens and heights), so switches can later
compare two routings without simulating one from the other.

Given any routing of the current contacts in a piece, build its directed
\defn{residual graph} by splitting each interior vertex $v$ into an
\emph{in-node} $v_{\mathrm{in}}$ and \emph{out-node} $v_{\mathrm{out}}$ joined
by a unit-capacity forward arrow $(v_{\mathrm{in}},v_{\mathrm{out}})$,
replacing each internal undirected edge by both out-to-in arrows, giving each
allowed first edge incident to $v$ a private leaf pointing into
$v_{\mathrm{in}}$ and each last edge incident to $v$ (to any receiving stack or
interval vertex) a private leaf pointing out of $v_{\mathrm{out}}$ (an edge
serving both roles of a stack receives two distinct leaves), and reversing all
arrows used by the current routes.

\begin{lemma}[Residual graph]\label{lem:dfs-alternating}
In any piece's residual graph (of size linear in the piece and its incidences),
every possible switch is realized by a simple directed path between contact
leaves. More generally, the difference between two routings decomposes into
cycles and directed walks pairing their changed contacts, and every walk whose
endpoints obey the switch restrictions gives a possible switch in the original
routing.
\end{lemma}
\begin{proof}
A simple directed path between contact leaves performs one of the four contact
toggles in the table above (because unused first edges and reversed used last
edges point into the piece, whereas reversed used first edges and unused last
edges point out). Deleting backward-traversed used arrows and adding
forward-traversed unused arrows keeps in-degree equal to out-degree at every
internal node, while the single arrow $(v_{\mathrm{in}},v_{\mathrm{out}})$
keeps interiors vertex-disjoint. Erasing cycles leaves the required routing.

Conversely, superimpose the second routing onto the reversal of the first and
cancel opposite copies of each arrow. Pairing incoming and outgoing arrows at
each internal node decomposes the difference into cycles and directed walks
joining exactly the changed contacts. Erasing cycles from any walk with
permitted endpoints gives the desired directed path (in particular, if only two
contacts change, they must pair with each other).
\end{proof}

By Lemma~\ref{lem:dfs-alternating}, any feasible contact set can be routed
locally when loading a piece. Starting from the empty routing restricted to the
target contacts, repeatedly connect two missing contacts by a directed path
until all are installed (comparing against any feasible routing guarantees a
path exists without removing installed contacts). Reconstructing a row thus
needs no stored interiors or switch history.

\subsection{The height rule and sweep bound}\label{sec:dfs-height}

To make waiting senders try preferred routes before ordinary ones, give every
terminal $x$ an integer height $h(x)\in\{0,1,\ldots,C\}$ (initially $0$, where
$C=M_0^2$) and define the \emph{effective height} of a contact $e$ at $x$ by
\[
 \rho(e)=
 \begin{cases}
 h(x)-M_0 & \text{if $e$ is an ordinary first edge},\\
 h(x) & \text{otherwise}.
 \end{cases}
\]
The \emph{drop} of a switch transferring a token from $u$ to $v$ is the
effective height of the toggled contact at $u$ minus that at $v$. We maintain
\begin{equation}\label{eq:dfs-drop}
 \text{Every possible switch has drop at most one.}
\end{equation}
We execute only switches of drop exactly one from a waiting token at height
strictly below $C$ to a terminal with no waiting token, calling an executed
switch a \emph{move}. For example, a waiting sender can route to a height-$0$
destination below capacity at height $1$ via a preferred edge or at height
$M_0+1$ via an ordinary edge.

\paragraph{Invariant preservation under moves.}
Initially all rows are empty and all heights are zero, so every possible switch
adds a first edge and a last edge and has drop at most zero. Suppose a move is
executed and consider any switch possible afterward in the same piece and row.
Comparing the original contacts with those after both switches (canceling any
contact toggled twice), every stack with a newly added contact was unbanned
originally, and all stacks with surviving changed contacts are pairwise
distinct by the row-ban rule (a banned stack cannot add a contact, and no stack
holds two active contacts in one row). By Lemma~\ref{lem:dfs-alternating}, the
net change splits into at most two switches already possible before the move.
Since toggling a contact back reverses its effective-height contribution, the
sum of the move's drop and the hypothetical switch's drop equals the sum of
drops of those at most two pre-move switches, which is at most two
by~\eqref{eq:dfs-drop}. As the move used drop one, the hypothetical switch has
drop at most one. Across other pieces or rows, new row bans only remove
possibilities, preserving~\eqref{eq:dfs-drop} globally.

\paragraph{Raising heights in batches.}
A \defn{sweep} visits every piece of every row once, making moves in each piece
until none remain executable. Raising all waiting terminals immediately after a
sweep could break~\eqref{eq:dfs-drop}. If an earlier piece skipped a drop-one
switch from $u$ to $v$ because $v$ held a waiting token, and a later piece
moved $v$'s token away, raising $u$ afterward would create a drop-two switch.
Algorithm~\ref{alg:dfs-table} avoids this by repeating high-move sweeps and
permanently \emph{freezing} both endpoints of every move made during a low-move
sweep before raising heights (a possible switch may no longer toggle any
contact of a frozen terminal).

\begin{algbox}[t]{Batched Push-Relabel Table Construction}{alg:dfs-table}
Input: $p$ stacks, eligible senders with preferred/ordinary first edges, capacities $C=M_0^2$, and $K=C^3$ empty rows.
\begin{enumerate}[label=\textbf{\arabic*.},leftmargin=2em,topsep=3pt,itemsep=2pt]
  \item Place one token at each eligible sender and set $h(x)\leftarrow 0$ for every terminal $x$.
  \item \textbf{Repeat:}
  \begin{enumerate}[label=(\alph*),leftmargin=1.8em,topsep=2pt,itemsep=2pt]
    \item Run one sweep across every piece of every row, executing drop-one moves in each piece until none remain executable.
    \item \textbf{If} the sweep made at least $p/C^4$ moves, continue to the next sweep at the same heights.
    \item Otherwise, permanently \emph{freeze} both endpoints of every move made in this sweep, and increment $h(x)\leftarrow h(x)+1$ for every unfrozen terminal $x$ with a waiting token and $h(x)<C$. \textbf{If} fewer than $p/C$ terminals rose, stop.
  \end{enumerate}
  \item Discard one incoming route at each overfull destination to obtain the output table $\mathcal{A}$.
\end{enumerate}
\end{algbox}

\begin{lemma}[Cost of the height rule]\label{lem:dfs-sweeps}
Algorithm~\ref{alg:dfs-table} preserves~\eqref{eq:dfs-drop}, makes at most
$2pC$ moves in $O(C^5)$ sweeps, and freezes $O(p/C^2)$ terminals.
\end{lemma}
\begin{proof}
Only a possible switch of drop one from a rising terminal $u$ to a nonrising
terminal $v$ could break~\eqref{eq:dfs-drop}. Neither endpoint moved during the
sweep (Step~2(c) froze all moving endpoints before raising heights), so $u$'s
token waited throughout. If $v$ were a waiting sender it would have no first
edge to remove, and if $v$ were a waiting destination it would be unfrozen and
nonrising and hence at height $C$, too high for a drop of one from $u$. Thus
$v$ had no waiting token during the sweep. Since the piece's contacts did not
change after we left it and row bans only grew, this switch was already
executable when we finished the piece, a contradiction.

For move and sweep counts, consider the nonnegative potential
\[
 \sum_{x\text{ with a waiting token}} h(x)
 + M_0\cdot\#\{\text{ordinary routes}\}.
\]
Each move lowers this potential by its drop of one (the second term tracks the
$M_0$ deduction at ordinary first edges, and a token stops waiting only upon
entering a destination below capacity, which has height $0$ since only overfull
destinations rise). Each unit raise increases the potential by one. At most $p$
senders and at most $p$ destinations can ever rise (every rising destination
stays full and holds at least one of the at most $p$ tokens), giving at most
$2pC$ raises and hence at most $2pC$ moves. High-move sweeps therefore number
at most $2pC/(p/C^4)=2C^5$, while all freezing sweeps except the last raise at
least $p/C$ terminals, giving at most $2C^2+1$ freezing sweeps and fewer than
$2p/C^4$ frozen terminals per sweep ($O(p/C^2)$ total).
\end{proof}

\subsection{Two-scale height analysis}\label{sec:dfs-compare}

Let $\mathcal{A}^+$ denote the routes right before Step~3 of
Algorithm~\ref{alg:dfs-table} trims each overfull destination to form
$\mathcal{A}$. Every sender appears at most once in $\mathcal{A}$, row bans
enforce at most one role per stack per row, and Step~3 enforces all destination
capacities. We now use the final heights to compare $\mathcal{A}$ against any
benchmark routing $\mathcal{B}$.

At termination, only $O(p/C)$ waiting tokens sit below height $C$ (both
unfrozen and frozen), and at most $O(p/C)$ routes of $\mathcal{A}^+$ touch a
frozen terminal (each of the $O(p/C^2)$ frozen terminals has at most $C+1$
active contacts). For any route in $\mathcal{A}^+$ avoiding frozen terminals,
removing both of its contacts transfers a token from its destination back to
its sender and is a possible switch regardless of token states,
so~\eqref{eq:dfs-drop} gives the \emph{reversal bound}, stating that its first
contact has effective height at least its destination height minus one. Thus
every non-frozen ordinary route has sender height at least $M_0-1$, and all but
$O(p/C)$ eligible senders left unsent in $\mathcal{A}$ have height at least
$C-1$ (either still waiting at height $C$, or trimmed at a height-$C$ overfull
destination outside the $O(p/C)$ frozen-route and low-token exceptions).

To derive both parts of Lemma~\ref{lem:dfs-choices} from one inequality, we
clip effective heights at a scale parameter $H\in[0,C]$. Unsent senders reach
height near $C$ (for Part~\ref{it:dfs-cover}), whereas in the upgrade bound
(Part~\ref{it:dfs-upgrade}) a missing match should cost at most one upgrade on
the scale of $M_0$. Write
\[
 s_H(e) = \min\{H,\max\{0,\rho(e)\}\},
\]
and let $S_H(\mathcal{P})$ be the sum of $s_H(e)$ over the first edges of a
route collection $\mathcal{P}$ (with multiplicity). We restrict benchmarks to
at most two routes per sender, which suffices for both parts of
Lemma~\ref{lem:dfs-choices}.

\begin{lemma}[Comparison by heights]\label{lem:dfs-compare}
For every benchmark $\mathcal{B}$ with at most two routes per sender and every
$0\le H\le C$,
\begin{equation}\label{eq:dfs-height}
 S_H(\mathcal{B}) \le S_H(\mathcal{A}) + O(p).
\end{equation}
\end{lemma}

\begin{proof}[Deriving the two guarantees of Lemma~\ref{lem:dfs-choices} from Lemma~\ref{lem:dfs-compare}]
For Part~\ref{it:dfs-cover}, set $H=C$ and take a benchmark serving every
eligible sender once. Outside the $O(p/C)$ exceptions, each eligible sender
missed by $\mathcal{A}$ has height at least $C-1$, so $\mathcal{B}$ gains at
least $C-1-M_0$ on it, while switching edge category on a shared sender loses
at most $M_0$. For $u$ missed eligible senders (accounting for the $O(p/C)$
exceptions adds at most $O((p/C)\cdot C)=O(p)$ to the right-hand side),
\eqref{eq:dfs-height} gives
\[
 u(C-1-M_0) \le pM_0 + O(p),
\]
so $u=O(p/M_0)$ since $C=M_0^2$.

For Part~\ref{it:dfs-upgrade}, set $H=M_0$ and retain only one matching route
per matched sent choice and the at most one upgrade per sender (so
$\mathcal{B}$ has at most two routes per sender). A match contributes equally to both sides, and each missing match
loses at most $M_0$. Every upgrade of a non-exceptional ordinary sender uses a
preferred edge (contributing at least $M_0-1$ by the reversal bound), and every
upgrade of a non-exceptional unsent sender also contributes at least $M_0-1$
even on an ordinary edge (since $C-1-M_0\ge M_0-1$). The $O(p/C)$ exceptions
affect $S_{M_0}$ by $O(pM_0/C)=o(p)$, so~\eqref{eq:dfs-height} gives
\[
 q(M_0-1) \le dM_0 + O(p),
\]
yielding $q\le d+O(p/M_0)$ since $q\le p$.
\end{proof}

\subsection{Proof of the height comparison lemma}\label{sec:dfs-overlay}

We cannot apply~\eqref{eq:dfs-drop} directly to $\mathcal{B}$ because its
routes lack row assignments and may use each interior vertex up to $K$ times.
Instead, we overlay all of $\mathcal{B}$ onto $K$ reversed copies of each row
of $\mathcal{A}^+$, so that after canceling opposite arrows every surviving
arrow obeys that row's residual graph, and average across all $K$ rows. Define
the \emph{value} of a route as the clipped effective height of its first
contact minus that of its last contact (for a benchmark route to an interval
vertex, use the average clipped height across that vertex's $K$ row copies,
while receiving stacks have one shared height). Let $V_H$ be the sum of route
values. We bound $V_H(\mathcal{B})-V_H(\mathcal{A}^+)$ first and account for
destination heights and trims at the end.

\begin{proof}[Proof of Lemma~\ref{lem:dfs-compare}]
Fix a row $r$ and let $\mathcal{A}^+_r$ be the routes of $\mathcal{A}^+$ in row
$r$. Because $\mathcal{B}$ uses each interior vertex up to $K$ times (and each
direct edge's private subdivision vertex at most $4\le K$ times, as a direct
edge has at most two stack endpoints and $\mathcal{B}$ has at most two routes
per sender) while row $r$ uses each vertex at most once, overlaying \emph{all}
of $\mathcal{B}$ onto $K$ reversed copies of $\mathcal{A}^+_r$ (separately in
each piece) ensures that every surviving arrow after cancellation points in a
direction permitted by row~$r$'s residual graph (including contact arrows, as
every contact touches an interior vertex).

Apply flow decomposition to this integer difference (scaling
$\frac{1}{K}\mathcal{B}-\mathcal{A}^+_r$ by $K$), pairing incoming and outgoing
arrows at internal nodes as in Lemma~\ref{lem:dfs-alternating} and continuing
along the original benchmark route at vertices unused by row~$r$ (so a walk can
switch routes only at vertices used by row~$r$). Each resulting walk starts at
a new first edge or old last edge and ends at an old first edge or new last
edge, contributing its start minus end clipped effective height to the value
difference (cycles contribute zero). Summing over all $K$ rows and dividing by
$K$ reproduces the average at interval vertices and gives
$V_H(\mathcal{B})-V_H(\mathcal{A}^+)$. Since $|\mathcal{A}^+|\le p$ and
$|\mathcal{B}|\le 2p$, there are $O(p)$ walks after division, and every walk
realizing a possible switch contributes at most one by~\eqref{eq:dfs-drop}
(clipping cannot increase a positive drop).

\paragraph{Frozen terminals and row bans.}
Each blocked walk contributes at most $C$ before division. First consider walks
blocked by a frozen terminal or a banned stack:
\begin{itemize}
\item A frozen stack terminal has $O(C)$ incident contacts after division, and
a frozen interval vertex belongs to one row where it meets at most $K$
benchmark routes and at most two old routes before replication. Thus the
$O(p/C^2)$ frozen terminals block $O(p/C)$ walks after division, contributing
$O(p)$.
\item A banned stack blocks at most $C+3$ benchmark contacts in its row (at
most two sending and $C+1$ receiving). By Lemma~\ref{lem:dfs-sweeps}, at most
$2pC$ moves occur, each banning at most two stacks, contributing
$O(pC^3/K)=O(p)$ after division (dictating $K=C^3$).
\end{itemize}

\paragraph{Same-stack walks.}
Any remaining blocked walk has both endpoints at the same stack. Since every
stack holding an old contact in row~$r$ is banned in row~$r$ (and holds at most
one old contact there), neither endpoint can be an old contact without forcing
the other to be a banned new contact. Thus both endpoints are new contacts at
an unbanned stack unfrozen in both roles. Because flow decomposition follows
original benchmark routes at vertices unused by row~$r$, such a walk must touch
some residual-graph node of an old route in its piece (otherwise it follows one
benchmark route, which cannot return to its own sender). Before erasing cycles,
charge each unexcluded same-stack walk to one old route $\pi$ it touches and
record a meeting node on $\pi$.

Fix an old route $\pi$ in row~$r$. Since $\mathcal{B}$ has at most two routes
per sender, each unbanned unfrozen stack starts at most two unexcluded
same-stack walks charged to $\pi$, so we can split all walks charged to $\pi$
into at most two groups of pairwise distinct stacks. Order a nonempty group's
walks $W_1,\ldots,W_m$ by their meeting nodes $v_1,\ldots,v_m$ along the
reversed old route $\pi^{\mathrm{rev}}$ in the residual graph. Write $e_i,f_i$
for the start and end contacts of $W_i$, $a_i=s_H(e_i)$, $b_i=s_H(f_i)\in[0,H]$,
and $S_i$ for $W_i$'s stack. Since $\pi^{\mathrm{rev}}$ lies wholly in the
residual graph even where overlay copies canceled, concatenating $W_i$ to
$v_i$, $\pi^{\mathrm{rev}}$ from $v_i$ to $v_{i+1}$ (empty if $v_i=v_{i+1}$),
and $W_{i+1}$ from $v_{i+1}$ onward (Figure~\ref{fig:dfs-splice}) and erasing
cycles yields a directed path between distinct unbanned unfrozen stacks $S_i$
and $S_{i+1}$.
This realizes a possible switch, so $\rho(e_i)-\rho(f_{i+1})\le 1$
by~\eqref{eq:dfs-drop}, and monotonicity plus $1$-Lipschitzness of $s_H$ give
$a_i-b_{i+1}\le 1$.

\begin{figure}[t]
\centering
\begin{tikzpicture}[x=1cm,y=.9cm,font=\small,>={Stealth[length=4.5pt]},
  take/.style={->,draw=water,line width=1.3pt},
  omit/.style={->,draw=ink!55,dashed,thick}]
  \node at (-3.8,0) [anchor=east] {reversed old route $\pi^{\mathrm{rev}}$};
  \draw[omit] (-3.8,0)--(-1.7,0);
  \draw[take] (-1.7,0)--(1.7,0);
  \draw[omit] (1.7,0)--(3.8,0);
  \draw[take] (-2.8,1.1)--(-1.7,0);
  \draw[omit] (-1.7,0)--(-.6,-1.1);
  \draw[omit] (.6,1.1)--(1.7,0);
  \draw[take] (1.7,0)--(2.8,-1.1);
  \fill[water] (-1.7,0) circle(2pt) (1.7,0) circle(2pt);
  \node[below left=2pt] at (-1.7,0) {$v_i$};
  \node[above right=2pt] at (1.7,0) {$v_{i+1}$};
  \node[above right=1pt,text=water] at (-2.25,.55) {$W_i$};
  \node[below left=1pt,text=water] at (2.25,-.55) {$W_{i+1}$};
  \node[above] at (-2.8,1.1) {$S_i$ ($s_H=a_i$)};
  \node[above] at (.6,1.1) {$S_{i+1}$ ($s_H=a_{i+1}$)};
  \node[below] at (-.6,-1.1) {$S_i$ ($s_H=b_i$)};
  \node[below] at (2.8,-1.1) {$S_{i+1}$ ($s_H=b_{i+1}$)};
\end{tikzpicture}
\caption{Splicing two consecutive same-stack walks $W_i$ (stack $S_i$, clipped
effective heights $a_i,b_i$) and $W_{i+1}$ (stack $S_{i+1}$, $a_{i+1},b_{i+1}$)
along $\pi^{\mathrm{rev}}$ in the residual graph. Following the solid arrows
from $S_i$ through $v_i$ and $v_{i+1}$ to $S_{i+1}$ yields a possible switch,
implying $a_i-b_{i+1}\le 1$.}
\label{fig:dfs-splice}
\end{figure}
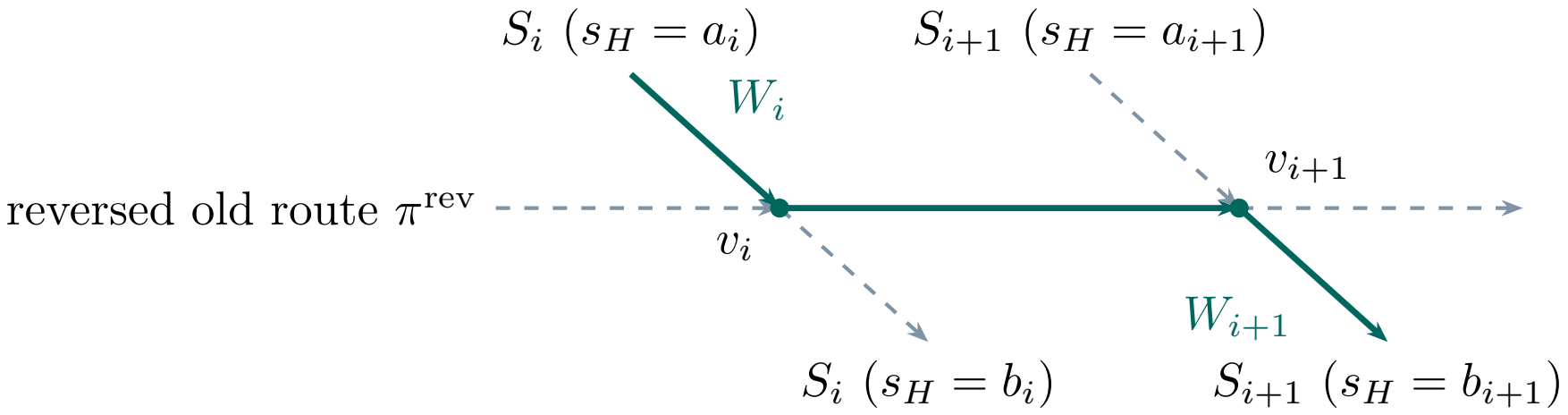

Telescoping gives
\[
 \sum_{i=1}^m (a_i-b_i)
  = (a_m-b_1) + \sum_{i=1}^{m-1} (a_i-b_{i+1})
  \le H + (m-1) \le C + m.
\]
Across both groups, all unexcluded same-stack walks charged to $\pi$ contribute
at most $2C$ plus their count. Summing over all at most $p$ old routes and
dividing by $K$, the count terms add $O(p)$ and the $2C$ terms add
$2pC/K=o(p)$, proving
\begin{equation}\label{eq:dfs-value}
 V_H(\mathcal{B}) \le V_H(\mathcal{A}^+) + O(p).
\end{equation}

\paragraph{Destination heights and discards.}
Every positive-height destination is at least full in $\mathcal{A}^+$. Each
interval vertex is used at most $K$ times by $\mathcal{B}$ (at the average
clipped height of its $K$ row copies), which is at most the clipped-height sum
of its full copies in $\mathcal{A}^+$. At a positive-height receiving stack,
$\mathcal{A}^+$ holds $C$ non-waiting tokens while $\mathcal{B}$ sends at most
$C+1$ routes. Since $|\mathcal{B}|\le 2p$, at most $2p/C$ receiving stacks
receive $C+1$ routes, adding at most $C$ each ($O(p)$ total).

Non-waiting tokens in $\mathcal{A}^+$ thus bound $\mathcal{B}$'s clipped
destination heights up to $O(p)$. Letting $E^+$ be the set of overfull destinations and
$s_H(x)=\min\{H,h(x)\}$ the clipped height of $x\in E^+$,
rearranging~\eqref{eq:dfs-value} gives
\[
 S_H(\mathcal{B}) \le S_H(\mathcal{A}^+) - \sum_{x\in E^+} s_H(x) + O(p).
\]
Each $x\in E^+$ holds one waiting token and corresponds to one route discarded
in Step~3, whose first contact has clipped effective height at most $H$. Every
$x\in E^+$ at height $C$ contributes $s_H(x)=H$ and cancels its discarded
route, while the at most $O(p/C)$ overfull destinations below height $C$ leave
$O(p)$ error. Subtracting all discarded routes from $S_H(\mathcal{A}^+)$
yields~\eqref{eq:dfs-height}.
\end{proof}

\subsection{Implementing the sweeps on disk}\label{sec:dfs-disk}

It remains to verify that Algorithm~\ref{alg:dfs-table} runs deterministically
in $\tO(\Scan(N))$ I/Os, $O(B)$ internal memory, $O(N)$ disk space, and
polynomial internal computation (also when disjoint instances are processed
together).

\begin{proof}[Completion of the proof of Lemma~\ref{lem:dfs-choices}]
We store only active contact identifiers and row bans (never materializing the
benchmarks or replicated routes from the analysis). By Lemma~\ref{lem:dfs-sweeps},
there are at most $p$ active routes and $O(pC)$ row bans. Keep one combined record per stack (storing both roles' states), and store an
interval-vertex record outside its current row only when occupied or frozen
(every positive-height interval vertex and every interval vertex that moved
during a sweep ends the sweep occupied, so absent records represent zero
height, zero occupancy, and unmoved status). All saved state thus occupies
$O(pC)=O(k)$ records by $\sigma=\lceil k/C\rceil$ and $k>C$
(Section~\ref{sec:dfs-boundary}), and the same bound sums linearly across
disjoint instances.

At the start of a sweep, sort the saved row-specific records by row. To sweep
one row, initialize its row-ban bits and occupied or frozen interval-vertex
records from its saved slice, sort its active contacts into piece order, and
run time-forward processing (Section~\ref{sec:operations}), forwarding one
combined state record per stack (both roles' heights, occupancies, freezing and
moved-in-sweep flags, and the shared row-ban bit) along pieces incident to that
stack and one record per interval vertex along pieces incident to it. Between
consecutive rows of a sweep, carry over the $O(p)$ updated stack records while
writing back the row's contacts, row bans, and occupied or frozen
interval-vertex records. One row involves $O(N)$ records and messages. Because
every piece $Z$ (including each $O(1)$-mass direct-edge piece) has mass
$\mu(Z)\le B$, loading $Z$ into $O(B)$ internal memory, reconstructing a
feasible routing on its residual graph (Lemma~\ref{lem:dfs-alternating}), and
testing directed reachability between contact pairs to execute drop-one moves
until none remain uses $O(B)$ memory and deterministic tie-breaking by fixed
identifiers. Since Lemma~\ref{lem:dfs-sweeps} bounds total moves across the
entire algorithm by $2pC$, local computation is polynomial.

After each sweep, sorting and grouped counts sum per-piece move counts and
apply Step~2(b)--(c) separately per instance, skipping already-stopped
instances in subsequent sweeps (all stop within $O(C^5)$ sweeps). To trim
$\mathcal{A}^+$ into $\mathcal{A}$ in Step~3, pick one last contact per
overfull destination, group selected last contacts by row and piece,
reconstruct each affected piece's routing once per row (so distinct selected
last contacts pair with distinct first contacts via vertex-disjoint paths,
including direct-edge pieces), and delete both contacts of each selected route. Whenever later steps in
Algorithm~\ref{alg:dfs-round} need explicit paths, reconstruct them with fixed
tie-breaking (processing one row at a time keeps linear disk space). Since
each sweep scans $K$ rows and Lemma~\ref{lem:dfs-sweeps} runs $O(C^5)$ sweeps,
constructing the table takes $O(KC^5)\cdot\tO(\Scan(N))=\tO(\Scan(N))$ I/Os
within $O(B)$ internal memory, $O(N)$ disk space, and polynomial internal
computation (and similarly across disjoint instances), completing the proof of
Lemma~\ref{lem:dfs-choices} and Theorem~\ref{thm:dfs-main}.
\end{proof}

\section{Conclusion}\label{sec:conclusion}

We gave deterministic external-memory algorithms for undirected BFS, exact SSSP
with nonnegative edge lengths of polynomial aspect ratio, and DFS that run in
$\tO(\Scan(N))$ worst-case I/Os using $O(B)$ internal memory and $O(N)$ disk
space, without any tall-cache assumption. Both results bypass the polynomial
block-size barriers of prior traversals by preprocessing the graph into a
layout tailored to the search. For BFS and SSSP, an adaptive-width ball layout
of overlapping pages packed into anchored groups settles many distance levels
per visit and achieves $O(\log^3 N\cdot\Scan(N))$ I/Os. For DFS, a path layout
of $\tO(\Scan(N))$ vertex-disjoint paths whose removal leaves memory-sized
components lets each visit consume at least half of a path's remaining
vertices.

Several building blocks developed here may also find applications in other
external-memory graph problems. Our deterministic $\tO(\Scan(N))$-I/O
constructions of padded partitions, ball covers, and adaptive-width ball
layouts provide general locality-friendly tools for distance-based problems such as
spanners, distance oracles, and multi-source shortest paths. Likewise,
decomposing a graph into $\tO(\Scan(N))$ disjoint paths and memory-sized
components gives a general structural primitive for problems where distance
clustering does not apply.

The main open problem is whether $\tO(\Scan(N))$ I/O bounds can be achieved for
BFS, SSSP, and DFS on \emph{directed} graphs, where symmetric ball covers and
undirected path layouts do not directly apply. On undirected graphs, natural
next steps are to tighten the polylogarithmic factors toward $O(\Sort(N))$
I/Os, remove the polynomial bound on the edge-length aspect ratio in SSSP, and
simplify the DFS
construction to achieve near-linear internal computation.

\section*{AI Methodology}
The authors worked interactively with Gemini 4 Neon (Google), Claude Opus 5.5 (Anthropic), and Astra 6.2 (OpenAI) to understand prior algorithms, explore proof strategies that led to the results in this paper, and simplify the arguments. The authors guided the models by proposing directions and reviewing their intermediate steps, and also used them to help revise and simplify the exposition and draw the figures. The authors remain responsible for all mathematical content in the paper, including the correctness of all statements and proofs and the accuracy and
attribution of all citations.
\bibliographystyle{abbrvnat}
\bibliography{refs}
\end{document}